\pdfoutput=1
\documentclass[11pt,a4paper]{article}

\usepackage[margin=2.5cm]{geometry}
\usepackage[round,authoryear,sort]{natbib}
\usepackage[T1]{fontenc}
\usepackage{lmodern}
\usepackage[utf8]{inputenc}
\usepackage{amsmath}
\usepackage{graphicx}
\usepackage{booktabs}
\usepackage{array}
\IfFileExists{placeins.sty}{\usepackage{placeins}}{\newcommand{\FloatBarrier}{}}
\usepackage{xcolor}
\usepackage{latexml}
\iflatexml\else\usepackage{pdfpages}\fi
\usepackage[hidelinks]{hyperref}

\newcommand{\modesum}{per-mode sum}
\newcommand{\modesraw}{modes + raw}
\newcommand{\allmodes}{modes only}

\newcommand{\ften}{F10.7}
\newcommand{\figorbox}[2][\textwidth]{%
  \IfFileExists{#2}{\includegraphics[width=#1]{#2}}%
  {\fbox{\parbox[c][4cm][c]{0.9\textwidth}{\centering\texttt{\detokenize{#2}}\\(figure not yet available)}}}}

\newsavebox{\fitbox}
\newcommand{\fitwidth}[1]{\sbox{\fitbox}{#1}%
  \ifdim\wd\fitbox>\linewidth\resizebox{\linewidth}{!}{\usebox{\fitbox}}\else\usebox{\fitbox}\fi}

\title{Effective Lead Time and Decomposition Leakage in Data-Driven Forecasts of Solar Activity
Indices}
\author{Tardelli Ronan Coelho Stekel\thanks{ORCID 0000-0002-3135-3656; e-mail: stekel@ifsp.edu.br}\\
{\small Federal Institute of São Paulo (IFSP), Brazil}}
\date{}

\begin{document}
\maketitle

\begin{abstract}
Data-driven forecasts of solar activity indices are often scored on centred-smoothed targets, and many use a signal
decomposition. Using a rolling origin over 13 solar cycles and a protocol written before the final runs, we show how
both choices change the reported error.
First, a nominal horizon $h$ on the 13-month smoothed sunspot number is an effective lead time of $h-6$ months, and
of $h-40$ days on the centred 81-day \ften{} mean, so errors quoted up to six months ahead belong to zero or
negative lead.
Second, a variational mode decomposition (VMD) that sees the test period produces an apparent gain. With ridge
regression on four modes, the one-month error of the monthly sunspot number falls to 0.50 of its value without
decomposition in the pre-specified design and to 0.12 in a variant chosen after the results were seen.
Phase-randomised surrogates show the same gain.
A causal VMD gives no gain to linear models. A wavelet transform and an ensemble empirical mode decomposition
(CEEMDAN) confirm this, while the size of the apparent gain depends on the method.
Third, at equal information dates no data-driven model beats a re-implemented McNish--Lincoln forecast that uses
the observed months of the target window.
A single evaluation on 2023--2026 data repeats the first two results. We propose a minimum reporting protocol.
\end{abstract}


\section{Introduction}
\label{sec:introduction}

Forecasts of solar activity are usually stated in terms of smoothed indices.
The 13-month smoothed sunspot number \citep{SILSOsmoothed,CletteLefevre2016} defines the minima, maxima, and
amplitudes of solar cycles and is the quantity that solar-cycle predictions are issued for and verified against
\citep{Miesch2024,Petrovay2020}.
The 81-day mean of the 10.7\,cm radio flux, \ften{} \citep{Tapping2013}, is an input of several empirical models of
the thermosphere \citep{Emmert2021,Picone2002,Tobiska2008SET}.
Data-driven forecasts of these indices have multiplied in recent years. Many combine a neural network with a signal
decomposition, such as a wavelet transform or an empirical or variational mode decomposition (VMD), and forecast the
raw or the smoothed series at horizons from one step to several years
\citep[e.g.][]{Guo2026,Lee2020,Luo2021,WuFu2026}. Section~S13 of the Electronic Supplementary Material (ESM) lists
further studies.
This paper is about how such forecasts are scored and labelled, not about any particular model. It asks what lead
time a forecast of a smoothed index has, and how much the place where a decomposition is computed changes the
measured error. With both effects removed, it then asks how the forecasts compare with operational references.

The first question arises because both smoothed indices are centred means.
The smoothed sunspot number of a month needs monthly values up to six months later, and the centred 81-day mean of
\ften{}, which the Jacchia--Bowman 2008 thermospheric density model (JB2008) takes as input \citep{Tobiska2008SET},
needs daily values up to 40 days later.
Operational practice handles this lag in three ways: a Kalman filter \citep{Podladchikova2012}, a fixed six-month
shift in the McNish--Lincoln scheme \citep{Clette2024ML}, and a six-month transition period in the experimental
prediction of the Space Weather Prediction Center (SWPC) of the National Oceanic and Atmospheric Administration
(NOAA) \citep{Miesch2024}. Econometrics knows it as the gap between real-time and final estimates of a two-sided
filter \citep{Orphanides2002}.
We add what the lag means for the label of a forecast horizon: a model that predicts the smoothed value $h$ steps
after its last input has an effective lead of $h-6$ months, or $h-40$ days. We call this the lead shift.

The second question concerns decomposition.
If a series is decomposed over a span that includes the forecast period, each mode depends on later samples, and a
model fed with the modes receives information from the future. We call this leakage.
It was identified in hydrology, where decomposition-based hybrids behave as hindcasts unless the decomposition is
recomputed step by step \citep{Du2017,Quilty2018,Zhang2015}, and has since been measured under protocols in which
only the place of the decomposition varies \citep{Cetinkaya2026,Jeon2026,Simsek2026}.
For hourly energy series, decomposing training and test blocks separately left 77\% to 101\% of the apparent gain in
place, and a causal decomposition almost none \citep{Jeon2026}. For coordinate series of Global Navigation Satellite
System stations, the one-step error of a full-series hybrid converged to the reconstruction error of the
decomposition \citep{Simsek2026}; our regimes follow theirs. For total solar irradiance, \citet{Chen2023TSI}
attributed the lower error of a hybrid of VMD and a long short-term memory (LSTM) network to leakage.
Studies of the sunspot number and of \ften{} decompose inside the window of each sample \citep{Guo2026}, validate
on the raw series \citep{Benson2020}, or discuss a full-series decomposition \citep{WuFu2026}; others decompose the
complete series before the split (Section~S13 of the ESM).
We know of no controlled comparison for these indices, which differ from the cases studied: the record holds about a
dozen cycles, the dominant period is comparable to a test block, and the target is often itself centred-smoothed.

The shortness of the record limits what any comparison can show.
Reviews of solar-cycle prediction note that few cycles are available for verification and that extrapolation
methods have not consistently outperformed climatological references
\citep{Hathaway2015,Nandy2021,Petrovay2020}.
A rolling origin over cycles gives 13 test cycles for the sunspot number and three for \ften{}, too few to resolve
small differences \citep{Lakens2017,White2000}.
The record also has long-standing operational methods against which a data-driven forecast can be placed
\citep{Liemohn2018}: the method of \citet{McNishLincoln1949} in the form used by NOAA
\citep{Clette2024ML,StewartOstrow1970}, and the curve fit of the NOAA/SWPC experimental prediction
\citep{Hathaway1994,Miesch2024}.

We evaluate linear and neural forecasts of the sunspot number and of \ften{} with a rolling origin over solar cycles,
under a protocol written and hashed before the final runs, and keep the data from January 2023 onwards as a reserve
evaluated once. The main decomposition is VMD with four modes, and a wavelet transform and complete ensemble
empirical mode decomposition with adaptive noise (CEEMDAN) serve as checks. We reproduce no published pipeline and
assess no published result.

The paper makes three contributions for those who build or review forecasts of solar indices.
First, it converts a nominal horizon on a centred-smoothed index into an effective lead time, so that errors
quoted under different conventions become comparable, and shows how much the label changes the reported error.
Second, it measures the apparent gain that a VMD produces when it sees the test period. Surrogates show that the
gain does not come from the Sun, decomposing short blocks separately is no remedy, and a test that needs no fitted
model tells a reviewer which case applies.
Third, with equal information dates, no data-driven model beats a re-implemented McNish--Lincoln forecast that uses
the observed months of the target window.
Section~\ref{sec:methods} describes the data, the protocol, and the inference, and Section~\ref{sec:results} gives
the results. Section~\ref{sec:discussion} condenses them into a reporting protocol of nine items, which extends the
checklists of \citet{Jeon2026} and \citet{Simsek2026}.

\section{Data and Methods}
\label{sec:methods}

The evaluation protocol was written, and its SHA-256 digest recorded, on 7 December 2026, before the final runs.
It is not a preregistration, because pilot experiments had already used the test period (ESM Section~S12).
Twenty-six deviations are logged, and thirteen of them followed test results.
The protocol fixed the lead curves, the reference forecasts, the decomposition matrix, and the inference. Six later
additions enter the conclusions: the main variant of the decomposition experiment (Section~\ref{sec:decomp}), the
NOAA form of McNish--Lincoln and its form completed with the observed months of the target window, the sensitivity
to the number of modes and to the method, the boundary-corrected wavelet check, and the reserve evaluation. Other
analyses added after test results had been seen are labelled exploratory where they are reported.
The protocol and the deviation log were deposited on Zenodo on 8 December 2026, before the single evaluation of the
reserve \citep{StekelProtocol2026}.
Large language models (Claude, Anthropic) assisted with code and analysis under the author's direction.
The author has full responsibility for the content.

\begin{figure}[tp]
\centering
\includegraphics[width=12cm]{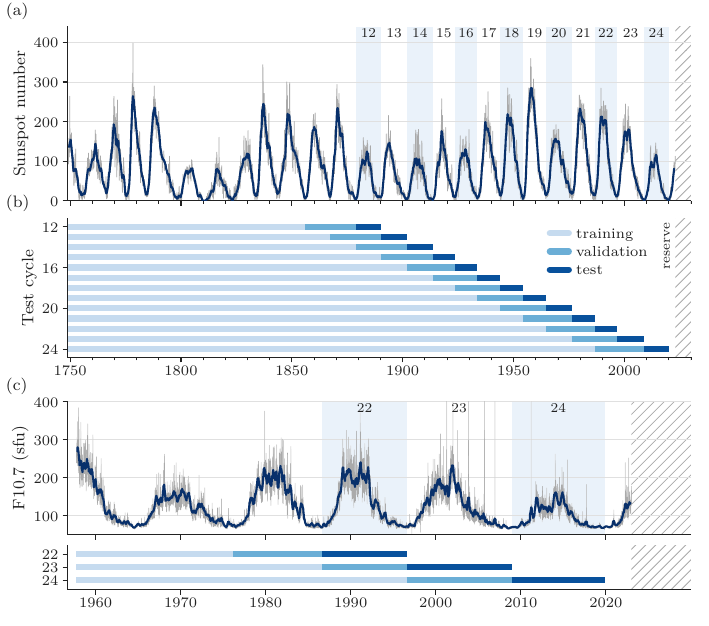}
\caption{Every test cycle is forecast by models fitted only to the cycles before it. (a) Monthly sunspot
number (light grey) and its 13-month smoothed series (dark blue) with the 13 test cycles numbered and shaded
alternately in pale blue. (b) Rolling origin: for each test cycle (dark blue), the two preceding cycles are the
validation block (mid blue) and everything earlier the training block (light blue). (c) Daily \ften{} (light
grey), its 81-day centred mean (dark blue) and the blocks of its three test cycles. Radio bursts leave the axis. Data from January 2023
onwards are the reserve (hatched), evaluated once in Section~\ref{sec:res-reserve}.}
\label{fig:data}
\end{figure}

\subsection{Data and the Reserve}
\label{sec:data}

We use three series (Figure~\ref{fig:data}). The first is the monthly mean total sunspot number, version 2.0, of the
World Data Center Sunspot Index and Long-term Solar Observations (WDC-SILSO), from January 1749
\citep{CletteLefevre2016,Clette2023}, which we call the raw monthly SSN. The second is the 13-month smoothed monthly
sunspot number distributed by SILSO \citep{SILSOsmoothed}. The third is the daily observed \ften{} radio flux
\citep{Tapping2013} from the CelesTrak space-weather file \citep{CelesTrak}, available from October 1957.
Observed and interpolated days are both used, and flare-related spikes are not removed.
All files were downloaded on 7 December 2026.
Cycle boundaries are the official SILSO dates of minima and maxima, and a minimum is used only from 12 months after
it occurs.

Everything from January 2023 onwards is a reserve. It is removed when the files are loaded and enters no training,
validation, model selection, or figure. The last six smoothed values before it depend on raw data inside it and are
discarded too, so the last usable smoothed target is June 2022.
The reserve was evaluated once, after all choices were fixed and the plan of that evaluation had been made public
(Section~\ref{sec:res-reserve}). A pilot read it once, before the protocol was written.
The protocol also asked for two sensitivity analyses, with adjusted instead of observed \ften{} and with the sunspot
record restricted to 1849 onwards. They use the same code (ESM Section~S11).

\subsection{Information Date and Effective Lead Time}
\label{sec:lead}

The SILSO smoothed value for month $s$ is a centred 13-month mean with half weight on the two end months
\citep{SILSOsmoothed},
\begin{equation}
  \bar{R}_s = \frac{1}{12}\left(\tfrac{1}{2}R_{s-6} + \sum_{j=-5}^{5} R_{s+j} + \tfrac{1}{2}R_{s+6}\right),
  \label{eq:smooth}
\end{equation}
where $R$ is the raw monthly SSN. Hence $\bar{R}_s$ needs raw data up to month $s+6$.
For \ften{} we use the 81-day mean centred on the epoch, as JB2008 does \citep{Tobiska2008SET}. It needs daily data
up to day $s+40$, so in real time its future half must be forecast.

The \emph{information date} $t$ of a forecast is the latest time of any raw
observation that enters it, directly or through a derived quantity such as a smoothed value, a mode of a
decomposition, a normalisation constant, or a filled gap. The \emph{effective lead time} is $L = \tau - t$, where
$\tau$ is the time of the target. A forecast is \emph{causal} if, at origin $t$, it uses nothing that was unknown
at $t$.

A model that reads lags of the smoothed series ending at its most recent value, and predicts the smoothed value
$h$ steps later, has nominal horizon $h$. The most recent smoothed value at information date $t$ is $\bar{R}_{t-6}$,
so the target is $\tau = t - 6 + h$ and
\begin{equation}
  \begin{aligned}
  L &= h - 6 \ \text{months (13-month smoothed SSN)},\\
  L &= h - 40 \ \text{days (81-day \ften{})}.
  \end{aligned}
  \label{eq:shift}
\end{equation}
For $h \le 6$ the effective lead is zero or negative: the centre month of the target's own averaging window has
already been observed. We call this effect of smoothing the lead shift (Figure~\ref{fig:lead}a), and reserve ``leakage''
for the decomposition effect of Section~\ref{sec:decomp}.

To trace the error against $L$ we compare two kinds of input on the same target, the centred-smoothed series at
$\tau$: \emph{smoothed inputs}, lags of the smoothed series ending at $t-6$ months or $t-40$ days, and
\emph{raw inputs}, lags of the raw series ending at $t$. Both have information date $t$. In tables and figures the
suffixes A and B mark the two (AR-A and AR-B for the autoregression, AR).

\subsection{Rolling-Origin Design}
\label{sec:rolling}

Models are evaluated with a rolling origin over solar cycles \citep{Tashman2000}, shown in Figure~\ref{fig:data}.
For the SSN each of Cycles 12 to 24 is a test block in turn, which gives 13 test cycles. Validation is the two
cycles before the test cycle, and training data run from 1749 to the start of the validation block. For \ften{},
Cycles 22 to 24 are test blocks and validation is the one cycle before.
Every model and reference with free choices is chosen on validation, refitted on training plus validation, and
then forecasts the test cycle. Normalisation constants and decomposition settings use only data
before the test cycle, and no fitting or validation row has a raw-data footprint inside the next block (ESM
Section~S15). All forecasts are direct, with one model per horizon.

The paper contains two experiments with different targets (Table~\ref{tab:design}), whose errors are not
comparable.
The \emph{effective-lead experiment} forecasts the centred-smoothed series.
The \emph{decomposition experiment} forecasts the raw monthly SSN and the daily \ften{}, so that smoothing and
decomposition are not mixed.
The metric is the root-mean-square error (RMSE), pooled by summing the squared errors of all test months or days of
all test cycles. Per-cycle RMSEs are kept for the paired tests.

\begin{table}[tp]
\caption{The two experiments. Details are given in the text.}
\label{tab:design}
\centering
\small
\begin{tabular}{@{}>{\raggedright\arraybackslash}p{0.17\textwidth}>{\raggedright\arraybackslash}p{0.36\textwidth}>{\raggedright\arraybackslash}p{0.40\textwidth}@{}}
\toprule
 & Effective-lead experiment & Decomposition experiment \\
\midrule
Target & 13-month smoothed SSN; centred 81-day \ften{} mean & Raw monthly SSN; daily \ften{} \\ 
Test cycles & SSN 12--24; \ften{} 22--24 & The same \\ 
Models & Autoregression; LSTM and DLinear (SSN) & Ridge regression; LSTM and DLinear (SSN) \\ 
Compared & Smoothed (A) or raw (B) inputs & No decomposition and four regimes (Figure~\ref{fig:regimes}) \\ 
Main leads (SSN) & $L = 1$, 6, 12, 24 months & $h = 1$, 6, 12, 24 months \\ 
Use of modes & -- & Modes and raw lags (main); one model per mode, summed (planned); modes only \\ 
References & Persistence, climatology, McNish--Lincoln & The same model without decomposition \\ 
\bottomrule
\end{tabular}
\end{table}

\subsection{Models and Reference Forecasts}
\label{sec:models}

In the effective-lead experiment the linear model is an \emph{autoregression}, an ordinary least-squares
regression with intercept on lags of the input. In the decomposition experiment it is a \emph{ridge regression} on
standardised features. The number of lags, and for ridge regression the penalty, are chosen on validation.
For the SSN two networks are added, an LSTM \citep{HochreiterSchmidhuber1997} and DLinear \citep{Zeng2023}, with a
small grid chosen on validation and the forecast averaged over 10 seeds. ESM Section~S15 gives all grids.

All reference forecasts are causal. Where a series is known with a delay $\delta$, 6 months for the smoothed SSN
and 40 days for the 81-day \ften{} mean, the last usable value at origin $t$ is $x_{t-\delta}$.
\emph{Persistence} is this last usable value. \emph{Climatology} is the mean of the series at the same phase of
earlier cycles, with phase counted from the last minimum recognised at $t$.
\emph{Analogs} (SSN) and, for daily \ften{}, the \emph{27-day recurrence} complete the set (ESM Section~S15).

The method of \citet{McNishLincoln1949} adds to the climatological value a fraction of the current departure from
climatology. In the \emph{single-coefficient form} the fraction is one regression slope per horizon, fitted with
pairs known at the earliest origin of each test cycle. The \emph{NOAA form} has one coefficient for each pair of
phases, of the last usable value and of the target, estimated across earlier cycles as in the operational scheme of
\citet{StewartOstrow1970} reconstructed by \citet{Clette2024ML}.
In the effective-lead experiment both forms run on the smoothed SSN with its six-month delay, the traditional use,
and the NOAA form is the main reference. Both are our re-implementations of published methods, not archived
operational forecasts. So is the curve fit of the experimental NOAA/SWPC prediction \citep{Miesch2024}, which fits
the cycle shape of \citet{Hathaway1994} to the current cycle. The comparison with it is exploratory (ESM
Section~S10).

\subsection{Decomposition Regimes and Controls}
\label{sec:decomp}

We use VMD \citep{Dragomiretskiy2014} with $K=4$ modes, no Lagrangian update ($\tau_\mathrm{VMD}=0$), and a
bandwidth penalty $\alpha$ of 200, 1000, or 5000, with 1000 as the main value.
The implementation follows \texttt{vmdpy} \citep{Carvalho2020} with two declared differences (ESM Section~S15).
With $\tau_\mathrm{VMD}=0$ the modes do not sum exactly to the series, and we call the difference the reconstruction
residual.
With four modes the solar cycle has no mode of its own. In a decomposition of the whole record the first mode holds
the 8--15-year band together with the slower variation, and the others have centre periods of about 13, 5, and 3
months.
As sensitivity analyses we rerun the ridge matrix for the SSN with eight modes, which give the cycle its own mode,
and with two decompositions whose four components sum exactly to the series, a maximal-overlap discrete wavelet
transform (MODWT) multiresolution analysis \citep{PercivalWalden2000} and CEEMDAN \citep{Torres2011}.
The multiresolution analysis has a circular boundary, so the causal check with the wavelet also uses the
boundary-corrected coefficients of the same transform, computed with one-sided filters \citep{Quilty2018}.

\begin{figure}[tp]
\centering
\includegraphics[width=12cm]{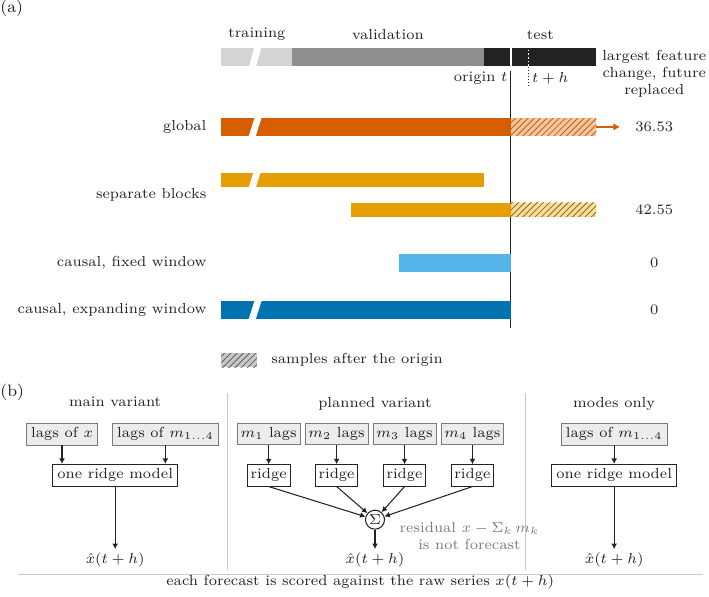}
\caption{Only the causal regimes keep the decomposition on the past side of the forecast origin, and the
three uses of the modes differ in how the modes enter the forecast (schematic, not to scale). (a) Top: training, validation, and test blocks of one test cycle, an origin $t$ and its
target $t+h$. Each bar covers the samples that enter the decomposition whose modes are used at $t$. The hatched
part lies after the origin, and the arrow marks that the global decomposition runs on to the end of the record
before 2023. Right: largest change of any mode feature in the 132-month window that ends at $t$ when every sample
after $t$ is replaced by noise. Only zero against non-zero is to be read. (b) The three uses of the modes
$m_1,\dots,m_4$ of the raw series $x$. The main variant also reads lags of $x$, so the model without decomposition
is a special case of it. The planned variant sums one forecast per mode and never forecasts the residual.}
\label{fig:regimes}
\end{figure}

The regimes, which follow \citet{Jeon2026} and \citet{Simsek2026}, differ in the span of data over which the
decomposition is computed (Figure~\ref{fig:regimes}).
With no decomposition the features are lags of the raw series. In the \emph{global} regime one decomposition covers
the whole record, test cycle included. In the \emph{separate-block} regime the fitting block and the evaluation
block are decomposed separately. The evaluation block starts 156 months (123 days for \ften{}) before the test
cycle, so that every test row has its lags.
In the \emph{causal} regimes the decomposition is recomputed at each origin $t$ from data that end at $t$. The
\emph{fixed window} covers the last 132 months (SSN) or 96 days (\ften{}). The \emph{expanding window} covers all
data up to $t$, with at least 264 months. For daily \ften{} a fixed window of 2048 days replaces it, to limit the
cost.
Mode values used as features and as fitting targets come from the window that ends at the row's own origin or
target time, in fitting and in testing alike, and all regimes are fitted on the same target months.

The modes are used in three ways (Figure~\ref{fig:regimes}b), and in every case the error is measured against the
original series.
In the \emph{main variant} (\modesraw{} in the ESM) lags of the modes and lags of the raw series together predict
the raw series. Its inputs contain the undecomposed series, so the model without decomposition is a special case of
it, and the ratio between the two isolates what the mode features add.
The \emph{planned variant} (\modesum{} in the ESM) follows the common design of hybrid models: one model is fitted
per mode, from that mode's lags to its future value, and the forecast is the sum. It cannot represent the
reconstruction residual.
The third use leaves out the raw lags (\allmodes{}), the design measured by \citet{Jeon2026}.
The protocol named the per-mode sum as its representative variant, and the main variant was chosen after the
results were seen (deviation D21). Because the main variant enlarges the apparent gain of the global regime, the
planned value is quoted beside the main one wherever the size of that gain matters, and Figure~\ref{fig:leak} shows
both. In the causal regimes the main variant is the more favourable to the decomposition.
The global gain in every cycle and the absence of a causal gain hold in both variants, over the 13 test cycles and
on the reserve.

Three kinds of synthetic series pass through the same pipeline, with $\alpha = 1000$ (ESM Section~S15). White noise
and an AR(1) process with the mean, variance, and lag-one autocorrelation of the SSN have a known best causal error.
Twenty phase-randomised surrogates \citep{Theiler1992,SchreiberSchmitz2000} have the amplitude spectrum of the SSN
and nothing else to learn. On these series an error clearly below the causal level points to information from
future samples.

Two diagnostics need no fitted model. In the \emph{future-replacement test} we replace every sample after a forecast
origin $t$ by Gaussian noise with the mean and variance of the series. We then recompute, through the complete
pipeline, the features used at $t$, here the values of every mode in the 132 months that end at $t$, and record the
largest absolute change. A causal pipeline gives exactly zero. Only zero against non-zero is interpreted, since the
size of a change depends on the replacement series and on the draw (Figures~\ref{fig:regimes}a and
\ref{fig:modes}b).
The test extends the boundary test of \citet{Simsek2026} to the complete feature pipeline at any origin, so it also
covers centred smoothing, normalisation, and gap filling.
To describe the mechanism we also fit a two-sided linear filter from the input to each global mode of a white-noise
series (ESM Section~S15).

\subsection{Statistical Inference}
\label{sec:inference}

Because the record holds few independent cycles and the loss differential between two forecasts is strongly
autocorrelated, the unit of inference for the SSN is the cycle. The primary test is the two-sided paired
Wilcoxon signed-rank test \citep{Wilcoxon1945} on the 13 per-cycle RMSEs, whose smallest possible $p$ value is
0.0002.
Because a pooled ratio can be the work of one cycle, we also report the median of the per-cycle ratios and the
largest share of one cycle in the summed squared error.
With three cycles the Wilcoxon test cannot give $p$ below 0.25, so per-cycle results for \ften{} are descriptive.

Intervals for the pooled RMSE ratio use 4000 resamples. In the decomposition experiment they come from a circular
block bootstrap \citep{PolitisRomano1992,Lahiri2003} of the paired squared errors with 132-month blocks, about one
solar cycle. In the effective-lead experiment they come from resampling the 13 test cycles.
A difference that is not significant is not a demonstration of equivalence \citep{Lakens2017}, so every such
statement comes with an interval.
No correction for multiple comparisons is applied. The conclusions rest on a small set of comparisons: each
decomposition regime against no decomposition, in both variants, and each raw-input model against McNish--Lincoln
at the four main leads.
Results chosen on validation and the best result on the test cycles are reported side by side, to show the size of
the selection effect \citep{White2000}.
Other block lengths, the smallest detectable change, and a Diebold--Mariano test are in ESM Sections~S2 and S15.

\section{Results}
\label{sec:results}

Except in Section~\ref{sec:res-reserve}, which reports the reserve, all numbers are for the test cycles of the
rolling origin.

\subsection{Centred Smoothing as a Shift of Lead Time}
\label{sec:res-lead}

\begin{figure}[tp]
\centering
\includegraphics[width=12cm]{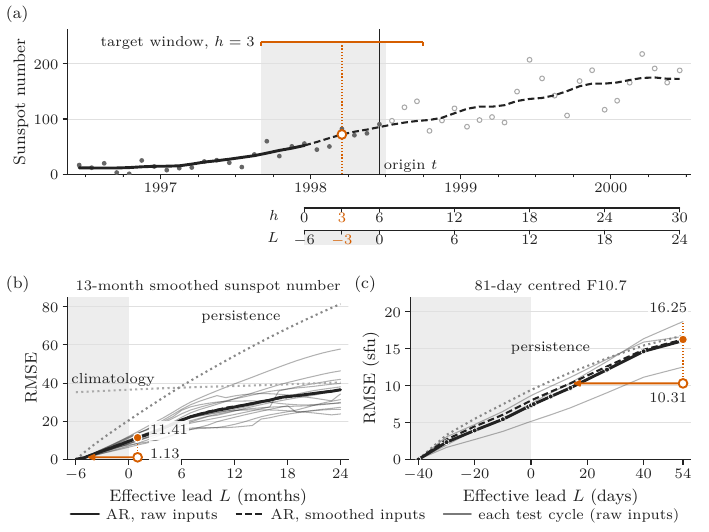}
\caption{Because the smoothed target is a centred mean, a forecast at nominal horizon 1 predicts a month that
is already five months old. The error at an effective lead of one month is ten times larger (11.41 against
1.13). (a) Rise of Solar Cycle 23 seen from an origin $t$: monthly sunspot numbers observed up to $t$ (filled)
and later (open), and the 13-month smoothed series, known only up to $t-6$ (solid, dashed afterwards). The
bracket marks the 13 months averaged in the target at $h=3$, the observed ones in grey. The rulers count the same
months as nominal horizon $h$ and as effective lead $L=h-6$. (b) Pooled RMSE against $L$ for the autoregression
with raw (solid) and smoothed (dashed) inputs, single test cycles thin, persistence and climatology dotted. In the
grey band the target month is already observed. The arrow moves the error reported at $h=1$ to its effective lead.
(c) The same for the 81-day centred \ften{}, $L=h-40$ days.}
\label{fig:lead}
\end{figure}

An error quoted at a nominal horizon on a centred-smoothed target belongs to a shorter effective lead, and at short
horizons the two labels differ by an order of magnitude in error (Figure~\ref{fig:lead} and Table~\ref{tab:lead}).

\begin{table}[tp]
\caption{Pooled test RMSE against effective lead $L$. Top: 13-month smoothed SSN, test Cycles 12--24, $L$ in months.
Bottom: centred 81-day \ften{} mean, test Cycles 22--24, $L$ in days, RMSE in solar flux units (sfu). $h$ is the nominal horizon of a
model that reads the smoothed series ($h = L + 6$ months or $L + 40$ days). AR-A reads smoothed lags ending at $t-6$
months or $t-40$ days. AR-B, LSTM-B, and DLinear-B read raw lags ending at the information date $t$.
McNish--Lincoln is in the NOAA form. A dash marks a forecast not computed in this form at that lead.}
\label{tab:lead}
\centering
\small
\setlength{\tabcolsep}{5pt}
\fitwidth{%
\begin{tabular}{rrrrrrrrr}
\toprule
$L$ & $h$ & Persistence & Climatology & McNish--Lincoln & AR-A & AR-B & LSTM-B & DLinear-B \\
\midrule
\multicolumn{9}{l}{\emph{13-month smoothed SSN}} \\
$-$5 & 1 & 3.87 & 35.40 & -- & 1.13 & 0.99 & -- & -- \\ 
1 & 7 & 23.61 & 36.70 & 12.80 & 11.41 & 11.20 & 11.17 & 11.02 \\ 
6 & 12 & 38.43 & 37.62 & 19.33 & 20.74 & 20.63 & 19.07 & 20.26 \\ 
12 & 18 & 54.22 & 38.44 & 25.57 & 27.81 & 27.45 & 26.06 & 27.86 \\ 
24 & 30 & 81.36 & 40.34 & 36.82 & 36.42 & 36.49 & 39.17 & 36.52 \\ 
\addlinespace
\multicolumn{9}{l}{\emph{Centred 81-day \ften{} mean (sfu)}} \\
$-$30 & 10 & 3.33 & -- & -- & 2.71 & 2.34 & -- & -- \\ 
1 & 41 & 9.58 & -- & -- & 8.16 & 7.50 & -- & -- \\ 
14 & 54 & 11.76 & -- & -- & 10.31 & 9.70 & -- & -- \\ 
54 & 94 & 16.78 & -- & -- & 16.25 & 16.09 & -- & -- \\ 
\bottomrule
\end{tabular}}
\end{table}

For the smoothed SSN, the autoregression on smoothed inputs (AR-A) reported as a one-step forecast has an RMSE of
1.13. The same model at an effective lead of one month has 11.41.
Only the second number is an error one month after the last observation. The first belongs to an effective lead of
minus five months, where most of the target window is already observed and even persistence has a small error.

The centred 81-day \ften{} mean behaves in the same way with a shift of 40 days. A forecast reported at a nominal
horizon of 54 days has an RMSE of 10.31\,sfu, against 16.25\,sfu for the same model at an effective lead of 54 days.

At equal effective lead, smoothed and raw inputs give similar errors. The pooled ratio of AR-B to AR-A stays within
about 2\% of 1 at the four main leads, and every interval includes 1 (ESM Table~S25).
With the sunspot record restricted to 1849 onwards, raw inputs are 2\% to 5\% better.
The networks give errors of similar size to the linear model.
\FloatBarrier

\subsection{Leakage Through Decomposition}
\label{sec:res-decomp}

A VMD that sees the test period lowers the apparent error several-fold, also on series to which a decomposition
can add no information, and a causal VMD leaves the error unchanged within a few per cent. The evidence below is for
the raw monthly SSN (Cycles 12--24), and ESM Section~S9 gives daily \ften{}. Every ratio is the pooled test RMSE of
a variant divided by that of the same model without decomposition. Unless stated otherwise the model is ridge
regression with $\alpha = 1000$ in the main variant.

\subsubsection{Mechanism}
\label{sec:res-mech}

The modes of a non-causal VMD depend on samples after the forecast origin, and the future-replacement test shows it
without any fitted model (Figure~\ref{fig:regimes}a).
With the origin 24 months into Cycle 20, replacing all later samples by noise changes the mode features in the
global regime and leaves them exactly unchanged in both causal regimes.
The separate-block regime fails the test as well, because the test block is decomposed at once and features early
in the block depend on samples later in it.

\begin{figure}[tp]
\centering
\includegraphics[width=12cm]{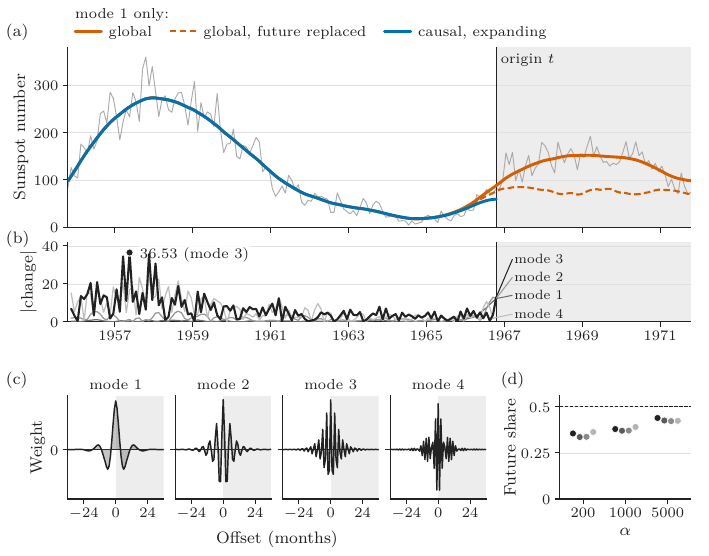}
\caption{The modes of a global decomposition depend on samples after the forecast origin, locally through a
two-sided filter and globally through the partition of the spectrum. (a) Monthly sunspot number (grey) around an
origin $t$ in Cycle 20 and the first mode from three decompositions: global (solid orange), global with every sample
after $t$ replaced by noise (dashed orange), and causal expanding-window (blue). (b) Absolute change of each global
mode inside the window of lagged features that ends at $t$ when the future is replaced. The changes extend far from
$t$ because the bands move. Their size depends on the noise drawn (largest value here 36.53), and the causal modes
do not change. (c) Impulse responses of the four global modes
against the offset in months. The shaded half acts on future samples. (d) Share of squared weight on future
samples for three values of $\alpha$ (modes 1--4, dark to light). The dashed line is the limit of a symmetric
filter with no weight at lag 0.}
\label{fig:modes}
\end{figure}

Two mechanisms act together (Figure~\ref{fig:modes}). The first is local. Each VMD mode is obtained by a
Wiener-type filter in the Fourier domain \citep{Dragomiretskiy2014}, which in the time domain is a symmetric
two-sided filter of the input.
On white noise such a filter reproduces each global mode almost exactly, and at $\alpha = 1000$ about three quarters
of its squared weight lies away from lag zero, half of it on later samples.
A larger $\alpha$ lowers the weight at lag zero, so the share on later samples grows.
The second is global. The centre frequencies of the filters are fitted to the whole span, so replacing the future
changes the spectrum, the bands move, and the modes change along the whole record, far from the origin as well
(Figure~\ref{fig:modes}b). The same adaptive partition makes the separate-block regime unstable
(Section~\ref{sec:res-instab}).
\citet{Simsek2026} describe the dependence on later samples through a boundary-violation metric.

\subsubsection{Global Decomposition and Controls}
\label{sec:res-global}

\begin{figure}[tp]
\centering
\includegraphics[width=12cm]{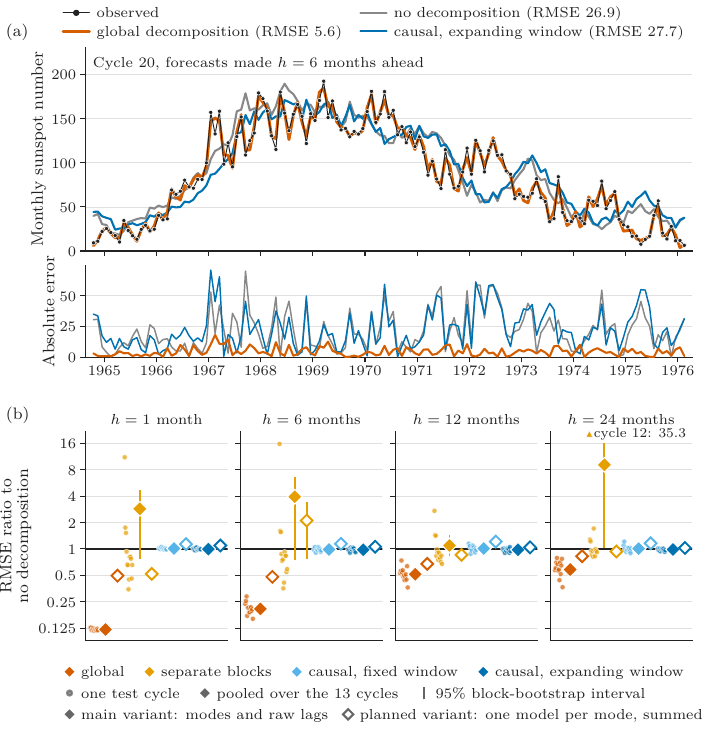}
\caption{A decomposition that sees the whole record lowers the apparent error in every one of the 13 test
cycles, in both variants of the model. A causal decomposition gives no gain: the main variant stays within a few per cent of 1,
and the planned variant is worse than no decomposition. Separate blocks make the error erratic. (a) Solar Cycle 20, the cycle with the median global ratio, forecast six months ahead in the
main variant: observed monthly sunspot number (black) and ridge forecasts without decomposition (grey), with the
global (orange) and with the causal expanding-window decomposition (blue), and below, their absolute errors. (b) RMSE
ratio to no decomposition for the four regimes and four horizons $h$. Filled: main variant (modes and raw lags),
chosen after the results were seen (deviation D21), with one point per test cycle and a diamond for the ratio pooled
over the cycles. Hollow: planned variant (one model per mode, forecasts summed), pre-specified in the protocol,
pooled ratio only. Bars: 95\% block-bootstrap interval. At one month the global ratio is 0.50 in the planned and
0.12 in the main variant. One cycle lies beyond the axis (arrowhead). $\alpha=1000$. Below 1 means lower apparent
error than without decomposition. ESM Table~S26 gives the values.}
\label{fig:leak}
\end{figure}

With the decomposition computed over the whole record, the forecast follows the observed series as no causal
forecast does, in every test cycle and at every horizon (Figure~\ref{fig:leak}).
At one month the pooled ratio is 0.50 in the planned variant and 0.12 in the main variant (ESM Table~S26).
Both are below 1 in all 13 cycles at every horizon, so the per-cycle Wilcoxon test gives its smallest possible
$p$ value throughout.

The size of the apparent gain is set by the decomposition and by the use of the modes, not by the data.
In the main variant the one-month ratio goes from about 0.04 to 0.24 as $\alpha$ goes from 200 to 5000
(ESM Figure~S4).
The gain requires mode features. In an exploratory control, raw lags fitted to the sum of the global modes gain
nothing.

In the planned variant the ratio of about one half has a direct explanation. With $K=4$ and no Lagrangian update the
modes do not sum to the series. The residual has an RMSE of 11.34 over the test months, and the one-step error of
the global forecast, 11.89, sits on that floor.
The ratio is therefore that of the VMD residual to the error of the undecomposed model, fixed by $\alpha$ and $K$,
as \citet{Simsek2026} found for their series.

\begin{figure}[tp]
\centering
\includegraphics[width=12cm]{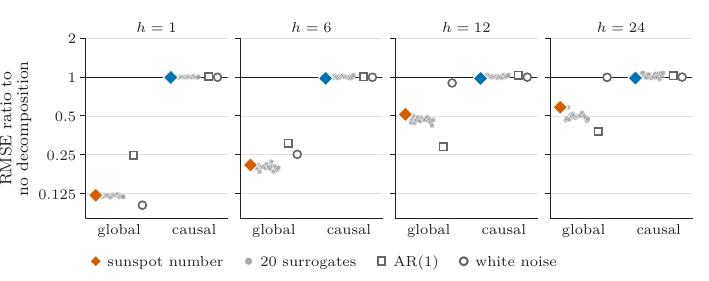}
\caption{The gain of the global decomposition is as large on series to which a decomposition can add no
information, so it is produced by the decomposition, not by the Sun. RMSE ratio to no decomposition for the global
and the causal expanding-window decomposition at four horizons $h$ (months): sunspot number (diamond), 20
phase-randomised surrogates (grey points), AR(1) series (square), and white noise (circle). Ridge regression, main
variant, $\alpha=1000$. Below 1: lower apparent error than without decomposition.}
\label{fig:controls}
\end{figure}

Series to which a decomposition can add no information show the same gain (Figure~\ref{fig:controls}).
The 20 phase-randomised surrogates give a median one-month ratio of 0.12, equal to that of the SSN, and follow it at
the other horizons (ESM Table~S26).
For a linear pipeline this agreement is expected, since the surrogates keep the spectrum, and it shows that the
apparent gain needs nothing beyond it.

For the AR(1) control the best causal forecast has a theoretical RMSE of 26.82 at one month, and the global variant
reports 6.56, an error no causal method can reach.
The undecomposed ridge model reaches 26.50 on the same months. Reading a ratio below 1 as leakage assumes such a
baseline, close to the best causal linear forecast.
White noise shows the gain only at short horizons, so at the horizons of solar-cycle work only surrogates with the
spectrum of the series serve as a control.
In the causal regimes no control shows a gain.

Over the three uses of the modes, three values of $\alpha$, and the two networks (ESM Figure~S4), the sign of the
effect depends on the regime, not on the use or on $\alpha$.
\citet{Jeon2026} propose an error that stays low and nearly flat with horizon as a sign of leakage. In our matrix
the profile is flat for some combinations and steep for others, so a flat profile can signal leakage, but a
steep one does not rule it out.

\FloatBarrier

\subsubsection{Separate Blocks}
\label{sec:res-instab}

Decomposing the fitting block and the test block separately does not remove the leakage, and with VMD it adds an
instability. In the planned variant the one-month ratio is 0.52, close to the global value and below 1 in all 13
cycles, in line with \citet{Jeon2026} and \citet{Simsek2026}.

In the main variant one cycle dominates. The variant beats no decomposition in 10 of 13 cycles, but Cycle 12
carries 91\% of the squared error, so the pooled one-month ratio is 2.9.
The cause is the partition of the spectrum. In the short test block of Cycle 12 the 11-year cycle moves to the
second mode, so a model fitted on one partition reads features from another. Extending the test block
backwards restores the usual partition and error, and the surrogates show the same instability (ESM Sections~S2
and S4).
A test block of two to three solar cycles is short for a decomposition with four modes.

\subsubsection{Causal Regimes}
\label{sec:res-causal}

With the decomposition recomputed from the past at every origin, VMD adds nothing, as \citet{Jeon2026} and
\citet{Simsek2026} found for their series. In the main variant all pooled ratios, at four horizons and two windows,
lie within about 2\% of 1, and the surrogates behave alike (Figure~\ref{fig:leak}b and ESM Table~S26).
Two of the eight intervals exclude 1, in opposite directions, and the better one does not recur at other values of
$\alpha$, so we read both as compatible with no effect.
For a linear model this neutrality is close to a tautology, since the modes of a window are nearly a linear
transformation of the same inputs.

The planned variant is worse than no decomposition, by 9\% at one month with the expanding window and by more with
the fixed window. Only part of this loss comes from the residual that a sum of mode forecasts cannot represent: with
a wavelet decomposition, which leaves no residual, the loss is still 3\% (ESM Table~S24).
Over all uses and values of $\alpha$, almost every causal cell that differs significantly from no decomposition is
worse than it.

\subsubsection{Networks and Other Decompositions}
\label{sec:res-nets}
\label{sec:other-decomp}

The LSTM and DLinear reproduce both results (ESM Table~S8). Every global ratio of every network variant is below 1,
and in the planned variant both networks sit on the residual floor of ridge regression, so a nonlinear model does not
dilute the leakage. Under the causal regimes no network gains more than a few per cent, although the wider intervals
of the LSTM do not exclude a gain of several per cent.

With the wavelet and CEEMDAN in place of VMD only the direction of the effect is kept (ESM Figure~S6). A global
decomposition lowers the apparent error with every method up to 12 months, by amounts that differ by a factor of
about 67 at one month, and with CEEMDAN the gain is gone at two years. Decomposed causally, no method changes the
error by more than about 2\%.
The future-replacement test still flags the global CEEMDAN where its apparent gain has vanished. The separate-block
instability is specific to VMD, since with the other two methods this regime follows the global one.

Boundary-corrected wavelet coefficients, which use only present and past samples, give no causal gain either. The
future-replacement test changes none of them, and with raw lags their ratios to no decomposition run from 0.998 to
1.019, as with causal VMD (ESM Table~S24).

\FloatBarrier

\subsection{Comparison with Re-Implemented Operational Methods}
\label{sec:res-refs}

\begin{figure}[tp]
\centering
\includegraphics[width=12cm]{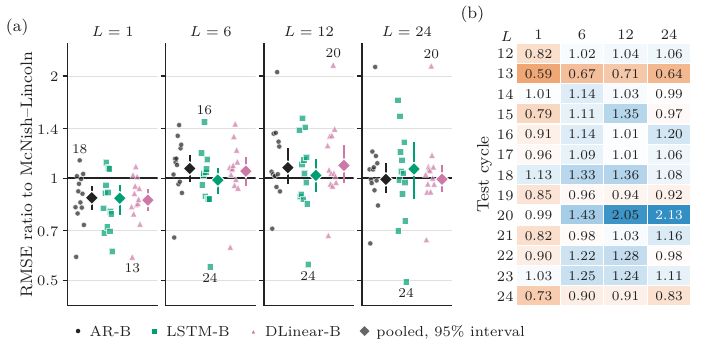}
\caption{At an effective lead of one month the three models have lower error than the plain McNish--Lincoln
forecast, which ignores the observed months of the target window. Completed with those months, the reference is
lower still (ESM Table~S23). From six months on no model is distinguishable from the plain form, and the spread
between cycles exceeds the difference between models. (a) RMSE ratio of AR-B, LSTM-B, and DLinear-B
to the plain McNish--Lincoln forecast (NOAA form) at four effective leads $L$ (months): one point per test cycle,
diamond = ratio pooled over the 13 cycles, bar = 95\% interval from resampling cycles. Labels name the extreme cycles. (b) The per-cycle ratio of AR-B for
every test cycle and lead. Below 1: lower error than McNish--Lincoln.}
\label{fig:refs}
\end{figure}

When model and reference have the same information date, and the reference uses the observed months of the target
window, no data-driven model beats a re-implemented McNish--Lincoln forecast of the 13-month smoothed SSN at any
lead (Figure~\ref{fig:refs}).

At one month the three raw-input models have RMSE ratios of about 0.87 to the plain NOAA form of McNish--Lincoln,
with intervals that exclude 1.
The advantage comes from the target window. One month ahead, six of its 13 months are already observed, and the
models read them while the plain reference does not (Figure~\ref{fig:lead}a shows such a window).
We therefore complete McNish--Lincoln as NOAA/SWPC completes its curve in the transition period
\citep{Miesch2024}, filling the target window with the observed months up to the information date and with
McNish--Lincoln forecasts after it. Beyond six months the two forms are identical.

Against the completed form no data-driven model is better at any lead (ESM Table~S23). At one month its pooled
RMSE is 10.40, below that of every model, and the ratio of AR-B to it is 1.08 [1.01, 1.15].
From six months on every interval includes 1 or lies above it.
The autoregression on smoothed inputs also beats the plain form at one month, because several smoothed lags together
carry information on the latest raw months, and the completed form beats it as well.
Among the references, the NOAA form of McNish--Lincoln is the strongest up to 12 months.

The comparison with our re-implementation of the NOAA/SWPC curve fit \citep{Miesch2024} is exploratory. For origins
at least three years into the cycle, a subset chosen after the results were seen, the fitted cycle shape has a lower
pooled error than the three models at one and two years. The interval excludes 1 for AR-B at both leads and for
DLinear-B at two years. For origins from two years into the cycle, as in operational practice, the models are
better than the curve one month ahead, and at one and two years no forecast is distinguishable from it (ESM
Section~S10).
\FloatBarrier

\subsection{What the Intervals Resolve}
\label{sec:res-power}

The comparisons that involve no leakage are bounded by their intervals, not resolved. Where the two forecasts share
most of their errors the intervals are narrow, about 5\% on either side of 1 for a causal decomposition against
none. Where they do not, they are wide, reaching from 0.87 to 1.28 for a model against McNish--Lincoln from 6 to 24
months (ESM Table~S25).

Selection on the test cycles produces differences of the same size as those left open. Choosing the lags and penalty
of the undecomposed ridge model on the test cycles instead of on validation lowers its pooled RMSE at six months by
about 4\% (ESM Section~S6).
A gain of a few per cent reported for a variant chosen on the test period therefore cannot be told apart from
selection \citep{White2000}.

\subsection{The Reserve, 2023 to 2026}
\label{sec:res-reserve}

The reserve is a single test block, the rise and maximum of Cycle 25 from January 2023 to the end of the data copy,
with validation on Cycles 23 and 24 and models refitted on everything before 2023. A fraction of one cycle gives
descriptive results only (ESM Section~S14).

The lead shift reappears. The autoregression on smoothed inputs reported as a 12-month forecast has about the error of
the raw-input model at six months, 19.6 against 19.3, and a true 12-month lead costs 22.0.
\ften{} behaves in the same way. At equal effective lead the two input sets differ by less than one sfu, so a
forecast reported as 40 days ahead has the error of one made at the last observation.
Beyond one year, near the maximum of the cycle, the error of the raw-input model barely grows with lead, and
the shift cannot be read there.

The decomposition results reappear as well. In the main variant the global decomposition lowers the one-month error
to 0.11 of that without decomposition, as over the 13 cycles, and both causal regimes stay within a few per cent of
1 at every horizon.
The separate-block regime is again unstable. Its decomposition of the short test block did not converge, and its
error is several times that without decomposition.
In the planned variant the causal regimes are worse than no decomposition.

McNish--Lincoln is the strongest forecast from six months on. Its NOAA form has the lowest error of all at 6 and 12
months, and its single-coefficient form at 24 months. At one month the raw-input autoregression is lower than the plain
NOAA form by about a tenth, with an interval that includes 1. The completed form was not evaluated on the reserve.
None of the reserve results contradicts the rolling origin.

\section{Discussion}
\label{sec:discussion}

\subsection{The Horizon Label on a Centred-Smoothed Target}
\label{sec:disc-lead}

For anyone who compares forecasts, the first result is a rule of bookkeeping. Two errors on a smoothed index can be
compared only at the same effective lead (Equation~(\ref{eq:shift})). At short horizons the difference is large
enough to reverse any ranking of models made across the two conventions (Figure~\ref{fig:lead}).

The nominal horizon $h$ counts the months from the last observation to the end of the averaging window. We measure
the lead to its centre instead, because the smoothed value is assigned to the central month and because the end of
the window says little about how much of the target is unknown. By Equation~(\ref{eq:smooth}), at $h=1$ only 1/24 of
the weight falls on months not yet observed.
For $h \le 6$ months, or $h \le 40$ days, the task is largely the completion of an average from known terms, a
useful task and the one that \citet{Podladchikova2012} and \citet{Petrova2021} address.
Either convention serves if it is stated, but errors reported under different conventions cannot be compared, and
neither can a model and a reference forecast with different information dates.
Among the cited studies whose text we could read, three take the 13-month smoothed sunspot number as a target and
two of them forecast it one step ahead (ESM Section~S13). Where forecasts are issued years ahead, as for the
amplitude of a cycle, six months matter little.

\subsection{Decomposition}
\label{sec:disc-decomp}

For anyone who builds a hybrid model, the second result is that the place of the decomposition decides the outcome,
and the model that reads the modes does not (Figure~\ref{fig:leak}b). This extends the conclusion of
\citet{Jeon2026} and \citet{Simsek2026} to the sunspot number, and three points are specific to this work.

First, surrogates with the spectrum of the sunspot number and nothing else to learn reproduce the apparent gain at
the same size (Figure~\ref{fig:controls}), so such a gain is a property of the pipeline, not of the Sun.

Second, the size of the apparent gain says nothing about the data either. It is set by the bandwidth and number of
the modes, by how they enter the model, and by the method. For the design that sums one forecast per mode, it equals
the part of the series that the modes leave out.
The spread between methods, from a ratio near 0.01 for the wavelet to about 0.6 for CEEMDAN at one month, fits our
diagnostics. On white noise, a two-sided linear filter explains all of the wavelet and global VMD components, and a
regression on their lags can partly invert it. It explains only 57\% to 85\% of the CEEMDAN components, although
these carry a comparable share of later samples (ESM Section~S17). Among the linear methods the gain grows with the bandwidth of
the components, and the finest wavelet detail is a half-band filter.
A small apparent gain is therefore no sign of a clean pipeline, and the future-replacement test flags all three
methods alike.

Third, decomposing the fitting and test blocks separately is no remedy. It keeps the gain in most cycles and fails
badly in a few, an instability of the decomposition of short blocks that a single train--test split cannot reveal.

For causal decomposition the intervals give a bound, not a demonstration of equivalence, which needs a margin
stated in advance and an interval inside it \citep{Schuirmann1987,Lakens2017}.
For ridge regression and DLinear, a gain or loss from causal VMD beyond about 6\% is excluded, and smaller effects
are not resolved. The LSTM intervals cannot exclude gains of several per cent, and with CEEMDAN and the
boundary-corrected wavelet only ridge regression was tested.
The loss of the planned variant is a property of that design, which cannot represent the residual of the
decomposition, and not a cost of causal decomposition in general.

\subsection{A Minimum Reporting Protocol}
\label{sec:disc-protocol}

The following items are a minimum for a data-driven forecast of a solar activity index that uses a smoothed target,
a signal decomposition, or both. They extend the checklists of \citet{Jeon2026} and \citet{Simsek2026} to centred
smoothing, test blocks of a few dominant periods, and a record of about a dozen cycles, in line with general
recommendations on forecast evaluation and on leakage
\citep{Hewamalage2023,KapoorNarayanan2023,Kaufman2012,Liemohn2018}.

\begin{enumerate}
  \item \emph{Information date.} State, for every input, the latest raw observation that enters it, directly or
        through a derived quantity, and the information date of the forecast.
  \item \emph{Effective lead time.} Report every error at its effective lead time, next to the nominal horizon if
        the two differ, and mark results at zero or negative effective lead as such.
  \item \emph{Future-replacement test.} Replace all samples after a forecast origin by noise, recompute the features
        used at that origin through the complete pipeline, and report whether any of them changes. Any change
        signals leakage, and its size does not measure it.
  \item \emph{Place and settings of the decomposition.} State the span of data of every decomposition relative to
        the forecast origin, the method and its settings, and the number of decompositions that did not converge.
  \item \emph{Undecomposed reference.} Report the same model without decomposition, selected in the same way and
        scored on the same test months, and give each decomposition variant as a ratio to it.
  \item \emph{Surrogate control.} Pass phase-randomised surrogates of the series through the same pipeline. A ratio
        clearly below 1 on the surrogates indicates leakage, provided the undecomposed model is close to the best
        causal linear forecast, as the AR(1) control can show. For a linear pipeline the surrogates are expected to
        agree with the series, and agreement shows that the gain needs nothing beyond the spectrum.
  \item \emph{Reference forecasts with the same information date.} Compare with persistence, climatology,
        McNish--Lincoln, and, once the cycle is well under way, a fit of the cycle shape of the kind used
        operationally by NOAA/SWPC.
        Up to an effective lead of six months, let the reference use the months of the target window already
        observed, as the model does. Choose the reference in the same way as the model.
  \item \emph{Rolling origin and per-cycle results.} Evaluate over several test cycles and report, with the pooled
        score, the median per-cycle ratio and the largest share of one cycle.
  \item \emph{Intervals.} Give an interval for every ratio, and report the result chosen on validation next to the
        best result on the test cycles.
\end{enumerate}

Items 1, 2, and 7 concern the smoothing, items 3 to 6 the decomposition, and items 8 and 9 the short record.
Item 3 costs least, since it needs no fitted model, and it covers decomposition, smoothing, normalisation, and gap
filling at once (Figure~\ref{fig:regimes}).

A reader can apply the items to a published result without rerunning it. First, convert the horizon to an effective
lead. A one-step forecast of the 13-month smoothed sunspot number, for example, is made at an effective lead of $-5$
months. Second, find where the decomposition was computed. If it spans the test period, or its span is not stated,
the reported gain is no evidence for the decomposition, whatever its size. Third, set the error beside that of
persistence and McNish--Lincoln at the same effective lead, as in item 7. The code released with this paper computes
the effective lead and these references for any test period. ESM Section~S13 records which of these points the
cited forecasting studies state, without assessing them.

\subsection{Limitations}
\label{sec:disc-limits}

The first limitation is scope. The main results are for VMD with four modes and mostly for ridge regression. With
eight modes, a wavelet transform, and CEEMDAN the causal result holds, but the size of the apparent gain changes
widely, so no size reported here transfers to another method or setting (ESM Section~S11).
Adjusted \ften{} and the sunspot record from 1849 onwards leave the lead shift and the decomposition results
unchanged.
The surrogates are plain Fourier surrogates, Gaussian and without the asymmetry of the solar cycle.
The \ften{} part rests on three test cycles and on the daily flux with radio bursts left in, on which the
undecomposed model does not improve on persistence one day ahead. It illustrates the two effects but supports no
inference about their size.

The second limitation is the status of the protocol.
It is a dated record of decisions, an audit trail, and not a safeguard. It was hashed on 7 December 2026, shortly
before the final runs, and the deviation log was deposited and the reserve evaluated once on 8 December.
It is not a preregistration. Pilot experiments had used a test period, 1968 to 2022, that overlaps the last five of
our 13 test cycles, and 13 of the 26 logged deviations followed test results (ESM Section~S12).
These deviations changed the main decomposition variant, added analyses, corrected the reference forecasts, and
fixed the plan of the reserve evaluation. Six of these later additions enter the conclusions
(Section~\ref{sec:methods}), but none changed one of our models, its grid, or its selection rule.
Two bear on headline numbers. The main variant was changed, and the planned value is given beside it. The
references were corrected by adding the NOAA form of McNish--Lincoln and its completed form, against which no model
is better.
The conclusions least exposed to these choices are those that hold in both variants and on the reserve.
McNish--Lincoln and the NOAA/SWPC curve are our re-implementations of published methods, not archived forecasts,
so the comparison is with the methods, not with the forecasts issued at the time.
The comparisons with the NOAA/SWPC curve and in the metrics of \citet{Jeon2026} and \citet{Simsek2026} are
exploratory.

The third limitation is the inference.
No correction for multiple comparisons is applied. The per-cycle test treats cycles with nested training sets as
independent, and percentile intervals from about 13 resampling units are approximate and tend to be too narrow.
The lead shift follows from the definition of the
target and needs no test. The global gain appears in every cycle and in both variants, which needs no assumption
about independence, and it appears again on the surrogates and on the reserve. The absence of a causal gain, and that no model
beats the completed McNish--Lincoln forecast, are bounds, and their width is what the approximate intervals affect
most. The reserve was evaluated once, with its plan published beforehand, but it covers a fraction of one cycle, so
it is a check of consistency, not further evidence.

\section{Conclusions}
\label{sec:conclusions}

We examined how two common choices change the reported error of data-driven forecasts of the sunspot number and of
\ften{}: scoring on a centred-smoothed target, and decomposing the series with VMD. Three conclusions follow for
those who build or review such forecasts.

The horizon of a forecast on a centred-smoothed index must be labelled by its effective lead time.
A nominal horizon $h$ on the 13-month smoothed sunspot number is an effective lead of $h-6$ months, and on the
centred 81-day \ften{} mean of $h-40$ days. The same linear model has an RMSE of 1.13 when reported one step ahead
and of 11.41 one month after the last observation.
Errors quoted under the two conventions are not comparable, and a reference forecast is comparable with a model
only when both have the same information date.

An apparent gain from a VMD that sees the test period is produced by the decomposition.
One month ahead, the RMSE ratio of ridge regression to no decomposition is 0.50 in the planned variant, which sums
one forecast per mode. It is 0.12 in the main variant, chosen after the results were seen, which reads the modes and
the raw series together. Phase-randomised surrogates give the same values, and DLinear and an LSTM show the same effect.
Decomposing fitting and test blocks separately is no remedy. With VMD and four modes it keeps the gain in most
cycles and fails in single cycles where a short test block is partitioned differently. With eight modes the failure
is weaker, and with the wavelet and CEEMDAN the regime follows the global one.

A causal VMD gives no gain to the models tested. With modes and raw lags as inputs the error of ridge regression
changes by about 2\% at most, DLinear behaves alike, and the wider intervals of the LSTM leave a gain of several per
cent open. Summing one forecast per mode makes the error worse.
A wavelet transform, also with boundary-corrected coefficients, and CEEMDAN confirm the causal result with ridge
regression, while the size of the apparent gain of a global decomposition changes widely between methods.
A future-replacement test on the feature pipeline separates the cases without fitting any model. It flags every
global decomposition, CEEMDAN included, whose apparent gain is gone at two years, so the absence of an apparent gain
does not show the absence of leakage.
For \ften{} both effects appear as well.

A record of 13 cycles bounds differences between forecasts and does not resolve small ones.
At equal information dates no data-driven model beats a re-implemented McNish--Lincoln forecast that uses the
observed months of the target window. One month ahead the models beat the plain form, which ignores those months,
with ratios of about 0.87. Their one-month gain therefore comes from the observed part of the target window and not
from a better model of the cycle.
Late in the cycle, in an exploratory comparison, a fit of the cycle shape has lower pooled error than the models at
leads of one and two years, significantly so for some of them.
At longer leads, and for a causal decomposition against none, the intervals exclude large effects and leave effects
of a few per cent open.

The reporting protocol of Section~\ref{sec:disc-protocol} lists what a study should state for these points to be
checked. On the reserve from January 2023 onwards, evaluated once and covering the rise and maximum of Cycle 25,
the lead shift and the leakage of a global decomposition reappear, and a causal decomposition again gives no gain.

\section*{Acknowledgements}
Sunspot data from the World Data Center SILSO, Royal Observatory of Belgium, Brussels. \ften{} data from the
Dominion Radio Astrophysical Observatory (National Research Council Canada and Natural Resources Canada), as
distributed by CelesTrak.

\section*{Data Availability}
The monthly mean and 13-month smoothed total sunspot numbers (version 2.0) are available from WDC-SILSO
(\url{https://www.sidc.be/SILSO/datafiles}); the daily observed and adjusted \ften{} values are available from
CelesTrak (\url{https://celestrak.org/SpaceData/SW-All.csv}). The files were retrieved on 7 December 2026. They are not
redistributed: a script in the code repository downloads them and checks the SHA-256 digest of the rows dated before
January 2023, the rows the rolling origin reads; the later rows, read once for the reserve, are revised by the
providers and are not checked.

\section*{Code Availability}
All code, the protocol as written before the final runs with its SHA-256 digest, the deviation log (D1 to D26) and the result files from which every
number in this article is taken (each number carries a source comment in the \LaTeX{} source) are available at
\url{https://github.com/tardellirs/solar-forecast-leakage} and archived on Zenodo \citep[version 1.2.0;][]{StekelCode2026}; the saved test predictions are regenerated by the code. The repository includes the
re-implementations of the NOAA form of McNish--Lincoln and of the NOAA/SWPC curve, and unit tests of the VMD
implementation against the reference code. The ridge and lead-curve experiments ran on a laptop (Python 3.14,
NumPy 2.4, SciPy 1.17); the network runs used Python 3.12 and PyTorch 2.15 on CPU, and those of the decomposition experiment took
about 564 CPU hours.
The protocol and the deviation log were deposited on Zenodo on 8 December 2026, before the reserve was evaluated
\citep{StekelProtocol2026}.
The reserve from January 2023 onwards was evaluated once, on 8 December 2026, with the plan published in the
repository beforehand (D24); its results are in the repository with that date.

\section*{Declarations}
\paragraph{Funding.} This research received no external funding.
\paragraph{Competing interests.} The author declares no competing interests.
\paragraph{Author contributions.} T.R.C. Stekel is the sole author and carried out all parts of the work.
\paragraph{Use of AI tools.} Large language models assisted with code and analysis, as described in
Section~\ref{sec:methods}.

\bibliography{ms}

\begin{thebibliography}{52}
\providecommand{\natexlab}[1]{#1}
\providecommand{\url}[1]{\texttt{#1}}
\expandafter\ifx\csname urlstyle\endcsname\relax
  \providecommand{\doi}[1]{doi: #1}\else
  \providecommand{\doi}{doi: \begingroup \urlstyle{rm}\Url}\fi

\bibitem[Benson et~al.(2020)Benson, Pan, Prasad, Gary, and Hu]{Benson2020}
B.~Benson, W.~Pan, A.~Prasad, G.~Gary, and Q.~Hu.
\newblock Forecasting solar cycle 25 using deep neural networks.
\newblock \emph{Solar Physics}, 295\penalty0 (5):\penalty0 65, 2020.
\newblock \doi{10.1007/s11207-020-01634-y}.

\bibitem[Carvalho et~al.(2020)Carvalho, Moraes, Braga, and
  Mendes]{Carvalho2020}
Vin{\'i}cius~R. Carvalho, M{\'a}rcio F.~D. Moraes, Ant{\^o}nio~P. Braga, and
  Eduardo M. A.~M. Mendes.
\newblock Evaluating five different adaptive decomposition methods for {EEG}
  signal seizure detection and classification.
\newblock \emph{Biomedical Signal Processing and Control}, 62:\penalty0 102073,
  2020.
\newblock \doi{10.1016/j.bspc.2020.102073}.

\bibitem[{\c{C}}etinkaya et~al.(2026){\c{C}}etinkaya, Aykut, and
  Dursun]{Cetinkaya2026}
Ali {\c{C}}etinkaya, Ercan Aykut, and Bahtiyar Dursun.
\newblock Look-ahead bias in wind speed forecasting: A strictly causal
  evaluation of {VMD}-based hybrid ensembles.
\newblock \emph{Forecasting}, 8\penalty0 (6):\penalty0 116, 2026.
\newblock \doi{10.3390/forecast8060116}.

\bibitem[Chen et~al.(2023)Chen, Lu, He, Sun, Huang, Wang, and
  Yang]{Chen2023TSI}
Hongkang Chen, Tieding Lu, Xiaoxing He, Xiwen Sun, Jiahui Huang, Jie Wang, and
  Shengbo Yang.
\newblock An improved {DFVMD-LSTM} hybrid time series model for predicting
  total solar irradiance.
\newblock \emph{Acta Geodynamica et Geomaterialia}, 20\penalty0 (4):\penalty0
  139--153, 2023.
\newblock \doi{10.13168/AGG.2023.0013}.

\bibitem[Clette et~al.(2023)Clette, Lef{\`e}vre, Chatzistergos, Hayakawa,
  Carrasco, Arlt, Cliver, Dudok~de Wit, Friedli, Karachik, Kopp, Lockwood,
  Mathieu, Mu{\~n}oz-Jaramillo, Owens, Pesnell, Pevtsov, Svalgaard, Usoskin,
  van Driel-Gesztelyi, and Vaquero]{Clette2023}
F.~Clette, L.~Lef{\`e}vre, T.~Chatzistergos, H.~Hayakawa, V.~M.~S. Carrasco,
  R.~Arlt, E.~W. Cliver, T.~Dudok~de Wit, T.~K. Friedli, N.~Karachik, G.~Kopp,
  M.~Lockwood, S.~Mathieu, A.~Mu{\~n}oz-Jaramillo, M.~Owens, D.~Pesnell,
  A.~Pevtsov, L.~Svalgaard, I.~G. Usoskin, L.~van Driel-Gesztelyi, and J.~M.
  Vaquero.
\newblock Recalibration of the sunspot-number: Status report.
\newblock \emph{Solar Physics}, 298\penalty0 (3):\penalty0 44, 2023.
\newblock \doi{10.1007/s11207-023-02136-3}.

\bibitem[Clette and Lef{\`e}vre(2016)]{CletteLefevre2016}
Fr{\'e}d{\'e}ric Clette and Laure Lef{\`e}vre.
\newblock The new sunspot number: Assembling all corrections.
\newblock \emph{Solar Physics}, 291\penalty0 (9-10):\penalty0 2629--2651, 2016.
\newblock \doi{10.1007/s11207-016-1014-y}.

\bibitem[Clette et~al.(2024)Clette, Jain, and Podladchikova]{Clette2024ML}
Fr{\'e}d{\'e}ric Clette, Shantanu Jain, and Tatiana Podladchikova.
\newblock The {McNish} and {Lincoln} solar-activity predictions: The method and
  its performance.
\newblock \emph{Solar Physics}, 299\penalty0 (2):\penalty0 22, 2024.
\newblock \doi{10.1007/s11207-024-02266-2}.

\bibitem[Dragomiretskiy and Zosso(2014)]{Dragomiretskiy2014}
Konstantin Dragomiretskiy and Dominique Zosso.
\newblock Variational mode decomposition.
\newblock \emph{IEEE Transactions on Signal Processing}, 62\penalty0
  (3):\penalty0 531--544, 2014.
\newblock \doi{10.1109/TSP.2013.2288675}.

\bibitem[Du et~al.(2017)Du, Zhao, and Lei]{Du2017}
Kongchang Du, Ying Zhao, and Jiaqiang Lei.
\newblock The incorrect usage of singular spectral analysis and discrete
  wavelet transform in hybrid models to predict hydrological time series.
\newblock \emph{Journal of Hydrology}, 552:\penalty0 44--51, 2017.
\newblock \doi{10.1016/j.jhydrol.2017.06.019}.

\bibitem[Emmert et~al.(2021)Emmert, Drob, Picone, Siskind, Jones, Mlynczak,
  Bernath, Chu, Doornbos, Funke, Goncharenko, Hervig, Schwartz, Sheese, Vargas,
  Williams, and Yuan]{Emmert2021}
J.~T. Emmert, D.~P. Drob, J.~M. Picone, D.~E. Siskind, M.~Jones, M.~G.
  Mlynczak, P.~F. Bernath, X.~Chu, E.~Doornbos, B.~Funke, L.~P. Goncharenko,
  M.~E. Hervig, M.~J. Schwartz, P.~E. Sheese, F.~Vargas, B.~P. Williams, and
  T.~Yuan.
\newblock {NRLMSIS} 2.0: A whole-atmosphere empirical model of temperature and
  neutral species densities.
\newblock \emph{Earth and Space Science}, 8\penalty0 (3):\penalty0
  e2020EA001321, 2021.
\newblock \doi{10.1029/2020EA001321}.

\bibitem[Guo et~al.(2026)Guo, Wang, Shi, Sun, and He]{Guo2026}
Yang Guo, Boyang Wang, Xueshu Shi, Jian Sun, and Jiaxing He.
\newblock Medium-term forecasting of solar {F10.7} using {VMD-SOBI-DLinear}
  hybrid model.
\newblock \emph{Solar Physics}, 301\penalty0 (4):\penalty0 64, 2026.
\newblock \doi{10.1007/s11207-026-02656-8}.

\bibitem[Hathaway(2015)]{Hathaway2015}
David~H. Hathaway.
\newblock The solar cycle.
\newblock \emph{Living Reviews in Solar Physics}, 12\penalty0 (1):\penalty0 4,
  2015.
\newblock \doi{10.1007/lrsp-2015-4}.

\bibitem[Hathaway et~al.(1994)Hathaway, Wilson, and Reichmann]{Hathaway1994}
David~H. Hathaway, Robert~M. Wilson, and Edwin~J. Reichmann.
\newblock The shape of the sunspot cycle.
\newblock \emph{Solar Physics}, 151\penalty0 (1):\penalty0 177--190, 1994.
\newblock \doi{10.1007/BF00654090}.

\bibitem[Hewamalage et~al.(2023)Hewamalage, Ackermann, and
  Bergmeir]{Hewamalage2023}
Hansika Hewamalage, Klaus Ackermann, and Christoph Bergmeir.
\newblock Forecast evaluation for data scientists: common pitfalls and best
  practices.
\newblock \emph{Data Mining and Knowledge Discovery}, 37\penalty0 (2):\penalty0
  788--832, 2023.
\newblock \doi{10.1007/s10618-022-00894-5}.
\newblock Published online December 2022.

\bibitem[Hochreiter and Schmidhuber(1997)]{HochreiterSchmidhuber1997}
Sepp Hochreiter and J{\"u}rgen Schmidhuber.
\newblock Long short-term memory.
\newblock \emph{Neural Computation}, 9\penalty0 (8):\penalty0 1735--1780, 1997.
\newblock \doi{10.1162/neco.1997.9.8.1735}.

\bibitem[Jeon et~al.(2026)Jeon, Heo, Joo, Kim, and Kim]{Jeon2026}
ByungKi Jeon, JaeHyeok Heo, HongJin Joo, Deukwon Kim, and JongKyu Kim.
\newblock Data leakage from full-series signal decomposition inflates the
  reported accuracy of short-term energy forecasting hybrids: A
  leakage-controlled re-evaluation.
\newblock \emph{International Journal of Energy Research}, 2026\penalty0
  (1):\penalty0 4433079, 2026.
\newblock \doi{10.1155/er/4433079}.

\bibitem[Kapoor and Narayanan(2023)]{KapoorNarayanan2023}
Sayash Kapoor and Arvind Narayanan.
\newblock Leakage and the reproducibility crisis in machine-learning-based
  science.
\newblock \emph{Patterns}, 4\penalty0 (9):\penalty0 100804, 2023.
\newblock \doi{10.1016/j.patter.2023.100804}.

\bibitem[Kaufman et~al.(2012)Kaufman, Rosset, Perlich, and
  Stitelman]{Kaufman2012}
Shachar Kaufman, Saharon Rosset, Claudia Perlich, and Ori Stitelman.
\newblock Leakage in data mining: Formulation, detection, and avoidance.
\newblock \emph{ACM Transactions on Knowledge Discovery from Data}, 6\penalty0
  (4):\penalty0 1--21, 2012.
\newblock \doi{10.1145/2382577.2382579}.

\bibitem[Kelso(2026)]{CelesTrak}
T.~S. Kelso.
\newblock {CelesTrak} space weather data (file {SW-All.csv}) and space weather
  data documentation.
\newblock CelesTrak, 2026.
\newblock URL \url{https://celestrak.org/SpaceData/SpaceWx-format.php}.
\newblock Data file: https://celestrak.org/SpaceData/SW-All.csv. F10.7 observed
  and adjusted values originate from the Canadian space weather service
  (spaceweather.gc.ca).

\bibitem[Lahiri(2003)]{Lahiri2003}
S.~N. Lahiri.
\newblock \emph{Resampling Methods for Dependent Data}.
\newblock Springer Series in Statistics. Springer, New York, 2003.
\newblock \doi{10.1007/978-1-4757-3803-2}.

\bibitem[Lakens(2017)]{Lakens2017}
Dani{\"e}l Lakens.
\newblock Equivalence tests: A practical primer for t tests, correlations, and
  meta-analyses.
\newblock \emph{Social Psychological and Personality Science}, 8\penalty0
  (4):\penalty0 355--362, 2017.
\newblock \doi{10.1177/1948550617697177}.

\bibitem[Lee(2020)]{Lee2020}
Taesam Lee.
\newblock {EMD} and {LSTM} hybrid deep learning model for predicting sunspot
  number time series with a cyclic pattern.
\newblock \emph{Solar Physics}, 295\penalty0 (6):\penalty0 82, 2020.
\newblock \doi{10.1007/s11207-020-01653-9}.

\bibitem[Liemohn et~al.(2018)Liemohn, McCollough, Jordanova, Ngwira, Morley,
  Cid, Tobiska, Wintoft, Ganushkina, Welling, et~al.]{Liemohn2018}
Michael~W. Liemohn, James~P. McCollough, Vania~K. Jordanova, Chigomezyo~M.
  Ngwira, Steven~K. Morley, Consuelo Cid, W.~Kent Tobiska, Peter Wintoft,
  Natalia~Yu. Ganushkina, Daniel~T. Welling, et~al.
\newblock Model evaluation guidelines for geomagnetic index predictions.
\newblock \emph{Space Weather}, 16\penalty0 (12):\penalty0 2079--2102, 2018.
\newblock \doi{10.1029/2018SW002067}.

\bibitem[Luo et~al.(2021)Luo, Zhu, Zhu, Chien, and Liang]{Luo2021}
Junqi Luo, Liucun Zhu, Hongbing Zhu, Wei Chien, and Jiahai Liang.
\newblock A new approach for the 10.7-cm solar radio flux forecasting: Based on
  empirical mode decomposition and {LSTM}.
\newblock \emph{International Journal of Computational Intelligence Systems},
  14\penalty0 (1):\penalty0 1742, 2021.
\newblock \doi{10.2991/ijcis.d.210602.001}.

\bibitem[McNish and Lincoln(1949)]{McNishLincoln1949}
A.~G. McNish and J.~V. Lincoln.
\newblock Prediction of sunspot numbers.
\newblock \emph{Eos, Transactions American Geophysical Union}, 30\penalty0
  (5):\penalty0 673--685, 1949.
\newblock \doi{10.1029/TR030i005p00673}.

\bibitem[Miesch(2024)]{Miesch2024}
M.~Miesch.
\newblock Solar cycle progression updated prediction (experimental): Validation
  document.
\newblock Technical report, NOAA Space Weather Prediction Center, 2024.
\newblock URL
  \url{https://spaceweather.gov/sites/default/files/images/solar_cycle_experimental_prediction_validation.pdf}.

\bibitem[Nandy(2021)]{Nandy2021}
Dibyendu Nandy.
\newblock Progress in solar cycle predictions: Sunspot cycles 24--25 in
  perspective.
\newblock \emph{Solar Physics}, 296\penalty0 (3):\penalty0 54, 2021.
\newblock \doi{10.1007/s11207-021-01797-2}.

\bibitem[Orphanides and van Norden(2002)]{Orphanides2002}
Athanasios Orphanides and Simon van Norden.
\newblock The unreliability of output-gap estimates in real time.
\newblock \emph{Review of Economics and Statistics}, 84\penalty0 (4):\penalty0
  569--583, 2002.
\newblock \doi{10.1162/003465302760556422}.

\bibitem[Percival and Walden(2000)]{PercivalWalden2000}
Donald~B. Percival and Andrew~T. Walden.
\newblock \emph{Wavelet Methods for Time Series Analysis}.
\newblock Cambridge University Press, Cambridge, 2000.
\newblock \doi{10.1017/CBO9780511841040}.

\bibitem[Petrova et~al.(2021)Petrova, Podladchikova, Veronig, Lemmens,
  Bastida~Virgili, and Flohrer]{Petrova2021}
Elena Petrova, Tatiana Podladchikova, Astrid~M. Veronig, Stijn Lemmens,
  Benjamin Bastida~Virgili, and Tim Flohrer.
\newblock Medium-term predictions of {F10.7} and {F30} cm solar radio flux with
  the adaptive {Kalman} filter.
\newblock \emph{The Astrophysical Journal Supplement Series}, 254\penalty0
  (1):\penalty0 9, 2021.
\newblock \doi{10.3847/1538-4365/abef6d}.

\bibitem[Petrovay(2020)]{Petrovay2020}
Krist{\'o}f Petrovay.
\newblock Solar cycle prediction.
\newblock \emph{Living Reviews in Solar Physics}, 17\penalty0 (1):\penalty0 2,
  2020.
\newblock \doi{10.1007/s41116-020-0022-z}.

\bibitem[Picone et~al.(2002)Picone, Hedin, Drob, and Aikin]{Picone2002}
J.~M. Picone, A.~E. Hedin, D.~P. Drob, and A.~C. Aikin.
\newblock {NRLMSISE-00} empirical model of the atmosphere: Statistical
  comparisons and scientific issues.
\newblock \emph{Journal of Geophysical Research: Space Physics}, 107\penalty0
  (A12):\penalty0 1468, 2002.
\newblock \doi{10.1029/2002JA009430}.

\bibitem[Podladchikova and Van~der Linden(2012)]{Podladchikova2012}
Tatiana Podladchikova and Ronald Van~der Linden.
\newblock A {Kalman} filter technique for improving medium-term predictions of
  the sunspot number.
\newblock \emph{Solar Physics}, 277\penalty0 (2):\penalty0 397--416, 2012.
\newblock \doi{10.1007/s11207-011-9899-y}.

\bibitem[Politis and Romano(1992)]{PolitisRomano1992}
Dimitris~N. Politis and Joseph~P. Romano.
\newblock A circular block-resampling procedure for stationary data.
\newblock In Raoul LePage and Lynne Billard, editors, \emph{Exploring the
  Limits of Bootstrap}, pages 263--270. Wiley, New York, 1992.

\bibitem[Quilty and Adamowski(2018)]{Quilty2018}
John Quilty and Jan Adamowski.
\newblock Addressing the incorrect usage of wavelet-based hydrological and
  water resources forecasting models for real-world applications with best
  practices and a new forecasting framework.
\newblock \emph{Journal of Hydrology}, 563:\penalty0 336--353, 2018.
\newblock \doi{10.1016/j.jhydrol.2018.05.003}.

\bibitem[Schreiber and Schmitz(2000)]{SchreiberSchmitz2000}
Thomas Schreiber and Andreas Schmitz.
\newblock Surrogate time series.
\newblock \emph{Physica D: Nonlinear Phenomena}, 142\penalty0 (3-4):\penalty0
  346--382, 2000.
\newblock \doi{10.1016/S0167-2789(00)00043-9}.

\bibitem[Schuirmann(1987)]{Schuirmann1987}
Donald~J. Schuirmann.
\newblock A comparison of the two one-sided tests procedure and the power
  approach for assessing the equivalence of average bioavailability.
\newblock \emph{Journal of Pharmacokinetics and Biopharmaceutics}, 15\penalty0
  (6):\penalty0 657--680, 1987.
\newblock \doi{10.1007/BF01068419}.

\bibitem[{\c{S}}im{\c{s}}ek et~al.(2026){\c{S}}im{\c{s}}ek, Do{\u{g}}an, and
  Ta{\c{s}}k{\i}ran]{Simsek2026}
Merve {\c{S}}im{\c{s}}ek, U{\u{g}}ur Do{\u{g}}an, and Murat Ta{\c{s}}k{\i}ran.
\newblock Analysis of information leakage in decomposition-based {GNSS}
  coordinate time series prediction.
\newblock \emph{Advances in Space Research}, 78\penalty0 (9):\penalty0
  9058--9074, 2026.
\newblock \doi{10.1016/j.asr.2026.08.090}.

\bibitem[Stekel(2026{\natexlab{a}})]{StekelCode2026}
Tardelli Ronan~Coelho Stekel.
\newblock Effective lead time and decomposition leakage in data-driven
  forecasts of solar activity indices: code, protocol and results, version
  1.2.0.
\newblock Zenodo, doi:10.5281/zenodo.24980051, 2026{\natexlab{a}}.

\bibitem[Stekel(2026{\natexlab{b}})]{StekelProtocol2026}
Tardelli Ronan~Coelho Stekel.
\newblock Evaluation protocol and deviation log: Effective lead time and
  decomposition leakage in data-driven forecasts of solar activity indices,
  version 1.0.
\newblock Zenodo, doi:10.5281/zenodo.24974241, 2026{\natexlab{b}}.

\bibitem[Stewart and Ostrow(1970)]{StewartOstrow1970}
F.~G. Stewart and S.~M. Ostrow.
\newblock Improved version of the {McNish--Lincoln} method for prediction of
  solar activity.
\newblock \emph{Telecommunication Journal}, 37:\penalty0 228, 1970.

\bibitem[Tapping(2013)]{Tapping2013}
K.~F. Tapping.
\newblock The 10.7 cm solar radio flux ({F10.7}).
\newblock \emph{Space Weather}, 11\penalty0 (7):\penalty0 394--406, 2013.
\newblock \doi{10.1002/swe.20064}.

\bibitem[Tashman(2000)]{Tashman2000}
Leonard~J. Tashman.
\newblock Out-of-sample tests of forecasting accuracy: an analysis and review.
\newblock \emph{International Journal of Forecasting}, 16\penalty0
  (4):\penalty0 437--450, 2000.
\newblock \doi{10.1016/S0169-2070(00)00065-0}.

\bibitem[Theiler et~al.(1992)Theiler, Eubank, Longtin, Galdrikian, and
  Farmer]{Theiler1992}
James Theiler, Stephen Eubank, Andr{\'e} Longtin, Bryan Galdrikian, and
  J.~Doyne Farmer.
\newblock Testing for nonlinearity in time series: the method of surrogate
  data.
\newblock \emph{Physica D: Nonlinear Phenomena}, 58\penalty0 (1-4):\penalty0
  77--94, 1992.
\newblock \doi{10.1016/0167-2789(92)90102-S}.

\bibitem[Tobiska et~al.(2008)Tobiska, Bowman, and Bouwer]{Tobiska2008SET}
W.~Kent Tobiska, Bruce~R. Bowman, and S.~Dave Bouwer.
\newblock Solar and geomagnetic indices for the {JB2008} thermosphere density
  model.
\newblock Technical Report SET TR 2008-002, Space Environment Technologies,
  2008.

\bibitem[Torres et~al.(2011)Torres, Colominas, Schlotthauer, and
  Flandrin]{Torres2011}
Mar{\'i}a~E. Torres, Marcelo~A. Colominas, Gast{\'o}n Schlotthauer, and Patrick
  Flandrin.
\newblock A complete ensemble empirical mode decomposition with adaptive noise.
\newblock In \emph{2011 IEEE International Conference on Acoustics, Speech and
  Signal Processing (ICASSP)}, pages 4144--4147, 2011.
\newblock \doi{10.1109/ICASSP.2011.5947265}.

\bibitem[{WDC-SILSO}(2026)]{SILSOsmoothed}
{WDC-SILSO}.
\newblock 13-month smoothed monthly total sunspot number (information page).
\newblock Royal Observatory of Belgium, Brussels, 2026.
\newblock URL \url{https://www.sidc.be/SILSO/infosnmstot}.
\newblock Accessed 7 December 2026.

\bibitem[White(2000)]{White2000}
Halbert White.
\newblock A reality check for data snooping.
\newblock \emph{Econometrica}, 68\penalty0 (5):\penalty0 1097--1126, 2000.
\newblock \doi{10.1111/1468-0262.00152}.

\bibitem[Wilcoxon(1945)]{Wilcoxon1945}
Frank Wilcoxon.
\newblock Individual comparisons by ranking methods.
\newblock \emph{Biometrics Bulletin}, 1\penalty0 (6):\penalty0 80--83, 1945.
\newblock \doi{10.2307/3001968}.

\bibitem[Wu and Fu(2026)]{WuFu2026}
Keyang Wu and Shuai Fu.
\newblock Multiscale prediction of sunspot number using a wavelet-based hybrid
  deep learning model.
\newblock \emph{Scientific Reports}, 16\penalty0 (1):\penalty0 38065, 2026.
\newblock \doi{10.1038/s41598-026-67123-7}.

\bibitem[Zeng et~al.(2023)Zeng, Chen, Zhang, and Xu]{Zeng2023}
Ailing Zeng, Muxi Chen, Lei Zhang, and Qiang Xu.
\newblock Are transformers effective for time series forecasting?
\newblock In \emph{Proceedings of the AAAI Conference on Artificial
  Intelligence}, volume~37, pages 11121--11128, 2023.
\newblock \doi{10.1609/aaai.v37i9.26317}.

\bibitem[Zhang et~al.(2015)Zhang, Peng, Zhang, and Wang]{Zhang2015}
Xiaoli Zhang, Yong Peng, Chi Zhang, and Bende Wang.
\newblock Are hybrid models integrated with data preprocessing techniques
  suitable for monthly streamflow forecasting? some experiment evidences.
\newblock \emph{Journal of Hydrology}, 530:\penalty0 137--152, 2015.
\newblock \doi{10.1016/j.jhydrol.2015.09.047}.

\end{thebibliography}

\iflatexml
\section*{Electronic Supplementary Material}
The Electronic Supplementary Material (34 pages) is appended to the PDF version of this article and is also available as the ancillary file \texttt{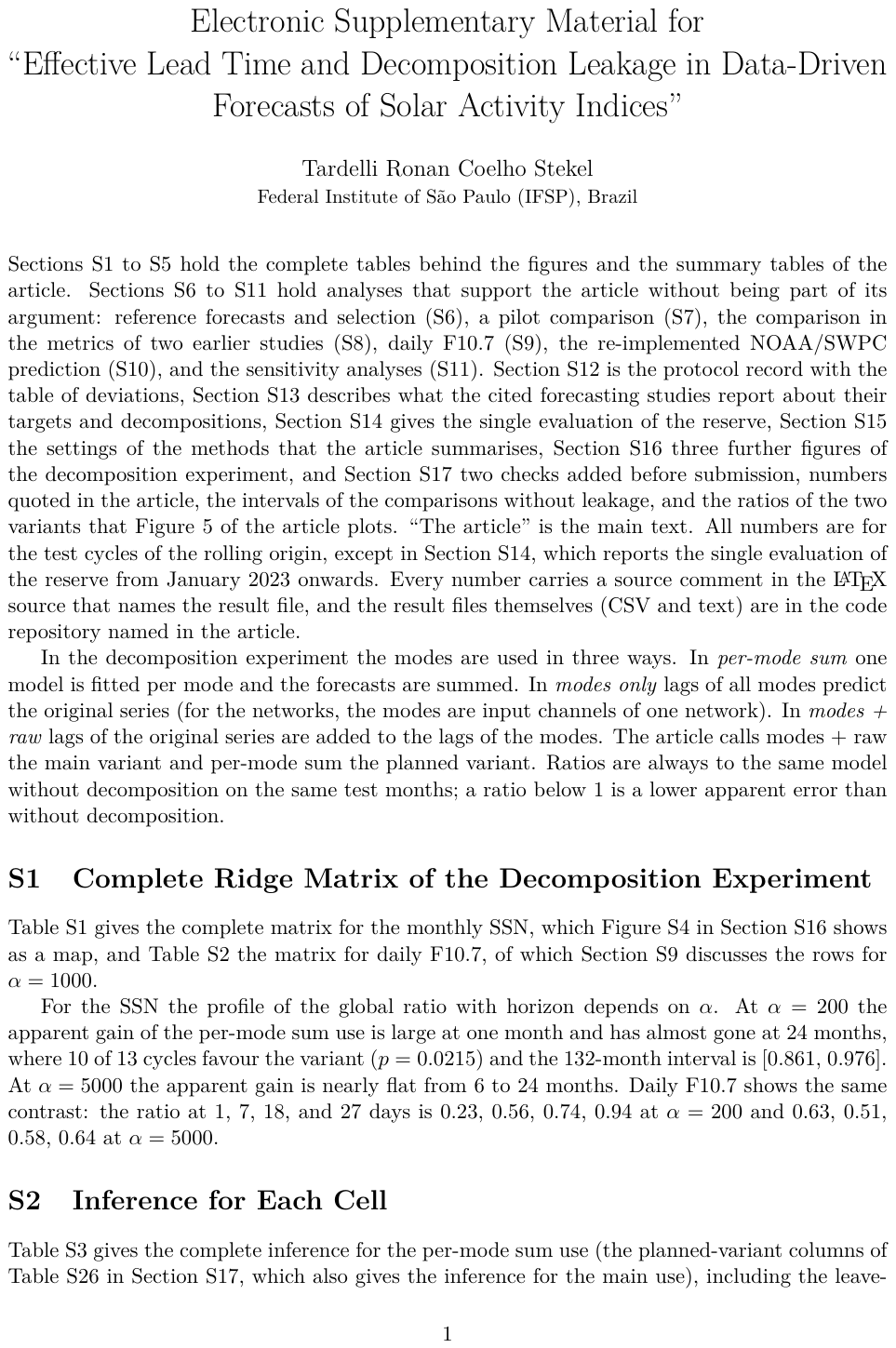}.
\else
\clearpage


\section*{Supplementary material}

# Electronic Supplementary Material for “Effective Lead Time and Decomposition Leakage in Data-Driven Forecasts of Solar Activity Indices”


Tardelli Ronan Coelho Stekel
Federal Institute of São Paulo (IFSP), Brazil


Sections S1 to S5 hold the complete tables behind the figures and the summary tables of the article. Sections S6 to S11 hold analyses that support the article without being part of its argument: reference forecasts and selection (S6), a pilot comparison (S7), the comparison in the metrics of two earlier studies (S8), daily F10.7 (S9), the re-implemented NOAA/SWPC prediction (S10), and the sensitivity analyses (S11). Section S12 is the protocol record with the table of deviations, Section S13 describes what the cited forecasting studies report about their targets and decompositions, Section S14 gives the single evaluation of the reserve, Section S15 the settings of the methods that the article summarises, Section S16 three further figures of the decomposition experiment, and Section S17 two checks added before submission, numbers quoted in the article, the intervals of the comparisons without leakage, and the ratios of the two variants that Figure 5 of the article plots. “The article” is the main text. All numbers are for the test cycles of the rolling origin, except in Section S14, which reports the single evaluation of the reserve from January 2023 onwards. Every number carries a source comment in the LaTeX source that names the result file, and the result files themselves (CSV and text) are in the code repository named in the article.

In the decomposition experiment the modes are used in three ways. In *per-mode sum* one model is fitted per mode and the forecasts are summed. In *modes only* lags of all modes predict the original series (for the networks, the modes are input channels of one network). In *modes + raw* lags of the original series are added to the lags of the modes. The article calls modes + raw the main variant and per-mode sum the planned variant. Ratios are always to the same model without decomposition on the same test months; a ratio below 1 is a lower apparent error than without decomposition.

## S1 Complete Ridge Matrix of the Decomposition Experiment

Table S1 gives the complete matrix for the monthly SSN, which Figure S4 in Section S16 shows as a map, and Table S2 the matrix for daily F10.7, of which Section S9 discusses the rows for $\alpha = 1000$.

For the SSN the profile of the global ratio with horizon depends on $\alpha$. At $\alpha = 200$ the apparent gain of the per-mode sum use is large at one month and has almost gone at 24 months, where 10 of 13 cycles favour the variant ($p = 0.0215$) and the 132-month interval is $[0.861, 0.976]$. At $\alpha = 5000$ the apparent gain is nearly flat from 6 to 24 months. Daily F10.7 shows the same contrast: the ratio at 1, 7, 18, and 27 days is 0.23, 0.56, 0.74, 0.94 at $\alpha = 200$ and 0.63, 0.51, 0.58, 0.64 at $\alpha = 5000$.

## S2 Inference for Each Cell

Table S3 gives the complete inference for the per-mode sum use (the planned-variant columns of Table S26 in Section S17, which also gives the inference for the main use), including the leave-

Table S1: Monthly SSN, test Cycles 12–24, ridge regression: pooled test RMSE without decomposition (first row) and ratio of each decomposition variant to it, by regime, $\alpha$, use of the modes, and horizon $h$ in months. Lags and penalty chosen on validation. Ratios below 1 mean a lower error than without decomposition.

| Regime | $\alpha$ | Use | $h = 1$ | $h = 6$ | $h = 12$ | $h = 24$ |
| --- | --- | --- | --- | --- | --- | --- |
| None | – | raw lags | 23.97 | 31.26 | 35.74 | 43.39 |
| Global | 200 | per-mode sum | 0.26 | 0.49 | 0.78 | 0.91 |
| | 200 | modes + raw | 0.04 | 0.14 | 0.53 | 0.61 |
| | 200 | modes only | 0.05 | 0.18 | 0.57 | 0.61 |
| | 1000 | per-mode sum | 0.50 | 0.48 | 0.68 | 0.83 |
| | 1000 | modes + raw | 0.12 | 0.21 | 0.51 | 0.58 |
| | 1000 | modes only | 0.20 | 0.30 | 0.55 | 0.60 |
| | 5000 | per-mode sum | 0.87 | 0.70 | 0.67 | 0.70 |
| | 5000 | modes + raw | 0.24 | 0.37 | 0.50 | 0.56 |
| | 5000 | modes only | 0.46 | 0.44 | 0.55 | 0.58 |
| Separate blocks | 200 | per-mode sum | 0.30 | 0.64 | 0.85 | 0.94 |
| | 200 | modes + raw | 0.60 | 0.80 | 0.89 | 0.94 |
| | 200 | modes only | 0.56 | 0.85 | 0.89 | 0.95 |
| | 1000 | per-mode sum | 0.52 | 2.10 | 0.86 | 0.94 |
| | 1000 | modes + raw | 2.86 | 3.93 | 1.09 | 9.09 |
| | 1000 | modes only | 3.04 | 5.39 | 17.36 | 10.38 |
| | 5000 | per-mode sum | 0.86 | 1.32 | 0.87 | 0.84 |
| | 5000 | modes + raw | 3.40 | 1.75 | 2.46 | 1.69 |
| | 5000 | modes only | 17.40 | 7.49 | 4.80 | 3.98 |
| Causal, fixed | 200 | per-mode sum | 1.05 | 1.05 | 1.08 | 1.07 |
| | 200 | modes + raw | 1.02 | 0.99 | 1.00 | 1.02 |
| | 200 | modes only | 1.01 | 1.01 | 1.01 | 1.03 |
| | 1000 | per-mode sum | 1.13 | 1.14 | 1.21 | 1.16 |
| | 1000 | modes + raw | 1.01 | 0.99 | 1.01 | 1.01 |
| | 1000 | modes only | 1.02 | 1.01 | 1.04 | 1.03 |
| | 5000 | per-mode sum | 1.49 | 1.29 | 1.24 | 1.19 |
| | 5000 | modes + raw | 1.02 | 1.01 | 1.02 | 1.01 |
| | 5000 | modes only | 1.03 | 1.02 | 1.05 | 1.06 |
| Causal, expanding | 200 | per-mode sum | 1.02 | 1.02 | 1.02 | 1.00 |
| | 200 | modes + raw | 1.00 | 0.98 | 0.98 | 0.99 |
| | 200 | modes only | 1.00 | 1.02 | 1.02 | 0.99 |
| | 1000 | per-mode sum | 1.09 | 1.06 | 1.04 | 1.03 |
| | 1000 | modes + raw | 1.00 | 0.98 | 0.98 | 0.99 |
| | 1000 | modes only | 1.00 | 1.01 | 1.01 | 1.00 |
| | 5000 | per-mode sum | 1.47 | 1.26 | 1.19 | 1.14 |
| | 5000 | modes + raw | 1.00 | 0.98 | 1.01 | 1.05 |
| | 5000 | modes only | 1.01 | 1.20 | 1.03 | 1.03 |

Table S2: Daily F10.7, test Cycles 22–24, ridge regression: pooled test RMSE (sfu) without decomposition (first row) and ratio of each variant to it, by regime, $\alpha$, use of the modes, and horizon $h$ in days. Three test cycles: single cycles weigh heavily (Section S9).

| Regime | $\alpha$ | Use | $h = 1$ | $h = 7$ | $h = 18$ | $h = 27$ |
|---|---|---|---|---|---|---|
| None | – | raw lags | 18.41 | 25.68 | 24.91 | 26.12 |
| Global | 200 | per-mode sum | 0.23 | 0.56 | 0.74 | 0.94 |
| | 200 | modes + raw | 0.05 | 0.36 | 0.57 | 0.69 |
| | 200 | modes only | 0.05 | 0.45 | 0.58 | 0.66 |
| | 1000 | per-mode sum | 0.49 | 0.45 | 0.52 | 0.81 |
| | 1000 | modes + raw | 0.17 | 0.40 | 0.49 | 0.52 |
| | 1000 | modes only | 0.38 | 0.43 | 0.50 | 0.56 |
| | 5000 | per-mode sum | 0.63 | 0.51 | 0.58 | 0.64 |
| | 5000 | modes + raw | 0.34 | 0.42 | 0.52 | 0.52 |
| | 5000 | modes only | 0.53 | 0.46 | 0.54 | 0.52 |
| Separate blocks | 200 | per-mode sum | 1.11 | 1.04 | 1.80 | 1.06 |
| | 200 | modes + raw | 1.15 | 0.72 | 0.99 | 1.24 |
| | 200 | modes only | 1.13 | 0.80 | 0.99 | 1.25 |
| | 1000 | per-mode sum | 1.69 | 1.79 | 3.34 | 2.39 |
| | 1000 | modes + raw | 1.06 | 1.21 | 2.37 | 2.07 |
| | 1000 | modes only | 2.29 | 1.13 | 2.30 | 2.07 |
| | 5000 | per-mode sum | 0.77 | 1.15 | 1.47 | 1.10 |
| | 5000 | modes + raw | 0.97 | 1.10 | 2.67 | 1.41 |
| | 5000 | modes only | 1.02 | 1.00 | 2.56 | 1.32 |
| Causal, fixed | 200 | per-mode sum | 1.20 | 1.87 | 1.02 | 1.01 |
| | 200 | modes + raw | 1.06 | 1.11 | 1.01 | 1.08 |
| | 200 | modes only | 1.30 | 1.37 | 1.01 | 1.15 |
| | 1000 | per-mode sum | 1.30 | 2.81 | 1.02 | 0.99 |
| | 1000 | modes + raw | 1.01 | 1.06 | 1.01 | 0.99 |
| | 1000 | modes only | 2.08 | 1.91 | 1.01 | 1.16 |
| | 5000 | per-mode sum | 1.10 | 2.23 | 1.01 | 0.98 |
| | 5000 | modes + raw | 1.39 | 1.98 | 1.03 | 1.13 |
| | 5000 | modes only | 4.93 | 4.41 | 1.36 | 2.23 |
| Causal, long | 200 | per-mode sum | 0.97 | 1.03 | 1.11 | 1.03 |
| | 200 | modes + raw | 1.23 | 1.19 | 1.00 | 1.02 |
| | 200 | modes only | 1.08 | 0.93 | 1.01 | 1.05 |
| | 1000 | per-mode sum | 1.33 | 1.09 | 1.04 | 1.00 |
| | 1000 | modes + raw | 1.08 | 1.02 | 1.00 | 1.09 |
| | 1000 | modes only | 1.16 | 1.10 | 1.00 | 1.09 |
| | 5000 | per-mode sum | 1.10 | 2.50 | 1.02 | 0.99 |
| | 5000 | modes + raw | 1.06 | 1.00 | 1.01 | 1.00 |
| | 5000 | modes only | 4.83 | 3.08 | 1.01 | 1.01 |

one-cycle-out range and the Diebold–Mariano test, and Table S4 the intervals for the three block lengths and the test at the three bandwidths. The same quantities for every cell of the matrix (all regimes, values of $\alpha$, uses of the modes, series, and synthetic controls) are in the file `decomp_inference.csv` of the repository, with one row per cell. Of the 72 causal cells for the SSN over the three uses of the modes and the three values of $\alpha$, 26 are significantly worse per cycle than no decomposition and one is significantly better.

The Diebold–Mariano test (Diebold and Mariano, 1995) is applied to the differential of squared errors, and also of absolute errors, with the small-sample factor of Harvey et al. (1997) and a Student $t$ reference distribution. The long-run variance uses a Bartlett kernel at three bandwidths: the rule $\max(h-1, \lceil n^{1/3} \rceil)$, 24 months, and 66 months. The 24-month bandwidth is the reported one, because the differential is autocorrelated well beyond the first rule. Because such a bandwidth is not small against the sample, the 5% decision uses the fixed-$b$ critical value of Kiefer and Vogelsang (2005) for the Bartlett kernel, $1.9600 + 2.9694\,b + 0.4160\,b^2 - 0.5324\,b^3$ with $b = (\text{bandwidth} + 1)/n$, applied to the statistic without the small-sample factor (deviation D15; on fixed-$b$ inference in small samples see Coroneo and Iacone, 2020). Where a variant contains the undecomposed model (modes plus raw lags), the comparison is nested and the null distribution of the statistic is not the standard one (Giacomini and White, 2006). For these reasons the per-cycle Wilcoxon test and the intervals are the primary evidence in the article, and the Diebold–Mariano test is supporting evidence.

Table S5 gives the smallest detectable change for the four regimes and both series, and Table S6 the fraction of the global apparent gain retained by the separate-block regime, which Section S8 discusses. For $\alpha \geq 1000$ and the uses that predict the original series the pooled retained fraction is negative, because one cycle dominates the pooled error; the median over cycles stays between $-0.01$ and 0.42. With the expanding window as the causal regime the fractions are close to those of the table: for per-mode sum at one month they are 0.94, 0.95, and 1.04. Table S7 gives the numbers behind panels (b) and (c) of Figure S5 for Cycle 12.

Table S3: Monthly SSN, per-mode sum, $\alpha = 1000$: inference on the RMSE ratio to no decomposition. “Cycles” is the number of test cycles (of 13) in which the variant has the lower RMSE and $p_{\mathrm{W}}$ the paired Wilcoxon $p$ on per-cycle RMSE. “LOO” is the range of the pooled ratio leaving one cycle out; “Top” the largest share of one cycle in the variant’s squared error. $p_{\mathrm{DM}}$ is the Diebold–Mariano $p$ at the 24-month bandwidth, with an asterisk when significant at 5% by the fixed-$b$ critical value. The interval is the 95% circular block bootstrap with 132-month blocks. $\mathrm{mde}_{80}$ is defined in Section S15.

| Regime | $h$ | Ratio | Cycles | $p_{\mathrm{W}}$ | LOO | Top | $p_{\mathrm{DM}}$ | 95% interval | $\mathrm{mde}_{80}$ |
|---|---|---|---|---|---|---|---|---|---|
| Global | 1 | 0.496 | 13/13 | 0.0002 | 0.49–0.50 | 0.11 | $<0.0001^*$ | [0.479, 0.514] | 0.058 |
| | 6 | 0.481 | 13/13 | 0.0002 | 0.46–0.49 | 0.11 | $<0.0001^*$ | [0.451, 0.522] | 0.130 |
| | 12 | 0.676 | 13/13 | 0.0002 | 0.66–0.69 | 0.10 | $<0.0001^*$ | [0.629, 0.735] | 0.138 |
| | 24 | 0.825 | 13/13 | 0.0002 | 0.81–0.85 | 0.13 | $0.0015^*$ | [0.764, 0.895] | 0.126 |
| Separate blocks | 1 | 0.520 | 13/13 | 0.0002 | 0.49–0.53 | 0.17 | $<0.0001^*$ | [0.479, 0.585] | 0.157 |
| | 6 | 2.105 | 9/13 | 0.4973 | 0.91–2.24 | 0.82 | 0.0647 | [0.768, 3.464] | 2.160 |
| | 12 | 0.856 | 11/13 | 0.0266 | 0.78–0.89 | 0.21 | $0.0243^*$ | [0.729, 1.024] | 0.271 |
| | 24 | 0.936 | 8/13 | 0.1465 | 0.90–0.98 | 0.13 | 0.2154 | [0.852, 1.047] | 0.161 |
| Causal, fixed | 1 | 1.135 | 1/13 | 0.0005 | 1.11–1.15 | 0.14 | $<0.0001^*$ | [1.084, 1.186] | 0.067 |
| | 6 | 1.144 | 1/13 | 0.0046 | 1.10–1.16 | 0.15 | $0.0010^*$ | [1.061, 1.232] | 0.112 |
| | 12 | 1.213 | 1/13 | 0.0017 | 1.19–1.24 | 0.16 | $0.0002^*$ | [1.114, 1.296] | 0.118 |
| | 24 | 1.160 | 1/13 | 0.0034 | 1.14–1.18 | 0.21 | $0.0003^*$ | [1.075, 1.225] | 0.099 |
| Causal, expanding | 1 | 1.094 | 0/13 | 0.0002 | 1.08–1.10 | 0.12 | $<0.0001^*$ | [1.067, 1.123] | 0.044 |
| | 6 | 1.060 | 3/13 | 0.0479 | 1.05–1.07 | 0.13 | $0.0100^*$ | [1.014, 1.098] | 0.059 |
| | 12 | 1.042 | 5/13 | 0.1272 | 1.03–1.06 | 0.14 | 0.0789 | [0.991, 1.084] | 0.070 |
| | 24 | 1.026 | 5/13 | 0.3054 | 1.02–1.04 | 0.20 | 0.2422 | [0.970, 1.067] | 0.071 |

Table S4: Monthly SSN, per-mode sum, $\alpha = 1000$: 95% circular block bootstrap intervals of the RMSE ratio to no decomposition for the three block lengths, and Diebold–Mariano $p$ at the three bandwidths (rule $\max(h-1, \lceil n^{1/3} \rceil)$, 24 months, 66 months), with an asterisk when significant at 5% by the fixed-$b$ critical value. The article quotes the 132-month intervals.

| | | | 95% interval, block length | | | $p_{\mathrm{DM}}$, bandwidth | | |
|---|---|---|---|---|---|---|---|---|
| Regime | $h$ | Ratio | 24 months | 66 months | 132 months | rule | 24 months | 66 months |
| Global | 1 | 0.496 | [0.476, 0.515] | [0.478, 0.516] | [0.479, 0.514] | $<0.0001^*$ | $<0.0001^*$ | $<0.0001^*$ |
| | 6 | 0.481 | [0.440, 0.522] | [0.444, 0.525] | [0.451, 0.522] | $<0.0001^*$ | $<0.0001^*$ | $<0.0001^*$ |
| | 12 | 0.676 | [0.619, 0.740] | [0.622, 0.745] | [0.629, 0.735] | $<0.0001^*$ | $<0.0001^*$ | $<0.0001^*$ |
| | 24 | 0.825 | [0.763, 0.901] | [0.764, 0.899] | [0.764, 0.895] | $0.0015^*$ | $0.0015^*$ | $0.0018^*$ |
| Separate blocks | 1 | 0.520 | [0.490, 0.556] | [0.482, 0.570] | [0.479, 0.585] | $<0.0001^*$ | $<0.0001^*$ | $<0.0001^*$ |
| | 6 | 2.105 | [1.214, 2.950] | [0.882, 3.225] | [0.768, 3.464] | $0.0151^*$ | 0.0647 | 0.1615 |
| | 12 | 0.856 | [0.756, 0.972] | [0.740, 1.000] | [0.729, 1.024] | $0.0079^*$ | $0.0243^*$ | 0.0500 |
| | 24 | 0.936 | [0.858, 1.029] | [0.853, 1.043] | [0.852, 1.047] | 0.2124 | 0.2154 | 0.2617 |
| Causal, fixed | 1 | 1.135 | [1.089, 1.184] | [1.087, 1.186] | [1.084, 1.186] | $<0.0001^*$ | $<0.0001^*$ | $<0.0001^*$ |
| | 6 | 1.144 | [1.074, 1.221] | [1.068, 1.230] | [1.061, 1.232] | $0.0001^*$ | $0.0010^*$ | $0.0030^*$ |
| | 12 | 1.213 | [1.130, 1.295] | [1.115, 1.304] | [1.114, 1.296] | $<0.0001^*$ | $0.0002^*$ | $0.0007^*$ |
| | 24 | 1.160 | [1.094, 1.219] | [1.082, 1.222] | [1.075, 1.225] | $0.0002^*$ | $0.0003^*$ | $0.0018^*$ |
| Causal, expanding | 1 | 1.094 | [1.064, 1.129] | [1.068, 1.125] | [1.067, 1.123] | $<0.0001^*$ | $<0.0001^*$ | $<0.0001^*$ |
| | 6 | 1.060 | [1.018, 1.100] | [1.016, 1.097] | [1.014, 1.098] | $0.0052^*$ | $0.0100^*$ | $0.0098^*$ |
| | 12 | 1.042 | [0.994, 1.082] | [0.988, 1.086] | [0.991, 1.084] | $0.0394^*$ | 0.0789 | 0.1091 |
| | 24 | 1.026 | [0.980, 1.062] | [0.971, 1.066] | [0.970, 1.067] | 0.2378 | 0.2422 | 0.3163 |

Table S5: Smallest change of the RMSE ratio detectable with 80% power by a two-sided 5% test ($\mathrm{mde}_{80}$, in per cent), for per-mode sum at $\alpha = 1000$ against no decomposition. Columns are the four horizons of each series (1, 6, 12, 24 months for the SSN; 1, 7, 18, 27 days for F10.7).

| Series | Regime | $h_1$ | $h_2$ | $h_3$ | $h_4$ |
|---|---|---|---|---|---|
| SSN (13 cycles) | Global | 5.8 | 13.0 | 13.8 | 12.6 |
| | Separate blocks | 15.7 | 216.0 | 27.1 | 16.1 |
| | Causal, fixed | 6.7 | 11.2 | 11.8 | 9.9 |
| | Causal, expanding | 4.4 | 5.9 | 7.0 | 7.1 |
| F10.7 (3 cycles)[a] | Global | 18.6 | 50.7 | 55.0 | 7.5 |
| | Separate blocks | 107.7 | 145.8 | 201.9 | 146.1 |
| | Causal, fixed | 22.5 | 127.2 | 1.6 | 3.1 |
| | Causal, long | 25.9 | 44.6 | 1.9 | 5.6 |

[a] Fewer than 10 blocks at block lengths of 66 and 132 months: lower bounds.

Table S6: Fraction of the global apparent gain retained by the separate-block regime for the SSN, in the metric of Jeon et al. (2026) on MAE, with the fixed causal window as the causal regime: pooled over cycles, median of the per-cycle fractions, and range of the pooled fraction leaving one cycle out. 1 means that the whole apparent gain is kept; negative values mean an error larger than that of the causal regime. Exploratory (deviation D16).

| $\alpha$ | Use | Pooled | Median | Leave-one-out | Pooled | Median | Leave-one-out |
|---|---|---|---|---|---|---|---|
| $h = 1$ *and* $h = 6$ *months* | | | | | | | |
| 200 | per-mode sum | 0.95 | 0.92 | [0.94, 0.95] | 0.74 | 0.85 | [0.71, 0.82] |
| 200 | modes only | 0.54 | 0.52 | [0.52, 0.58] | 0.32 | 0.59 | [0.27, 0.44] |
| 200 | modes + raw | 0.51 | 0.50 | [0.47, 0.57] | 0.34 | 0.59 | [0.30, 0.44] |
| 1000 | per-mode sum | 0.95 | 1.01 | [0.94, 1.01] | −0.49 | 0.51 | [−0.68, 0.39] |
| 1000 | modes only | −0.98 | 0.42 | [−1.15, 0.19] | −2.21 | 0.27 | [−2.55, 0.22] |
| 1000 | modes + raw | −0.83 | 0.29 | [−0.97, 0.16] | −1.39 | 0.22 | [−1.62, 0.21] |
| 5000 | per-mode sum | 1.04 | 1.05 | [1.03, 1.06] | 0.20 | 0.75 | [0.11, 0.64] |
| 5000 | modes only | −10.77 | −0.01 | [−11.94, −0.16] | −4.32 | 0.19 | [−4.88, −0.09] |
| 5000 | modes + raw | −1.36 | 0.05 | [−1.52, −0.00] | −0.61 | 0.18 | [−0.70, 0.02] |
| $h = 12$ *and* $h = 24$ *months* | | | | | | | |
| 200 | per-mode sum | 0.78 | 0.90 | [0.75, 0.83] | 0.79 | 0.98 | [0.69, 0.89] |
| 200 | modes only | 0.26 | 0.19 | [0.23, 0.29] | 0.13 | 0.06 | [0.09, 0.18] |
| 200 | modes + raw | 0.23 | 0.19 | [0.19, 0.27] | 0.11 | 0.07 | [0.06, 0.18] |
| 1000 | per-mode sum | 0.66 | 0.83 | [0.61, 0.77] | 0.58 | 0.78 | [0.48, 0.71] |
| 1000 | modes only | −11.19 | 0.19 | [−12.58, 0.07] | −8.29 | 0.06 | [−9.64, −0.04] |
| 1000 | modes + raw | −0.07 | 0.29 | [−0.14, 0.20] | −7.64 | −0.00 | [−8.88, −0.23] |
| 5000 | per-mode sum | 0.69 | 0.72 | [0.67, 0.74] | 0.66 | 0.79 | [0.60, 0.78] |
| 5000 | modes only | −3.19 | 0.36 | [−3.63, −0.33] | −2.62 | 0.28 | [−3.05, 0.05] |
| 5000 | modes + raw | −1.18 | 0.28 | [−1.39, 0.17] | −0.73 | 0.29 | [−0.97, 0.21] |

Table S7: Separate-block decomposition of the SSN, Cycle 12, $\alpha = 1000$: centre periods of the modes (months) in the fitting and test blocks, and the one-month test RMSE of modes only (ridge, $p = 24$, $\lambda = 10^{-2}n$) when only the evaluation block changes. Exploratory check; the fitted model is the one of the main run.

| Block | Centre period of mode $k$ | | | | RMSE, $h = 1$ |
|---|---|---|---|---|---|
| | 1 | 2 | 3 | 4 | |
| Fitting block (train + validation) | 639 | 13.0 | 5.2 | 2.9 | – |
| Test block, as run | 2009 | 124 | 6.1 | 3.0 | 247.1 |
| Test block from 456 months before the minimum | 700 | 13.7 | 5.6 | 2.9 | 7.8 |
| Fitting block + test block | 644 | 13.1 | 5.3 | 2.9 | 6.9 |
| No decomposition | – | – | – | – | 20.8 |

# S3 Networks in the Decomposition Experiment

Table S8 gives the complete matrix for the LSTM and DLinear. For the per-mode sum use under the global regime each network is better than itself without decomposition in all 13 cycles up to 12 months (Wilcoxon $p = 0.0002$), and the Diebold–Mariano test with a 24-month bandwidth is significant at every horizon with the fixed-$b$ critical value. With the fixed causal window the same test is significant at every horizon for both networks, in the direction of a larger error; with the modes as channels, or with the modes and the raw series, no Diebold–Mariano test with a 24-month bandwidth shows a gain. Comparing each network with the ridge forecast without decomposition, instead of with itself, leads to the same conclusions (Table S9).

Table S8: Monthly SSN, test Cycles 12–24, $\alpha = 1000$: pooled test RMSE of each network without decomposition (first row) and ratio of each decomposition variant to the same network without decomposition, on the same test months. Configuration chosen on validation (3 seeds), forecast the mean of 10 refitted seeds. modes only: the four modes as input channels of one network; modes + raw: the modes and the raw series as five channels (DLinear only). Ratios below 1 mean a lower error than without decomposition.

| | | LSTM | | | | DLinear | | | |
|---|---|---|---|---|---|---|---|---|---|
| Regime | Use | $h = 1$ | $h = 6$ | $h = 12$ | $h = 24$ | $h = 1$ | $h = 6$ | $h = 12$ | $h = 24$ |
| None | raw lags | 23.97 | 30.71 | 34.29 | 44.03 | 24.01 | 31.06 | 35.57 | 43.39 |
| Global | per-mode sum | 0.50 | 0.54 | 0.76 | 0.84 | 0.49 | 0.53 | 0.74 | 0.86 |
| | modes only | 0.41 | 0.44 | 0.81 | 0.87 | 0.33 | 0.37 | 0.64 | 0.76 |
| | modes + raw | – | – | – | – | 0.26 | 0.31 | 0.59 | 0.76 |
| Separate blocks | per-mode sum | 0.53 | 1.02 | 0.87 | 0.87 | 0.58 | 1.95 | 0.85 | 0.88 |
| | modes only | 0.51 | 1.20 | 1.09 | 1.32 | 1.96 | 5.00 | 12.61 | 25.02 |
| | modes + raw | – | – | – | – | 1.79 | 4.24 | 8.42 | 21.47 |
| Causal, fixed | per-mode sum | 1.17 | 1.14 | 1.20 | 1.15 | 1.14 | 1.15 | 1.21 | 1.15 |
| | modes only | 1.01 | 0.98 | 1.03 | 0.99 | 1.01 | 1.00 | 1.01 | 1.02 |
| | modes + raw | – | – | – | – | 1.01 | 1.01 | 1.01 | 1.03 |
| Causal, expanding | per-mode sum | 1.11 | 1.04 | 1.05 | 1.05 | 1.10 | 1.06 | 1.03 | 1.04 |
| | modes only | 1.03 | 0.98 | 1.00 | 0.96 | 0.99 | 1.01 | 1.01 | 1.01 |
| | modes + raw | – | – | – | – | 0.99 | 1.01 | 1.02 | 0.99 |

Table S9: Monthly SSN, $\alpha = 1000$, per-mode sum: pooled test RMSE of each network with decomposition divided by that of the ridge forecast without decomposition, on the same test months (a check on Table S8, where the denominator is the same network without decomposition).

| | LSTM | | | | DLinear | | | |
|---|---|---|---|---|---|---|---|---|
| Regime | $h = 1$ | $h = 6$ | $h = 12$ | $h = 24$ | $h = 1$ | $h = 6$ | $h = 12$ | $h = 24$ |
| Global | 0.50 | 0.53 | 0.73 | 0.85 | 0.49 | 0.52 | 0.74 | 0.86 |
| Separate blocks | 0.53 | 1.00 | 0.83 | 0.88 | 0.58 | 1.94 | 0.85 | 0.88 |
| Causal, fixed | 1.17 | 1.12 | 1.15 | 1.17 | 1.14 | 1.15 | 1.20 | 1.15 |
| Causal, expanding | 1.11 | 1.03 | 1.01 | 1.07 | 1.10 | 1.06 | 1.02 | 1.04 |

# S4 Synthetic Controls

Table S10 gives the ratios for white noise, the AR(1) process, and the 20 phase-randomised surrogates, for two uses of the modes. Figure 6 of the article shows the modes + raw use, whose

surrogate ratios are in Table S26. With the modes only use the separate-block regime is unstable on the surrogates as it is on the SSN: the median ratio is 2.02, 3.00, 1.78, and 2.51 at the four horizons, with a range across surrogates from 0.54 to 7.71 at one month and from 0.88 to 117.77 at 24 months.

Table S10: Synthetic controls ($\alpha = 1000$, ridge regression, same rolling origin as the SSN): ratio of the pooled test RMSE to no decomposition. For the 20 phase-randomised surrogates the entry is the median with the range [minimum, maximum] over surrogates.

| Regime | Series | $h = 1$ | $h = 6$ | $h = 12$ | $h = 24$ |
|---|---|---|---|---|---|
| *Use:* per-mode sum | | | | | |
| Global | White noise | 0.51 | 0.79 | 0.99 | 1.00 |
| | AR(1) | 0.55 | 0.34 | 0.40 | 0.57 |
| | Surrogates | 0.50 [0.49, 0.50] | 0.47 [0.45, 0.50] | 0.62 [0.57, 0.66] | 0.75 [0.72, 0.85] |
| Separate blocks | White noise | 0.53 | 1.12 | 1.05 | 1.00 |
| | AR(1) | 0.93 | 0.97 | 0.98 | 0.97 |
| | Surrogates | 0.52 [0.48, 0.65] | 1.16 [0.53, 3.58] | 0.80 [0.67, 1.62] | 0.94 [0.79, 1.16] |
| Causal, fixed | White noise | 1.00 | 1.00 | 1.00 | 1.00 |
| | AR(1) | 1.16 | 1.15 | 1.06 | 1.01 |
| | Surrogates | 1.16 [1.09, 1.31] | 1.16 [1.03, 1.26] | 1.11 [1.01, 1.21] | 1.06 [0.97, 1.14] |
| Causal, expanding | White noise | 1.00 | 1.00 | 1.00 | 1.00 |
| | AR(1) | 1.08 | 1.15 | 1.05 | 1.04 |
| | Surrogates | 1.09 [1.05, 1.13] | 1.05 [1.00, 1.12] | 1.01 [0.98, 1.05] | 1.01 [0.97, 1.10] |
| *Use:* modes only | | | | | |
| Global | White noise | 0.14 | 0.27 | 0.95 | 1.00 |
| | AR(1) | 0.47 | 0.31 | 0.30 | 0.39 |
| | Surrogates | 0.20 [0.20, 0.21] | 0.29 [0.28, 0.30] | 0.50 [0.46, 0.54] | 0.51 [0.46, 0.60] |
| Separate blocks | White noise | 0.88 | 1.60 | 1.01 | 1.00 |
| | AR(1) | 1.20 | 1.03 | 0.97 | 1.00 |
| | Surrogates | 2.02 [0.54, 7.71] | 3.00 [0.60, 12.31] | 1.78 [0.79, 24.06] | 2.51 [0.88, 117.77] |
| Causal, fixed | White noise | 1.00 | 1.00 | 1.00 | 1.00 |
| | AR(1) | 1.03 | 1.02 | 1.03 | 1.01 |
| | Surrogates | 1.02 [1.00, 1.04] | 1.03 [1.00, 1.04] | 1.04 [0.99, 1.16] | 1.05 [1.00, 1.18] |
| Causal, expanding | White noise | 1.00 | 1.00 | 1.00 | 1.00 |
| | AR(1) | 1.01 | 1.01 | 1.04 | 1.03 |
| | Surrogates | 1.00 [1.00, 1.02] | 1.01 [0.99, 1.07] | 1.01 [1.00, 1.06] | 1.02 [0.98, 1.09] |

# S5 Effective-Lead Curves and Reference Forecasts

Tables S12 and S13 give the effective-lead curves of Figure 3 of the article at selected leads, Table S14 the pooled RMSE of all forecasts of the smoothed SSN, and Table S15 their ratios to McNish–Lincoln (NOAA form), which Figure 7 of the article shows for the raw-input models. Suffix A marks smoothed inputs (lags ending at $t - 6$ months or $t - 40$ days) and suffix B raw inputs (lags ending at the information date $t$). Table S11 translates common nominal horizons into effective leads, with the share of the target that is already observed at the information date and, for the smoothed SSN, the error that the same horizon label carries under the two conventions.

Across the 13 test cycles the median per-cycle RMSE ratio of AR-B to AR-A is 0.983 at $L = 1$ (AR-B better in 10 cycles, Wilcoxon $p = 0.0574$), 0.991 at $L = 6$ (8 cycles, $p = 0.3054$), 0.993 at $L = 12$ (9 cycles, $p = 0.3396$), and 0.999 at $L = 24$ (8 cycles, $p = 0.8926$). The number of lags chosen on validation covers the whole grid for both kinds of input. Against climatology the median per-cycle ratio of AR-B is 0.353 at $L = 1$ (13 of 13 cycles, $p = 0.0002$), 0.609 at $L = 6$ (12 cycles, $p = 0.0017$), 0.805 at $L = 12$ (9 cycles, $p = 0.0574$), and 0.995 at $L = 24$ (7 cycles, $p = 0.7354$). The fitted single coefficient of McNish–Lincoln falls from 0.977–0.969 at one month to 0.424–0.434 at 24 months (first and last test cycle).

Table S11: Nominal horizon $h$ and effective lead $L$ on centred-smoothed targets. “Observed” is the share of the weight of the centred mean that falls on data up to the information date (13-month smoothed SSN: weights 1/24 at the ends and 1/12 inside; 81-day F10.7 mean: equal weights). For the SSN, pooled RMSE over test Cycles 12–24 of the autoregression on smoothed lags reported at nominal horizon $h$ (AR-A at $L = h - 6$) and of the autoregression on raw lags at a true lead of $h$ months (AR-B at $L = h$).

| Target | $h$ | $L$ | Observed | AR-A labelled $h$ | AR-B at lead $h$ |
|---|---:|---:|---:|---:|---:|
| 13-month SSN | 1 month | −5 | 96% | 1.13 | 11.20 |
| | 3 months | −3 | 79% | 4.62 | 14.64 |
| | 6 months | 0 | 54% | 9.67 | 20.63 |
| | 12 months | 6 | 4% | 20.74 | 27.45 |
| | 24 months | 18 | 0% | 32.64 | 36.49 |
| 81-day F10.7 | 1 day | −39 | 99% | | |
| | 27 days | −13 | 67% | | |
| | 40 days | 0 | 51% | | |
| | 54 days | 14 | 33% | | |

For F10.7, Table S13 includes the single-coefficient McNish–Lincoln forecast applied to the 81-day series with its 40-day delay, which is not a traditional use of the method. In this setup it has a larger pooled RMSE than persistence at every lead above −40 days, and the linear model a smaller one. With three test cycles the per-cycle picture is descriptive only. The RMSE of AR-B at $L = 1$ is 7.79, 8.83, and 5.28 sfu in Cycles 22, 23, and 24, against 12.55, 8.81, and 10.32 sfu for McNish–Lincoln; at $L = 54$ the values are 18.68, 16.65, 12.52 against 20.06, 13.40, 19.72. McNish–Lincoln is therefore better than the AR in Cycle 23 at $L = 54$, level with it at $L = 1$, and worse in the other two cycles.

Table S12: Pooled test RMSE of the 13-month smoothed SSN (Cycles 12–24) against effective lead $L$ in months. $h$ is the nominal horizon of a model that reads the smoothed series (smoothed inputs). AR-A reads smoothed lags ending at $t - 6$; AR-B reads raw monthly lags ending at $t$. Selected leads; the full curve is in Figure 3 of the article.

| $L$ | $h = L + 6$ | Persistence | Climatology | AR-A | AR-B |
|---:|---:|---:|---:|---:|---:|
| −6 | 0 | 0.00 | 35.18 | 0.00 | 0.03 |
| −5 | 1 | 3.87 | 35.40 | 1.13 | 0.99 |
| −4 | 2 | 7.50 | 35.62 | 2.91 | 2.71 |
| −3 | 3 | 10.90 | 35.84 | 4.62 | 4.37 |
| −2 | 4 | 14.17 | 36.05 | 6.28 | 5.99 |
| −1 | 5 | 17.37 | 36.27 | 7.95 | 7.72 |
| 0 | 6 | 20.51 | 36.49 | 9.67 | 9.44 |
| 1 | 7 | 23.61 | 36.70 | 11.41 | 11.20 |
| 2 | 8 | 26.66 | 36.90 | 13.16 | 12.86 |
| 3 | 9 | 29.67 | 37.10 | 14.93 | 14.64 |
| 6 | 12 | 38.43 | 37.62 | 20.74 | 20.63 |
| 9 | 15 | 46.49 | 38.04 | 25.03 | 24.71 |
| 12 | 18 | 54.22 | 38.44 | 27.81 | 27.45 |
| 18 | 24 | 68.60 | 39.33 | 32.64 | 32.98 |
| 24 | 30 | 81.36 | 40.34 | 36.42 | 36.49 |

Table S13: Pooled test RMSE (sfu) of the 81-day centred F10.7 mean (Cycles 22–24) against effective lead $L$ in days. $h = L + 40$ is the nominal horizon of a model that reads the smoothed series (smoothed inputs). McNish–Lincoln is the single-coefficient form applied to the smoothed series with its 40-day delay.

| $L$ | $h = L + 40$ | Persistence | McNish–Lincoln | AR-A | AR-B |
|---:|---:|---:|---:|---:|---:|
| −40 | 0 | 0.00 | 0.00 | 0.00 | 0.00 |
| −30 | 10 | 3.33 | 3.77 | 2.71 | 2.34 |
| −20 | 20 | 5.51 | 6.18 | 4.46 | 3.93 |
| −10 | 30 | 7.48 | 8.30 | 6.05 | 5.44 |
| −1 | 39 | 9.22 | 10.15 | 7.78 | 7.13 |
| 0 | 40 | 9.40 | 10.34 | 7.97 | 7.32 |
| 1 | 41 | 9.58 | 10.53 | 8.16 | 7.50 |
| 7 | 47 | 10.62 | 11.63 | 9.17 | 8.52 |
| 14 | 54 | 11.76 | 12.82 | 10.31 | 9.70 |
| 27 | 67 | 13.71 | 14.83 | 12.59 | 12.17 |
| 40 | 80 | 15.44 | 16.55 | 14.86 | 14.65 |
| 54 | 94 | 16.78 | 17.75 | 16.25 | 16.09 |

Table S14: 13-month smoothed SSN, test Cycles 12–24: pooled test RMSE by effective lead $L$ in months. Suffix A: smoothed lags ending at $t - 6$; suffix B: raw monthly lags ending at $t$.

| Forecast | $L = 1$ | $L = 6$ | $L = 12$ | $L = 24$ |
|:---|---:|---:|---:|---:|
| Persistence | 23.61 | 38.43 | 54.22 | 81.36 |
| Climatology | 36.70 | 37.62 | 38.44 | 40.34 |
| McNish–Lincoln (single coefficient) | 13.94 | 20.73 | 26.57 | 36.21 |
| McNish–Lincoln (NOAA form) | 12.80 | 19.33 | 25.57 | 36.82 |
| Analogs | 17.83 | 26.62 | 32.17 | 45.28 |
| AR-A | 11.41 | 20.74 | 27.81 | 36.42 |
| AR-B | 11.20 | 20.63 | 27.45 | 36.49 |
| LSTM-A | 12.76 | 21.65 | 28.83 | 39.24 |
| LSTM-B | 11.17 | 19.07 | 26.06 | 39.17 |
| DLinear-A | 12.34 | 22.77 | 29.52 | 37.50 |
| DLinear-B | 11.02 | 20.26 | 27.86 | 36.52 |

Table S15: 13-month smoothed SSN: pooled RMSE ratio of each forecast to McNish–Lincoln (NOAA form), with the 95% interval from 4000 resamples of the 13 test cycles (first line), and number of cycles in which the forecast is better, median per-cycle ratio, and paired Wilcoxon $p$ (second line). Ratios below 1 favour the forecast.

| Forecast | $L = 1$ | $L = 6$ | $L = 12$ | $L = 24$ |
| --- | --- | --- | --- | --- |
| Persistence | 1.84 [1.62, 2.04] | 1.99 [1.74, 2.20] | 2.12 [1.82, 2.40] | 2.21 [1.85, 2.59] |
| | 0/13; 1.95; $p = 0.0002$ | 0/13; 2.14; $p = 0.0002$ | 0/13; 2.21; $p = 0.0002$ | 0/13; 2.39; $p = 0.0002$ |
| Climatology | 2.87 [2.25, 3.40] | 1.95 [1.60, 2.23] | 1.50 [1.26, 1.69] | 1.10 [0.95, 1.20] |
| | 0/13; 2.48; $p = 0.0002$ | 1/13; 1.73; $p = 0.0005$ | 1/13; 1.42; $p = 0.0024$ | 4/13; 1.09; $p = 0.2439$ |
| McNish–Lincoln (single coefficient) | 1.09 [1.01, 1.16] | 1.07 [0.98, 1.15] | 1.04 [0.92, 1.12] | 0.98 [0.86, 1.07] |
| | 3/13; 1.07; $p = 0.0681$ | 3/13; 1.09; $p = 0.2163$ | 4/13; 1.08; $p = 0.4143$ | 7/13; 0.99; $p = 0.6355$ |
| Analogs | 1.39 [1.23, 1.56] | 1.38 [1.22, 1.52] | 1.26 [1.14, 1.39] | 1.23 [1.10, 1.42] |
| | 2/13; 1.32; $p = 0.0012$ | 1/13; 1.34; $p = 0.0012$ | 1/13; 1.15; $p = 0.0012$ | 3/13; 1.18; $p = 0.0046$ |
| AR-A | 0.89 [0.82, 0.96] | 1.07 [0.97, 1.18] | 1.09 [0.97, 1.24] | 0.99 [0.89, 1.10] |
| | 10/13; 0.89; $p = 0.0266$ | 4/13; 1.09; $p = 0.1465$ | 3/13; 1.06; $p = 0.1272$ | 5/13; 1.04; $p = 0.4973$ |
| AR-B | 0.87 [0.81, 0.95] | 1.07 [0.97, 1.17] | 1.07 [0.96, 1.23] | 0.99 [0.90, 1.11] |
| | 10/13; 0.90; $p = 0.0171$ | 4/13; 1.11; $p = 0.1465$ | 3/13; 1.03; $p = 0.1677$ | 6/13; 1.06; $p = 0.6355$ |
| LSTM-A | 1.00 [0.91, 1.10] | 1.12 [1.02, 1.21] | 1.13 [0.98, 1.29] | 1.07 [0.92, 1.25] |
| | 8/13; 0.98; $p = 0.8926$ | 3/13; 1.16; $p = 0.0574$ | 3/13; 1.14; $p = 0.1465$ | 6/13; 1.00; $p = 0.8926$ |
| LSTM-B | 0.87 [0.78, 0.95] | 0.99 [0.89, 1.07] | 1.02 [0.91, 1.14] | 1.06 [0.87, 1.28] |
| | 10/13; 0.81; $p = 0.0171$ | 6/13; 1.02; $p = 0.7354$ | 6/13; 1.03; $p = 0.6355$ | 6/13; 1.03; $p = 0.7869$ |
| DLinear-A | 0.96 [0.89, 1.02] | 1.18 [1.06, 1.30] | 1.15 [1.03, 1.31] | 1.02 [0.93, 1.12] |
| | 8/13; 0.98; $p = 0.3757$ | 2/13; 1.15; $p = 0.0081$ | 2/13; 1.19; $p = 0.0215$ | 5/13; 1.06; $p = 0.2734$ |
| DLinear-B | 0.86 [0.80, 0.93] | 1.05 [0.95, 1.15] | 1.09 [0.97, 1.25] | 0.99 [0.91, 1.09] |
| | 10/13; 0.87; $p = 0.0061$ | 4/13; 1.07; $p = 0.1465$ | 4/13; 1.04; $p = 0.1272$ | 5/13; 1.03; $p = 0.6848$ |

# S6 Reference Forecasts in the Decomposition Experiment and Selection on the Test Cycles

In the decomposition experiment the reference forecasts are applied to the series being forecast, the raw monthly SSN and the daily F10.7; for McNish–Lincoln this is not the traditional use (deviation D10). For the raw monthly SSN the references have pooled test RMSEs between 25.85 (analogs) and 43.34 (climatology) at one month and between 42.66 (McNish–Lincoln, single coefficient) and 76.31 (persistence) at 24 months. The ridge model without decomposition has skill 0.140, 0.070, 0.001, and $-0.034$ at 1, 6, 12, and 24 months against the strongest reference on the same test months, which is analogs at 1 and 6 months and McNish–Lincoln at 12 and 24 months. Against the reference chosen on validation the skill is 0.139, 0.089, 0.071, and 0.125. On raw monthly values the linear model thus has no measurable skill over McNish–Lincoln at 12 months and beyond when the reference is the best one on the test months, and a modest skill when the reference is chosen as the model is. The two numbers side by side show how much the choice of reference on the test set matters. With the global decomposition and the per-mode sum use the skill at one month against the strongest reference rises from 0.140 to 0.789, and against persistence from 0.179 to 0.798.

For daily F10.7 the references have RMSEs of 18.18 sfu (persistence) at one day and 27.36 sfu (three-rotation recurrence) at 7, 18, and 27 days, the latter being the strongest reference at those horizons. The ridge model without decomposition has an RMSE of 18.41 sfu at one day, slightly above persistence (skill $-0.025$), and skill 0.119, 0.171, and 0.089 against the three-rotation recurrence at 7, 18, and 27 days.

The protocol asks for results chosen on validation to be reported next to the best result on the test cycles. For the ridge model on raw monthly SSN without decomposition, the pooled RMSE of the configuration chosen on validation is 23.97, 31.26, 35.74, and 43.39 at the four horizons; the best configuration on the test cycles gives 23.83, 29.95, 34.16, and 41.90. Choosing two hyperparameters of a linear model on the test cycles thus lowers the RMSE by more than one unit at 6 to 24 months. The differences between causal decomposition variants are of the same size or smaller: for modes + raw with the expanding window at $\alpha = 1000$ the two numbers are 30.66 and 30.05 at six months. Where the validation block is not representative, the gap is

much larger. For the separate-block regime with modes only at $\alpha = 1000$ the pair is 72.99 against 19.06 at one month, and for daily F10.7 without decomposition it is 18.41 against 16.56 sfu at one day. For the networks of the effective-lead experiment, trained on the training block, the best configuration on the test cycles has a pooled RMSE 2% to 13% lower than the configuration chosen on validation up to $L = 12$, and 22% lower for the LSTM with raw inputs at $L = 24$ (30.76 against 39.66).

## S7 Pilot Comparison of Networks with the Linear Model

Before the protocol was written, a pilot on a single chronological 80/20 split (657 test months, 1968 to 2022) compared the network chosen on validation with the linear AR chosen on validation, by circular block bootstrap (Table S16). This comparison is exploratory and is not part of the argument of the article. It uses the pilot split, its grid still included a convolutional network that was dropped from the protocol runs (deviation D17), and it is biased in favour of the AR, which was refit on training plus validation while the networks were trained on the training block only. The RMSE ratios of network to AR are 0.994, 0.983, and 0.966 at 1, 6, and 12 months, and every interval includes 1, with limits near 0.84 and 1.17 at 12 months. The pilot can neither show a gain from the networks nor exclude a gain or a loss of the order of 15%. The comparison under the protocol, with the networks and the AR both refit on training plus validation, is in Table S25.

Table S16: Pilot (exploratory, single 80/20 split, before the protocol was written; the pilot grid still included a convolutional network, dropped from the protocol runs, deviation D17): RMSE ratio of the network chosen on validation to the linear AR chosen on validation for the 13-month smoothed SSN, with 95% circular block bootstrap intervals for three block lengths. Smoothed inputs: lags ending at $t - 6$; raw inputs: monthly lags ending at $t$. The AR reads raw monthly lags in all three rows. Ratios below 1 favour the network.

| | | RMSE | | | 95% interval, block length | | |
|---|---|---|---|---|---|---|---|
| $h$ | Network | Network | AR(132) | Ratio | 24 months | 66 months | 132 months |
| 1 | LSTM, raw inputs | 10.71 | 10.77 | 0.994 | [0.895, 1.104] | [0.884, 1.121] | [0.907, 1.127] |
| 6 | CNN, smoothed inputs | 20.42 | 20.78 | 0.983 | [0.876, 1.121] | [0.867, 1.144] | [0.870, 1.161] |
| 12 | CNN, smoothed inputs | 27.45 | 28.43 | 0.966 | [0.847, 1.126] | [0.839, 1.152] | [0.838, 1.165] |

## S8 Comparison in the Metrics of Jeon et al. and Şimşek et al. (Exploratory)

The quantities of this section were computed from saved test predictions, after test results had been seen (deviation D16). They are: the fraction of the global apparent gain retained by the separate-block regime, in the metric of Jeon et al. (2026),

$$(\text{MAE}_{\text{causal}} - \text{MAE}_{\text{separate}})/(\text{MAE}_{\text{causal}} - \text{MAE}_{\text{global}});$$

the reconstruction floor of Şimşek et al. (2026), the RMSE of the reconstruction residual over the test months; and a rerun of the scores with forecasts clipped to the range of the series before the test cycle, as Jeon et al. (2026) do.

Jeon et al. (2026) found that the separate-block regime retains 77% to 101% of the apparent gain. With one model per mode and a one-month horizon our retained fraction is 0.95, 0.95, and 1.04 for $\alpha = 200$, 1000, and 5000 (Table S6), inside their range. The fraction falls with horizon and is lower for the uses that predict the raw series: at $\alpha = 200$ it is 0.74 to 0.79 at 6

to 24 months with the per-mode sum use, and 0.54 at one month and 0.13 at 24 months with the modes only use. The negative pooled value at six months for $\alpha = 1000$ comes from Cycle 12 (Section 3.2.3 of the article); the median over cycles is 0.51.

Şimşek et al. (2026) showed that the one-step error of a full-series VMD hybrid converges to the reconstruction error of the decomposition (a ratio of 1.04 in their data). Table S17 repeats that comparison on our series. For the per-mode sum use our result agrees with theirs: the one-step error of the global regime is 1.00 to 1.26 times the floor for the SSN and 1.00 to 1.12 times for F10.7. The floor does not bound the uses that predict the raw series. With the modes only use the one-step error is below the floor, 0.26 to 0.53 times for the SSN and 0.27 to 0.84 times for F10.7. The model is not limited by the reconstruction residual there, because its target is the raw series: with enough lags of all modes the regression can undo part of the two-sided filtering. The second exploratory control supports this reading. Adding one model for the residual (per-mode sum + residual) lowers the global one-step RMSE at $\alpha = 1000$ from 11.89 to 7.44.

Table S17: Reconstruction floor of the global VMD over the test months (RMSE of the series minus the sum of the modes) and the one-step test RMSE of the global regime, in absolute value and as a multiple of the floor. (deviation D16).

| | | | per-mode sum | | modes only | | | |
|---|---|---|---|---|---|---|---|---|
| Series | $\alpha$ | Floor | RMSE | × floor | RMSE | × floor | None | VMD iterations |
| SSN | 200 | 4.97 | 6.25 | 1.26 | 1.27 | 0.26 | 23.97 | 383 |
| | 1000 | 11.34 | 11.89 | 1.05 | 4.90 | 0.43 | 23.97 | 254 |
| | 5000 | 20.82 | 20.84 | 1.00 | 11.05 | 0.53 | 23.97 | 126 |
| F10.7 | 200 | 3.71 | 4.14 | 1.12 | 0.99 | 0.27 | 18.41 | 146 |
| | 1000 | 8.61 | 9.05 | 1.05 | 6.95 | 0.81 | 18.41 | 415 |
| | 5000 | 11.61 | 11.58 | 1.00 | 9.70 | 0.84 | 18.41 | 499[a] |

[a] Not converged within the limit of 500 iterations.

Jeon et al. (2026) clip every forecast to the range of the fitting targets, which prevents very large errors by construction. We repeated the scoring with forecasts clipped to the range of the series before the test cycle. Clipping does not explain the instability of the separate-block regime. For the modes only use at $\alpha = 5000$ and $h = 1$ the pooled ratio falls from 17.40 to 3.25, and the worst cycle from 70.49 to 12.40. After clipping, the separate-block regime with this use at $\alpha \geq 1000$ is still 1.74 to 3.25 times worse than no decomposition in the pooled RMSE, and 5.68 to 12.40 times worse in the worst cycle. For the per-mode sum use clipping changes little (at $\alpha = 1000$ and six months, from 2.10 to 1.73).

# S9 Daily F10.7 in the Decomposition Experiment

The decomposition experiment was repeated with ridge regression on the daily F10.7, with test Cycles 22 to 24 and horizons of 1, 7, 18, and 27 days (Table S2 and Figure S1). With three test cycles the per-cycle results are descriptive and no interval is given. The undecomposed ridge model is itself a weak forecast of the daily series at the shortest horizon: at one day its pooled RMSE is 18.41 sfu, slightly above the 18.18 sfu of persistence.

The daily series shows the same pattern as the SSN under the global regime: the per-mode sum ratios are 0.49, 0.45, 0.52, and 0.81 at 1, 7, 18, and 27 days, and the variant is better in all three cycles at every horizon. The separate-block regime is unstable here as well. Its ratios with the per-mode sum use are 1.69, 1.79, 3.34, and 2.39, with Cycle 23 carrying 95% to 98% of the squared error, and median per-cycle ratios of 0.67, 0.85, 0.98, and 0.98. In the metric of Jeon et al. (2026) the retained fraction is low or negative in most cells: the regime keeps little

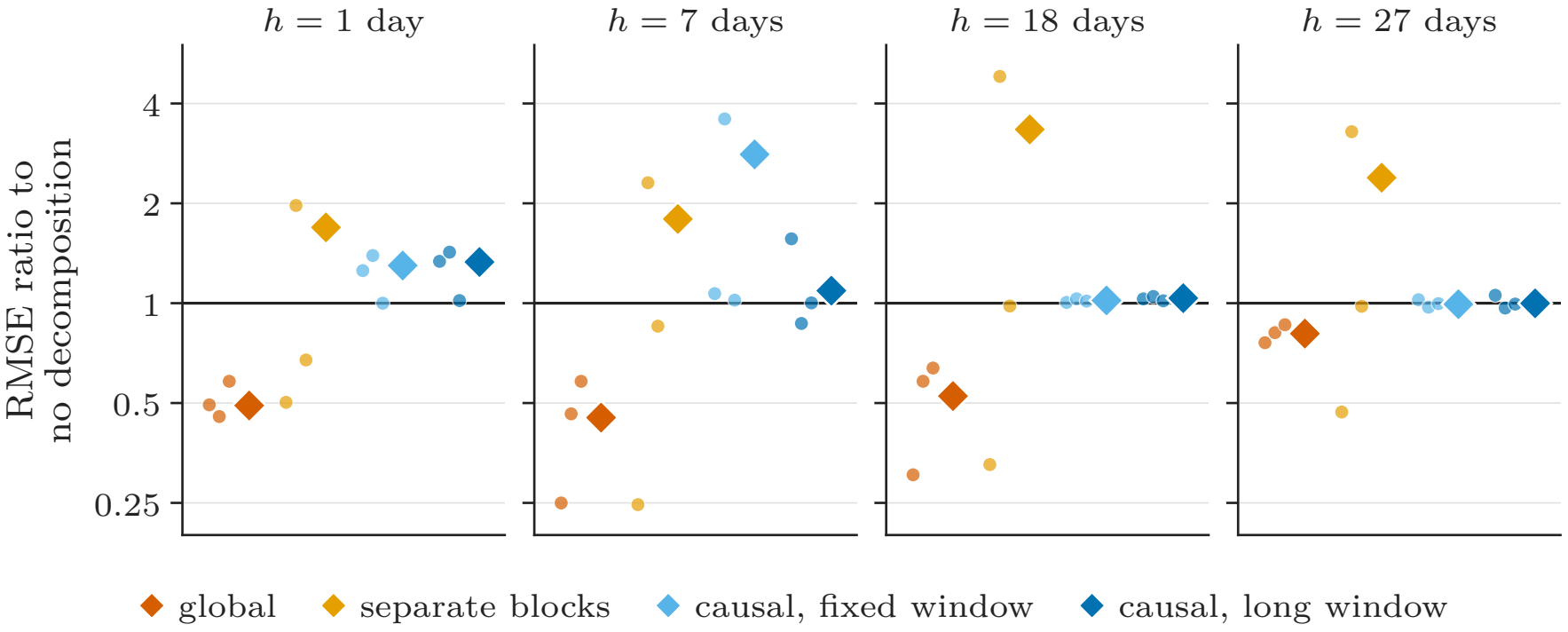


Figure S1: Daily F10.7 repeats the pattern of the sunspot number: the global decomposition lowers the apparent error in all three test Cycles at every horizon, and the causal decompositions do not. RMSE ratio to no decomposition in each test cycle (points) and pooled (diamond), for four regimes and four horizons $h$ (per-mode sum use, $\alpha = 1000$). With three cycles no interval is shown.

of the global apparent gain and is often worse than the causal regime.

The causal results are dominated by single cycles and by the selection on one validation cycle. With the fixed 96-day window the ratios are 1.30, 2.81, 1.02, and 0.99, and with the 2048-day window 1.33, 1.09, 1.04, and 1.00. In the first case the configuration chosen on validation has a pooled RMSE of 72.14 sfu at seven days, while the best configuration on the test cycles has 24.66 sfu, and one cycle carries 94% of the squared error. The squared-error scores of daily F10.7 are heavy-tailed: without decomposition the pooled RMSE at one day is 18.41 sfu and the pooled MAE 4.80 sfu. The smallest detectable change, which with three cycles is a lower bound, ranges from 1.6% to 201.9% over the four regimes and horizons (Table S5). Many causal decompositions of the daily series stop at the iteration limit, up to 7384 of 21786 for the long window at $\alpha = 200$, and the global decomposition at $\alpha = 5000$ did not converge within the limit. We therefore draw no conclusion on causal decomposition for F10.7 beyond the absence of a consistent gain.

# S10 Re-Implemented NOAA/SWPC Prediction (Exploratory)

As a second operational method we re-implemented the published algorithm of the experimental solar-cycle prediction of NOAA/SWPC (Miesch, 2024) and applied it on the same rolling origin (deviation D12). The cycle shape of Hathaway et al. (1994),

$$f(t) = \frac{A\,(t - t_0)^3}{\exp[(t - t_0)^2/b^2] - c}, \qquad b = 15.6 + 8.18\,A^{-1/4}, \quad c = 0.42 \quad (t \text{ in months}), \tag{S1}$$

is fitted for $A$ and $t_0$ to the raw monthly SSN of the current cycle up to the origin, with $b$ and $c$ as fixed by the 2019 prediction panel (NOAA/NASA Solar Cycle 25 Prediction Panel, 2019). The prediction is the mean of this fit and the fit made nine months earlier.

Four points limit what this comparison can show. These are not archived forecasts: we found no archive of the monthly forecasts as issued, and what enters the paper is the published algorithm applied by us. Two forms are reported. The “SWPC curve” is the curve value at the target month. The “SWPC composite” applies Equation 1 of the article to the observed monthly values up to the origin followed by the curve, which is the rule of Miesch (2024) for the transition period; it differs from the curve only for $L \leq 6$. Two subsets of origins are reported: origins at least 24 months into the cycle, as in SWPC practice, and at least 36 months; the second subset was added after the results for the first had been seen. The fit window (from

the official minimum), the nine starting points, and the bounds on $t_0$ are our choices, and the constants $b$ and $c$ were calibrated on the whole record, test cycles included, which favours this method slightly. A rough causal recalibration of $b$ and $c$ did not make the curve worse (pooled RMSE 17.55, 20.59, 22.32, and 22.47 at the four leads, origins at least 24 months into the cycle).

Table S18 and Figure S2 compare the two forms with McNish–Lincoln and the raw-input models on identical target months. McNish–Lincoln is here in the single-coefficient form, not in the NOAA form of Section 3.3 of the article. Of the 64 intervals computed (32 in the table) we report those that exclude 1, without correction for multiplicity.

Table S18: 13-month smoothed SSN, test Cycles 12–24: the re-implemented NOAA/SWPC prediction and other forecasts on identical target months, by effective lead $L$ in months, for two subsets of forecast origins. Top: pooled test RMSE; the composite form differs from the curve only for $L \leq 6$. Bottom: pooled RMSE ratio of each forecast to the SWPC curve, with a 95% interval from resampling the 13 test cycles (4000 resamples); below 1, the forecast has the lower error. McNish–Lincoln is in the single-coefficient form.

| Origins | Forecast | $L = 1$ | $L = 6$ | $L = 12$ | $L = 24$ |
| --- | --- | --- | --- | --- | --- |
| *Pooled RMSE* | | | | | |
| $\geq$ 24 months | SWPC curve | 18.34 | 21.98 | 24.26 | 24.44 |
| | SWPC composite | 12.12 | 20.91 | 24.26 | 24.44 |
| | McNish–Lincoln | 14.06 | 19.70 | 22.80 | 24.95 |
| | AR-B | 11.39 | 20.31 | 25.33 | 25.88 |
| | LSTM-B | 11.74 | 19.66 | 24.94 | 26.60 |
| | DLinear-B | 11.24 | 19.36 | 24.34 | 25.11 |
| | $n$ (months) | 1367 | 1302 | 1224 | 1068 |
| $\geq$ 36 months | SWPC curve | 16.78 | 18.68 | 19.06 | 18.14 |
| | SWPC composite | 10.73 | 17.67 | 19.06 | 18.14 |
| | McNish–Lincoln | 13.23 | 17.91 | 19.44 | 21.26 |
| | AR-B | 11.14 | 19.98 | 24.17 | 25.05 |
| | LSTM-B | 11.53 | 18.99 | 22.36 | 25.34 |
| | DLinear-B | 11.02 | 18.89 | 22.85 | 23.76 |
| | $n$ (months) | 1211 | 1146 | 1068 | 912 |
| *Ratio to the SWPC curve [95% interval]* | | | | | |
| $\geq$ 24 months | McNish–Lincoln | 0.77 [0.69, 0.83] | 0.90 [0.81, 0.98] | 0.94 [0.83, 1.05] | 1.02 [0.86, 1.21] |
| | AR-B | 0.62 [0.56, 0.70] | 0.92 [0.82, 1.06] | 1.04 [0.90, 1.22] | 1.06 [0.90, 1.28] |
| | LSTM-B | 0.64 [0.56, 0.72] | 0.89 [0.78, 1.01] | 1.03 [0.89, 1.17] | 1.09 [0.84, 1.37] |
| | DLinear-B | 0.61 [0.55, 0.69] | 0.88 [0.77, 1.00] | 1.00 [0.86, 1.16] | 1.03 [0.89, 1.22] |
| $\geq$ 36 months | McNish–Lincoln | 0.79 [0.69, 0.88] | 0.96 [0.82, 1.09] | 1.02 [0.84, 1.20] | 1.17 [0.91, 1.45] |
| | AR-B | 0.66 [0.58, 0.75] | 1.07 [0.92, 1.24] | 1.27 [1.07, 1.51] | 1.38 [1.11, 1.69] |
| | LSTM-B | 0.69 [0.56, 0.81] | 1.02 [0.81, 1.23] | 1.17 [0.95, 1.39] | 1.40 [0.99, 1.90] |
| | DLinear-B | 0.66 [0.58, 0.74] | 1.01 [0.87, 1.16] | 1.20 [1.00, 1.42] | 1.31 [1.07, 1.58] |

At short leads the composite form matters. At one month the curve value alone has a larger error than every other forecast: its pooled RMSE is 18.34, against 11.39 for AR-B, and all four other forecasts are better than it in at least 12 of 13 cycles in both origin subsets. The comparison is not fair to the method, because the curve ignores the months of the target window that are already observed. The composite form, which uses them, has an RMSE of 12.12. Against the composite form McNish–Lincoln is worse at one month (better in 3 of 13 cycles, median ratio 1.23, $p = 0.0171$), and the three models are not distinguishable from it (median ratios 0.90 to 0.93, $p \geq 0.3054$; origins at least 24 months into the cycle). In the cycle-resampling intervals, the data-driven models are better than the curve value at one month, and DLinear-B also at six months (0.88 [0.77, 1.00]); against the composite form no data-driven model is better at any lead. McNish–Lincoln is better than the curve value at one and six months for origins at least 24 months into the cycle.

At long leads the curve fit gains as the cycle advances. For origins at least 24 months into

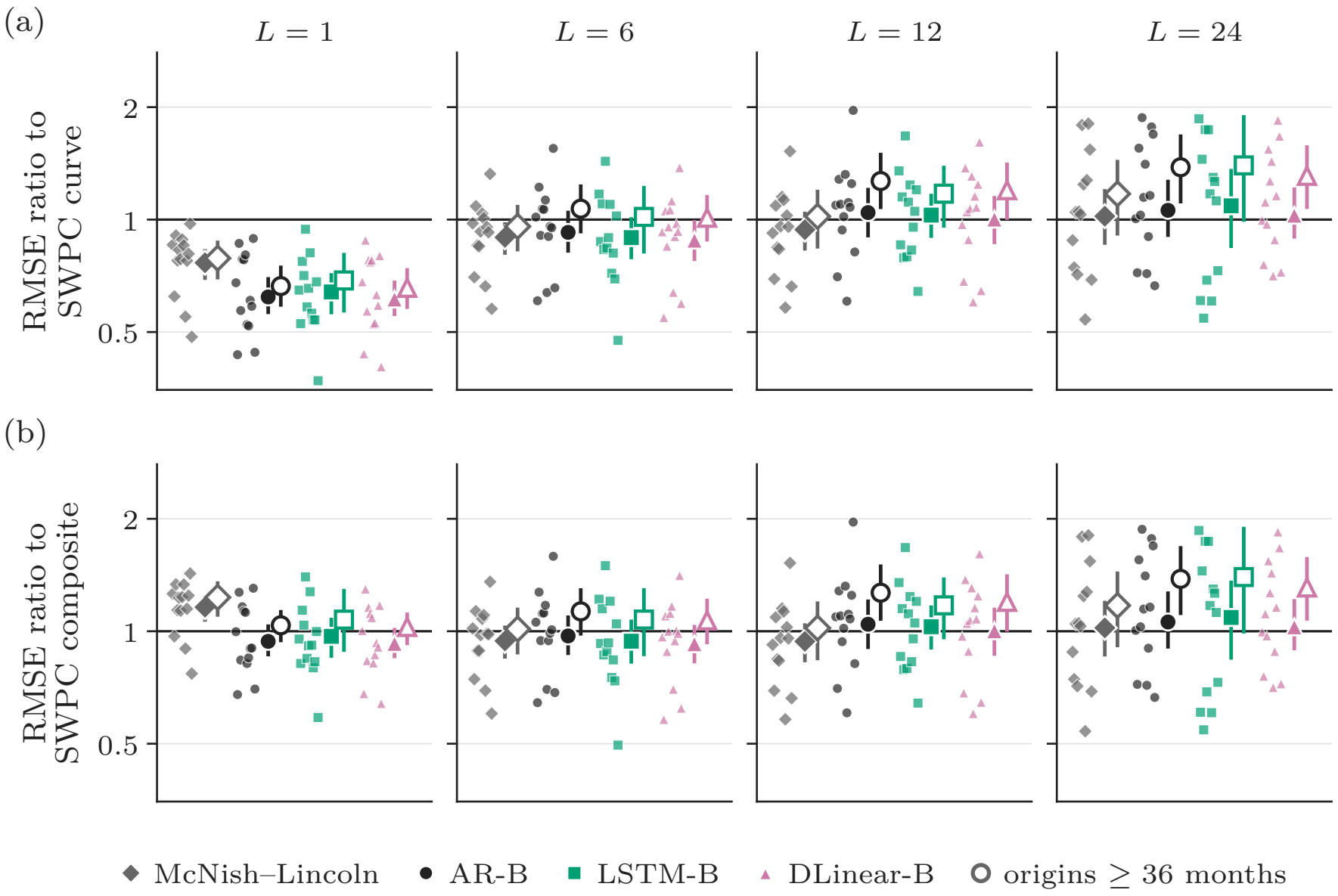


Figure S2: Exploratory comparison with the re-implemented NOAA/SWPC prediction: the models have lower error than the SWPC curve only at the shortest lead, and from six months on none is better than it. RMSE ratio of McNish–Lincoln, AR-B, LSTM-B and DLinear-B to (a) the SWPC curve and (b) the composite SWPC form at four effective leads $L$ (months), on identical target months. Points: test Cycles, origins at least 24 months into the cycle; filled symbol and bar: pooled ratio and 95% interval from resampling cycles; open symbol: origins at least 36 months into the cycle. Below 1: lower error than SWPC.

the cycle, no forecast is distinguishable from the SWPC curve per cycle at 12 and 24 months (median ratios 0.96 to 1.17, $p \geq 0.2163$). For origins at least 36 months into the cycle the curve has the lowest pooled RMSE at 12 and 24 months (19.06 and 18.14, against 24.17 and 25.05 for AR-B). AR-B is then better than the curve in 3 and 2 of 13 cycles, with median ratios of 1.37 ($p = 0.0215$) and 1.51 ($p = 0.0134$), and DLinear-B in 4 and 2 cycles, with 1.41 ($p = 0.1099$) and 1.50 ($p = 0.0134$). For the LSTM the per-cycle test is not significant (median ratios 1.27 and 1.13, $p = 0.2734$ and $p = 0.1677$). In the intervals of Table S18 the curve is better than AR-B at 12 and 24 months and than DLinear-B at 24 months; the other differences, including DLinear-B at 12 months ([1.00, 1.42]), are not resolved. The pooled result does not hold in every cycle. In Cycle 24 alone, for origins at least 24 months into the cycle, the curve has an RMSE of 26.65 and 28.08 at 12 and 24 months, against 17.64 and 19.37 for McNish–Lincoln and 21.83 and 18.67 for AR-B.

In our protocol, then, a parametric cycle shape fitted to three or more years of the current cycle may be a stronger reference at leads of one to two years than the autoregressive models. Because the origin subset was added after the first results were seen, the intervals are read without correction for multiplicity, and the constants of the shape used all cycles, we take this as a pointer for further work and not as a result.

# S11 Sensitivity Analyses

Restricting the sunspot record to 1849 onwards leaves the lead shift unchanged. AR-A reported as one month ahead has a pooled RMSE of 1.19, and 12.43 at an effective lead of one month (Cycles 14–24, against 1.13 and 11.41 on the full record and Cycles 12–24); reported as 12 months ahead it has 22.36, and 30.12 at an effective lead of 12 months. Errors are larger because the training record is a century shorter, and raw inputs are now slightly better than smoothed ones:

the pooled ratio of AR-B to AR-A is 0.954 [0.933, 0.972], 0.969 [0.936, 0.998], 0.976 [0.966, 0.991], and 0.958 [0.925, 0.995] at $L = 1$, 6, 12, and 24. On the full record the same eleven cycles give ratios of 0.981, 0.996, 1.001, and 1.004, so the difference comes from the shorter record and not from the choice of test cycles.

For the decomposition experiment the test cycles are 15 to 24: with the common first fitting row (420 months, the largest requirement of any regime) Cycle 14 has no training rows (deviation D20). The global regime keeps the apparent gain: for the per-mode sum use at $\alpha = 1000$ the ratios are 0.49, 0.41, 0.61, and 0.74 at 1, 6, 12, and 24 months, lower in every one of the ten cycles up to 12 months. The separate-block regime keeps most of it, with ratios of 0.49, 0.62, 0.66, and 0.77, and without Cycle 12 in the test set none of its pooled ratios at $\alpha = 1000$ exceeds 1.03. Causal decomposition gives no gain: the ratios are 1.21, 1.07, 0.96, and 1.01 with the expanding window and 1.16, 1.11, 1.07, and 1.11 with the fixed window, and the only point below 1 has the 132-month interval [0.87, 1.02]. One causal cell is unstable ($\alpha = 5000$, modes only, 24 months: pooled ratio 15.4), and the whole excess comes from Cycle 19 (99.6% of the squared error; median per-cycle ratio 1.03): a configuration chosen on validation can give an unstable fit without any leakage, which is a further reason to report per-cycle values.

With the F10.7 flux adjusted to one astronomical unit the 81-day shift is unchanged: AR-A reported as 54 days ahead has a pooled RMSE of 9.95 sfu, against 9.38 for AR-B at the effective lead of 14 days and 15.34 for AR-A at an effective lead of 54 days (observed flux: 10.31, 9.70, and 16.25). From one day to 54 days the errors are about 2% to 7% lower with the adjusted flux, which removes the annual modulation from the Earth's orbital eccentricity. In the decomposition experiment the adjusted flux gives the same picture as the observed one. For the per-mode sum use at $\alpha = 1000$ the global ratios are 0.49, 0.45, 0.53, and 0.83 at 1, 7, 18, and 27 days (observed: 0.49, 0.45, 0.52, and 0.81); with the 2048-day causal window they are 0.99, 1.11, 1.04, and 1.02, and with the 96-day window 1.30, 2.80, 1.02, and 1.01. The one difference is the causal 2048-day ratio at one day, 0.99 against 1.33 for the observed flux; on the absolute error the two agree (1.52 and 1.53), so it reflects the heavy tail of the squared error and not a gain. The separate-block regime is again worse than no decomposition on the absolute error (1.29 to 2.29; for the observed flux 1.30 to 2.29).

The third analysis concerns the iteration limit of VMD. In the expanding-window regime 2346 of the 3025 decompositions of the AR(1) control stop at the limit of 500 iterations. With a limit of 5000 iterations 5 of 3025 do, and the reading of this control is unchanged for the global and causal regimes: the global ratios become 0.57, 0.35, 0.45, and 0.54, and the expanding-window ratios 1.08, 1.15, 1.08, and 1.05 (deviation D4). The separate-block ratios move from 0.93–0.98 to 1.01–1.12. For the SSN the number of causal decompositions at the limit is small: 27 of 3157 (fixed window) and 4 of 3025 (expanding window) at $\alpha = 1000$.

The fourth analysis concerns the number of modes. With $K = 8$ (ridge regression, all regimes, uses and values of $\alpha$; deviation D22) the conclusions do not change. At $\alpha = 1000$ with modes and raw lags, the global ratio falls to 0.05 at one month and stays below 1 up to 24 months (0.54); the causal ratios lie between 1.00 and 1.02 at all horizons; the separate-block ratios are 1.07 to 1.49, with median per-cycle ratios between 0.93 and 1.21. With the per-mode sum, the causal regimes remain worse than no decomposition (1.08 at one month with the expanding window), although eight modes leave a smaller residual than four. Convergence is worse with eight modes: in the expanding-window regime 3008 of 3025 causal decompositions stop at the iteration limit at $\alpha = 200$, 426 at $\alpha = 1000$, and 200 at $\alpha = 5000$, so the values at $\alpha = 200$ are the least reliable.

The fifth analysis concerns the method. With a MODWT multiresolution analysis (LA(8) filter, three levels) and with CEEMDAN (three intrinsic mode functions and the remainder) in place of VMD, ridge regression on the sunspot number, a causal decomposition again gives no gain, while the size of the apparent gain, its decline with horizon, and the instability of separate blocks depend on the method (Figure S6; Figure S3 shows the 13 test cycles). The global ratio

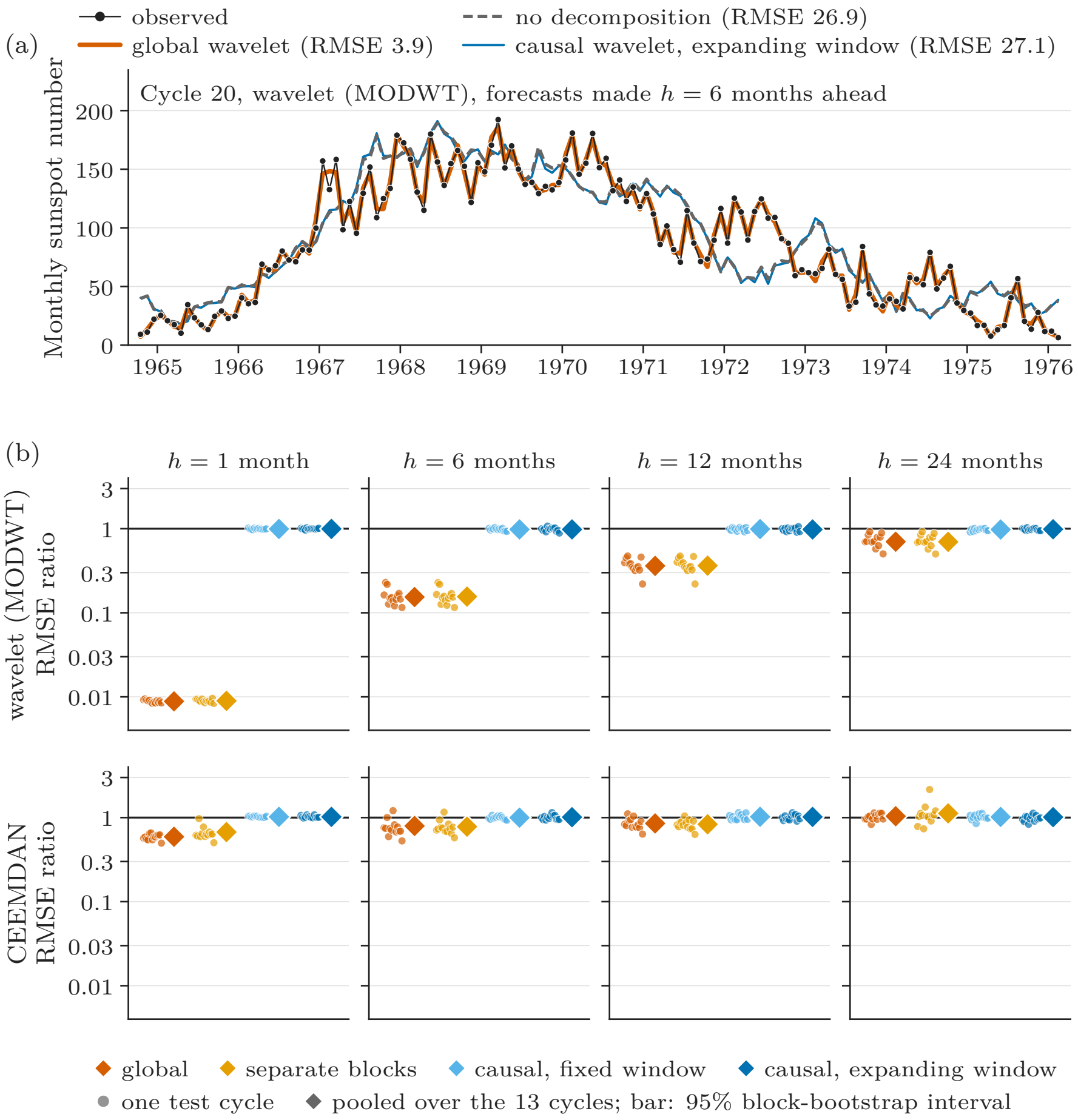


Figure S3: Figure 5 of the article for the two other decompositions. (a) Solar Cycle 20, forecasts made six months ahead with the wavelet (MODWT): observed monthly sunspot number (black) and ridge forecasts without decomposition (dashed grey), with the global decomposition (orange) and with the causal expanding-window decomposition (blue), which almost coincides with it. (b) RMSE ratio to no decomposition for the four regimes and four horizons $h$, for the wavelet (top) and CEEMDAN (bottom): one point per test cycle, diamond = pooled ratio, bar = 95% block-bootstrap interval (hidden by the diamond where narrower). Modes and raw series as inputs; below 1 means lower apparent error than without decomposition.

at one month is 0.01 with the wavelet and 0.59 with CEEMDAN; at 24 months it is 0.70 and 1.04. The causal ratios lie between 0.98 and 1.02 for both methods at every horizon. With CEEMDAN the fixed window at one month is the only causal cell whose interval excludes 1 on the side of a loss (1.02, better in 1 of 13 cycles). The separate-block regime follows the global one: exactly with the wavelet, whose filter is local, and closely with CEEMDAN, whose separate-block ratio at 24 months is above 1 (1.12); it is not unstable as with VMD. The future-replacement test gives the same binary answer for both methods: the features of the global and separate regimes change, those of the causal regimes do not. Neither method is iterative, so no convergence limit applies; with components that sum exactly to the series, the modes and the raw lags are collinear, and one ridge fit with the wavelet needed the slower SVD driver.

## S12 Protocol Record and Deviations

The protocol fixes the data, the reserve, the rolling origin, the models and their grids, the reference forecasts, the decomposition matrix, and the inference. It was written, and its SHA-256

digest recorded, on 7 December 2026, before the final runs. Of the twenty-six logged deviations (D1 to D26), thirteen were decided after test results had been seen: the two exploratory uses of the modes (D3), the bandwidths of the Diebold–Mariano test (D8), the description of the instability of the separate-block regime (D9), the re-implemented NOAA/SWPC prediction and its intervals (D12 and D18), the corrections to the reference forecasts (D14), the comparisons in the metrics of earlier studies (D16), the choice of the main decomposition variant (D21), the sensitivity to the number of modes (D22) and to the decomposition method (D23), the plan of the reserve evaluation (D24), fixed before the reserve was read, the boundary-corrected wavelet (D25), and the completed McNish–Lincoln forecast (D26).

The test period had been seen before the protocol was written. Pilot experiments used a single chronological 80/20 split with the test period 1968 to 2022, and the segment from 2023 onwards was touched once in the pilot, with persistence and an autoregression on the raw monthly series only. Apart from its single evaluation (Section 3.5 of the article), no analysis reported in this paper reads it. Deviation D5 records three further exposures to test-cycle results before the final decomposition run (a small first-version run, and test errors computed during checks of the code); the reserve was not involved, and no model, grid, or variant was chosen from those numbers. Table S19 gives the cycle dates that define the rolling origins.

Table S19: Dates of solar-cycle minima and maxima used to define rolling origins and cycle phases (official SILSO table, checked on 7 December 2026). Minima of Cycles 1 to 9 come from the same table. The maximum of Cycle 25 falls in the reserve and is not used to define phases.

| Cycle | Minimum | Maximum | Cycle | Minimum | Maximum |
|---|---|---|---|---|---|
| 10 | 1855-12 | 1860-02 | 18 | 1944-02 | 1947-05 |
| 11 | 1867-03 | 1870-08 | 19 | 1954-04 | 1958-03 |
| 12 | 1878-12 | 1883-12 | 20 | 1964-10 | 1968-11 |
| 13 | 1890-03 | 1894-01 | 21 | 1976-03 | 1979-12 |
| 14 | 1902-01 | 1906-02 | 22 | 1986-09 | 1989-11 |
| 15 | 1913-07 | 1917-08 | 23 | 1996-08 | 2001-11 |
| 16 | 1923-08 | 1928-04 | 24 | 2008-12 | 2014-04 |
| 17 | 1933-09 | 1937-04 | 25 | 2019-12 | 2024-10 |

Table S20 lists the twenty-six logged deviations from the protocol. Thirteen of them (D3, D8, D9, D12, D14, D16, D18, D21, D22, D23, D24, D25, and D26) were decided after test results had been seen. The protocol fixed a stop rule: if, for the representative variant under rolling origin, the effect of the global or separate decomposition stayed below 10% of the RMSE, the decomposition part would be reassessed before continuing. The rule was not triggered: for the per-mode sum use at $\alpha = 1000$ the effect of the global regime is 50%, 52%, 32%, and 17% of the RMSE at 1, 6, 12, and 24 months. Every ridge fit was made in single and in double precision, with single precision as the main variant. The results of the two are identical to the two decimals reported, for both series. The dependence on numerical precision seen in unregularised pilot fits does not appear once the penalty is chosen on validation, so we do not report it as a result. For stratification only, a month is at minimum within 12 months of a minimum, at maximum within 12 months of the official maximum, and otherwise rising or declining; phase-stratified ratios are in the result files.

Of the thirteen, five concern analyses that are reported as exploratory: the two extra uses of the modes (D3); the description of the instability of the separate-block regime (D9), a finding without change of method; the comparisons with Jeon et al. (2026) and Şimşek et al. (2026) of Section S8 (D16), computed from saved test predictions without refitting any model; and the comparison with the re-implemented NOAA/SWPC prediction of Section S10 with its intervals (D12 and D18). The other eight changed how results are computed or presented: the bandwidths

of the Diebold–Mariano test (D8), the corrections to the reference forecasts (D14), the choice of the main decomposition variant (D21), the sensitivity to the number of modes (D22) and to the decomposition method (D23), the plan of the reserve evaluation (D24), fixed before the reserve was read, the boundary-corrected wavelet (D25), and the completed McNish–Lincoln forecast (D26). None of them changed one of our models, its grid, or its selection rule. For the sensitivity analysis on the record from 1849, the decomposition matrix is tested on Cycles 15 to 24 instead of 14 to 24 (deviation D20).

# S13 Reported Practice in the Cited Studies

Table S21 records what 16 recent forecasting studies of the two indices, to which the Introduction of the article refers, state about their target series and about where a decomposition is computed. Of the 16 studies we could read the full text of 12. Three of them take the 13-month smoothed sunspot number as a target, two of these one step ahead of the last smoothed value, and none of the three states how the six-month availability lag is treated. Nine use a decomposition in the forecasting model: four describe it as computed on the complete series before the chronological split, one on each subset separately, two inside the historical window of each sample, and two do not state the order. The table describes; it does not assess any study, and we reproduced none of these pipelines.

# S14 The Reserve

The data from January 2023 onwards were evaluated once, on 8 December 2026, with the plan of deviation D24 published in the code repository before the reserve was read. The test block holds the target months from January 2023 to the end of the data copy retrieved on 7 December 2026 (smoothed SSN to May 2026, raw monthly SSN to November 2026, daily F10.7 to 6 December 2026); the last months are provisional in the SILSO files and enter as they are. Validation is on Cycles 23 and 24 for the sunspot number and on Cycle 24 for F10.7, and every model is refitted on the data before 2023 with no training target that uses raw data from the reserve. Grids, selection rules and seeds are those of the rolling origin. Before the evaluation, a dry run with Cycle 24 in the place of the reserve and the data cut at January 2023 reproduced the published Cycle-24 results: the lead and reference forecasts to rounding error, the decomposition forecasts to a relative difference in squared error below $2 \times 10^{-5}$. Networks, the wavelet and CEEMDAN decompositions, $K = 8$, the surrogates and the decomposition of F10.7 were not evaluated on the reserve. Table S22 gives the results; the article summarises them in Section 3.5.

In the separate-block regime the decomposition of the test block, about 200 months long, did not converge within the iteration limit, which matches the instability described in the article for short blocks. The AR lags chosen on validation and the McNish–Lincoln coefficients are recorded in `results/reserve/meta.json`.

# S15 Methods in Detail

This section gives the settings that the article summarises in its Section 2.

In the effective-lead experiment the number of lags $p$ of the autoregression is chosen on validation from $p \in \{24, 48, 72, 132, 264\}$ months for the SSN and from $p \in \{27, 54, 81, 162\}$ days for F10.7. The ridge regression of the decomposition experiment has penalty $\lambda n$, with $n$ the number of fitting rows and $\lambda \in \{10^{-6}, 10^{-4}, 10^{-2}, 1, 100\}$, and reads 24 or 132 lags for the SSN or 27 or 96 lags for F10.7. Lags and penalty are chosen jointly on validation.

For F10.7, Cycle 21 is not a test block, because only about seven years of training data would precede its validation block. Blocks are separated so that no fitting or validation row has

Table S20: Deviations from the protocol (full text in the project record). “Exploratory” marks analyses that are reported as such; the thirteen entries decided after test results had been seen are D3, D8, D9, D12, D14, D16, D18, D21, D22, D23, D24, D25, and D26.

| Entry | Content |
|---|---|
| D1 | One common first fitting row for all decomposition regimes. |
| D2 | VMD implementation: oldest sample dropped for odd lengths; modes sorted by centre frequency. |
| D3 | Two extra uses of the modes (raw-to-sum control, per-mode sum + residual). Exploratory. |
| D4 | Sensitivity of the AR(1) control to the VMD iteration limit. |
| D5 | Exposure to test-cycle results before the final decomposition run; the reserve was not involved. |
| D6 | Absolute error, test predictions, and convergence additionally recorded. |
| D7 | Networks in the decomposition experiment: SSN and $\alpha = 1000$ only; modes + raw added for DLinear. |
| D8 | Inference: three Diebold–Mariano bandwidths, test on absolute error, official maxima for phases, $\mathrm{mde}_{80}$ per comparison, leave-one-cycle-out range. |
| D9 | Instability of the separate-block decomposition: a finding, no change of method. Exploratory description. |
| D10 | Definitions of the reference forecasts; three-rotation recurrence added; McNish–Lincoln applied to the series being forecast. |
| D11 | McNish–Lincoln and analogs added to the effective-lead curve, with the six-month publication delay. |
| D12 | Re-implementation of the NOAA/SWPC experimental prediction as an external reference. |
| D13 | Effective-lead curve for the 81-day F10.7 mean. |
| D14 | Corrections to the references, after test results: strictly causal coefficients, NOAA per-phase form, reference chosen on validation, SWPC composite form and origin subsets, cycle-resampling intervals. |
| D15 | Source check: fixed-$b$ critical values; the fixed-$b$ decision no longer applies the small-sample factor twice (21 of 8960 flags changed, none changes a conclusion); naming of the NOAA per-phase form. |
| D16 | Comparisons with Jeon et al. (2026) and Şimşek et al. (2026) on saved predictions. Exploratory. |
| D17 | Networks limited to LSTM and DLinear; 2048-day causal window for daily F10.7; pilot bootstrap exploratory. |
| D18 | Cycle-resampling intervals for the SWPC comparison; separate-block checks promoted to a result file. |
| D19 | Networks in the decomposition experiment compared with the same network without decomposition; the comparison with the ridge forecast kept as a check. |
| D20 | Sensitivity analyses run with the same code; decomposition matrix on the record from 1849 tested on Cycles 15–24 (Cycle 14 has no training rows); added pooled checks (interval for AR-B/AR-A, smallest detectable change between models, selection on test for the networks). |
| D21 | Main variant of the decomposition experiment changed from the per-mode sum to modes and raw lags, which reconstruct the input and contain the undecomposed model; both variants were in the matrix and both are reported. Decided after test results. |
| D22 | Sensitivity to the number of modes: ridge matrix for the sunspot number rerun with $K = 8$. Decided after test results. |
| D23 | Sensitivity to the decomposition method: ridge matrix for the sunspot number rerun with a MODWT multiresolution analysis and with CEEMDAN, four additive components each; a fallback SVD driver for exactly collinear features. Decided after test results. |
| D24 | Plan of the single evaluation of the reserve (one test block from January 2023, validation on the two previous cycles, analyses limited to the lead shift, the references and the ridge decomposition matrix), published before the reserve was read; a dry run with Cycle 24 in its place reproduced the published results. Decided after test results. |
| D25 | Causal check with boundary-corrected wavelet coefficients (one-sided filters, Quilty and Adamowski, 2018) for the sunspot number, ridge regression. Decided after test results. |
| D26 | McNish–Lincoln (NOAA form) completed with the observed months of the target window, as in the SWPC composite; the reserve was not re-evaluated. Decided after test results. |

Table S21: What 16 recent data-driven forecasting studies of the two indices report about their target series and about where a signal decomposition is computed. The table is descriptive: each cell records what the publication states, with “not stated” where the text we read is silent and “text not accessed” where we could read only the abstract. It is not an assessment of any study; an entry of “not stated” or “complete series” says nothing about the validity of the results, and we reproduced none of these pipelines. SSN: sunspot number; $SSN_{13}$: 13-month smoothed SSN; DWT: discrete wavelet transform; EMD, EEMD, CEEMDAN: empirical mode decomposition and its ensemble variants; VMD: variational mode decomposition; SG: Savitzky–Golay filter; STL: seasonal-trend decomposition by loess; SOBI: second-order blind identification.

| Study | Target series | Nominal horizon | Availability lag of a smoothed target | Decomposition in the forecasting model | Decomposition computed on (as stated) | Text read |
| --- | --- | --- | --- | --- | --- | --- |
| Benson et al. (2020) | monthly mean SSN | 132 months | n/a | none | n/a | full[a] |
| Cui et al. (2024) | monthly SSN | 1, 2, 3 months | n/a | STL | complete series; decomposition phase precedes the division into training and test sets | full |
| Guo et al. (2026) | daily F10.7 | 1–27 days | n/a | VMD, SOBI | historical slice of each forecast window, recomputed as the window advances | full |
| Hao et al. (2024) | daily F10.7 | text not accessed | n/a | VMD | text not accessed | abstract |
| Kumari et al. (2026) | daily, monthly, yearly SSN and $SSN_{13}$ | not stated | not stated | none[b] | n/a | full |
| Lee (2020) | SSN (cadence: text not accessed) | text not accessed | text not accessed | EMD | text not accessed | abstract |
| Li et al. (2018) | monthly mean SSN[c] | not stated | not stated[c] | VMD | complete series; each mode then divided into training and prediction samples | full |
| Luo et al. (2021) | daily F10.7 (adjusted to 1 AU) | 1–27 days | n/a | EMD | “the F10.7 dataset” (1980–2014); order relative to the split not stated | full |
| Ma et al. (2026) | daily F10.7 | 1–45 days | n/a | DWT | training, validation, and test sets separately | full |
| Wang et al. (2026) | daily F10.7 | 1–27 days | n/a | SG filter (27 days) | historical window of each sample | full |
| Wu and Fu (2026) | $SSN_{13}$ | 1 month; recursive to 132 months | not stated | DWT | complete series before the chronological split; the authors note possible look-ahead effects | full |
| Yan et al. (2025) | daily F10.7 | 1–3 and 1–27 days | n/a | SG filter (27 days) | not stated | full |
| Yang et al. (2023) | SSN (cadence: text not accessed) | text not accessed | text not accessed | EMD | text not accessed | abstract |
| Yang et al. (2024) | monthly mean SSN | 1 month; also 7 and 11 months | n/a | CEEMDAN | complete series; the components are then split chronologically | full |
| Ye et al. (2026) | yearly, monthly, daily SSN and $SSN_{13}$ | text not accessed | text not accessed | EMD, EEMD, VMD | text not accessed | abstract |
| Zhao et al. (2025) | $SSN_{13}$ | 1 month, iterated | not stated | none | n/a | full |

[a] Read in the arXiv version (arXiv:2005.12406). [b] A seasonal decomposition is used in the exploratory data analysis only. [c] The text describes the series as the monthly mean; the data availability statement of the same article describes it as the smoothed monthly mean. n/a: the target is not a smoothed series, or the forecasting model uses no decomposition. “Availability lag”: whether the text states how the forecast origin relates to the last month for which the centred 13-month mean can be computed. No study in the list takes the centred 81-day mean of F10.7 as a target.

Table S22: Single evaluation of the reserve (January 2023 to the end of the data copy; deviation D24). (a) Smoothed SSN, RMSE by effective lead $L$ (months), 41 target months; in brackets, the ratio to McNish–Lincoln in the NOAA form with a 95% circular block bootstrap interval (12-month blocks). (b) 81-day F10.7, RMSE (sfu) by effective lead (days), 1396 target days; input set A works at nominal horizon $L + 40$. (c) Raw monthly SSN, ridge, VMD $K = 4$, $\alpha = 1000$: RMSE ratio to no decomposition, modes and raw series as inputs, with interval; per-mode sum without interval; 47 target months. One block of a fraction of a cycle: descriptive only.

| (a) Smoothed SSN | $L = 1$ | $L = 6$ | $L = 12$ | $L = 24$ |
|---|---|---|---|---|
| Persistence | 22.17 (1.63 [1.17, 2.62]) | 35.43 (2.11 [1.37, 3.34]) | 50.10 (2.83 [1.82, 3.81]) | 78.88 (4.08 [2.94, 6.57]) |
| Climatology | 20.95 (1.54 [0.72, 3.08]) | 20.95 (1.25 [0.59, 2.34]) | 20.95 (1.18 [0.63, 1.77]) | 20.95 (1.08 [0.51, 2.22]) |
| McNish–Lincoln, NOAA form | 13.57 | 16.76 | 17.72 | 19.33 |
| McNish–Lincoln, one coefficient | 14.79 (1.09 [0.83, 1.19]) | 19.08 (1.14 [0.86, 1.27]) | 19.17 (1.08 [0.83, 1.25]) | 17.35 (0.90 [0.62, 1.58]) |
| Analogs | 19.24 (1.42 [0.86, 2.68]) | 22.32 (1.33 [0.83, 2.12]) | 23.98 (1.35 [1.09, 1.70]) | 27.43 (1.42 [0.85, 2.89]) |
| AR, smoothed inputs (A) | 12.55 (0.92 [0.74, 1.18]) | 19.61 (1.17 [0.90, 1.32]) | 20.96 (1.18 [0.86, 1.57]) | 26.51 (1.37 [1.23, 1.76]) |
| AR, raw inputs (B) | 11.95 (0.88 [0.67, 1.19]) | 19.30 (1.15 [0.87, 1.30]) | 22.01 (1.24 [0.89, 1.69]) | 23.24 (1.20 [1.00, 1.81]) |
| (b) 81-day F10.7 | $L = 0$ | $L = 7$ | $L = 27$ | $L = 40$ |
| Persistence | 11.82 | 13.50 | 17.71 | 20.05 |
| McNish–Lincoln | 13.24 | 15.02 | 19.22 | 21.39 |
| AR, smoothed inputs (A) | 8.65 | 10.26 | 14.99 | 18.16 |
| AR, raw inputs (B) | 7.92 | 9.43 | 14.18 | 17.63 |
| (c) Decomposition | $h = 1$ | $h = 6$ | $h = 12$ | $h = 24$ |
| No decomposition, RMSE | 23.88 | 29.97 | 31.59 | 36.15 |
| Modes + raw, global | 0.113 [0.092, 0.139] | 0.198 [0.161, 0.271] | 0.558 [0.496, 0.669] | 0.745 [0.599, 0.976] |
| Modes + raw, separate blocks | 9.003 [6.197, 11.150] | 12.298 [9.073, 16.489] | 3.784 [2.628, 5.110] | 26.260 [19.918, 32.391] |
| Modes + raw, causal, fixed | 1.002 [0.979, 1.049] | 0.991 [0.875, 1.225] | 0.980 [0.958, 1.006] | 1.028 [0.884, 1.142] |
| Modes + raw, causal, expanding | 0.994 [0.984, 1.012] | 0.996 [0.918, 1.147] | 0.964 [0.901, 1.074] | 1.006 [0.996, 1.019] |
| Per-mode sum, global | 0.524 | 0.459 | 0.826 | 0.834 |
| Per-mode sum, separate blocks | 1.034 | 5.708 | 2.510 | 1.702 |
| Per-mode sum, causal, fixed | 1.123 | 1.147 | 1.235 | 1.107 |
| Per-mode sum, causal, expanding | 1.057 | 1.096 | 1.181 | 1.103 |

a raw-data footprint inside the next block. For the smoothed SSN a target month $\tau$ at lead $L$ belongs to a block only if $\max(\tau+6,\ \tau-L)$ lies before the block's end, and for the 81-day mean the condition is on $\max(\tau+40,\ \tau-L)$.

## S15.1 Networks

Two *networks* are used for the SSN: an LSTM (Hochreiter and Schmidhuber, 1997) with one recurrent layer of width 32 or 64 and a linear output, and DLinear (Zeng et al., 2023), a moving-average trend (kernel 25) and the remainder, each mapped by one linear layer to a single output. The grid is the width (LSTM), a learning rate of $10^{-3}$ or $3 \times 10^{-3}$, and 24 or 132 input months. Training uses Adam (Kingma and Ba, 2015), mean-squared-error loss, batches of 64, at most 300 epochs, and early stopping with a patience of 25 epochs. Inputs and targets are scaled with the mean and standard deviation of the fitting rows. Each configuration is trained on the training block with 3 seeds and early stopping on validation, and the configuration with the lowest mean validation RMSE is chosen. It is then refit on training plus validation for the median number of epochs found, with 10 seeds, and the forecast is the mean of the 10 predictions. The protocol also lists a convolutional network and N-BEATS, which were not run, for cost.

The LSTM and DLinear repeat the experiment for the SSN with $\alpha = 1000$ only, with the grid and selection given above. For the networks the per-mode sum use has one network per mode, the modes only use takes the four modes as input channels of one network, and the modes + raw use, run for DLinear only, takes the modes and the raw series as five channels. Our DLinear maps all channels jointly, unlike the channel-independent original (Zeng et al., 2023). Each variant is compared with the same network without decomposition on the same test months. The run has 1144 cells (cycle, horizon, regime, use, network), all completed, for about 564 CPU hours.

## S15.2 Reference Forecasts

As in the article, *climatology* is the mean of the series at the same phase of earlier cycles, with phase counted from the last minimum recognised at $t$, using only values observed by $t$. In the single-coefficient form of McNish–Lincoln the forecast is the climatology at $\tau$ plus $C(h)$ times the departure of $x_{t-\delta}$ from the climatological profile, where $C(h)$ is the slope, through the origin, of the regression of the departure to be forecast on the current departure. In the NOAA form, with fewer than four earlier cycles at a phase pair the departure is carried unchanged. *Analogs* (SSN only) are the mean $h$-step future of the $k$ past windows closest, in Euclidean distance, to the last $W$ values, among windows whose future was already observed at the origin, with $W \in \{12, 24, 48\}$ months and $k \in \{3, 5, 10\}$ chosen on validation. For daily F10.7 the references include the *27-day recurrence*, the value one solar rotation before the target, and the mean of the values one, two, and three rotations before (the latter added beyond the protocol).

## S15.3 Decomposition

The implementation reproduces the arithmetic of `vmdpy` with two declared differences: for an odd-length input the oldest sample is dropped instead of the newest, which in a causal window is the forecast origin itself; and modes are sorted by centre frequency, so that mode $k$ refers to the same band in every window. With $\tau_{\mathrm{VMD}} = 0$ the modes do not sum exactly to the series; we call the difference the reconstruction residual. The tolerance is $10^{-7}$ and the limit 500 iterations, the default of `vmdpy` (Carvalho et al., 2020). Convergence is recorded for every decomposition. With four modes the solar cycle has no mode of its own: in a decomposition of the whole record the first mode holds all the power of the 8–15-year band together with the slower variation, and the other three have centre periods of about 13, 5, and 3 months. With eight modes the cycle gets its own mode (about 120 months); this run is reported as a sensitivity analysis (Section 4.4).

To see whether the conclusions depend on the method, we replace VMD by two other decompositions for the sunspot number with ridge regression, in every regime and use. Both give four components that sum exactly to the series: a maximal-overlap discrete wavelet transform (MODWT) multiresolution analysis with the LA(8) filter and three levels (Percival and Walden, 2000), with a circular boundary, and CEEMDAN (Torres et al., 2011), with 50 noise realisations of amplitude 0.005, a fixed seed, and the three fastest intrinsic mode functions plus the remainder. With a circular boundary the last values of a causal window depend in part on its first samples, which Quilty and Adamowski (2018) advise against for forecasting. The causal check with the wavelet therefore also uses their boundary-corrected form: the wavelet coefficients $W_1$ to $W_3$ and the scaling coefficients $V_3$ of the same transform, each a one-sided filter of present and past samples. The first 49 values of each segment would need earlier samples and are discarded. These coefficients do not sum to the series, so only the modes + raw and modes only uses apply. With one-sided filters the fixed and the expanding window give the same features, and Section S17 gives the results.

## S15.4 Synthetic Controls and Diagnostics

Three kinds of synthetic series pass through the same pipeline as the SSN, with the same length, the same cycle boundaries for the rolling origin, and $\alpha = 1000$: white noise with the mean and variance of the SSN; an AR(1) process with the mean, variance, and lag-one autocorrelation of the SSN ($\phi = 0.9182$); and twenty phase-randomised surrogates (Schreiber and Schmitz, 2000; Theiler et al., 1992), which have the amplitude spectrum of the SSN and random Fourier phases. They are plain Fourier surrogates: Gaussian, with negative values and without the asymmetry of the solar cycle. For white noise and the AR(1) process the best possible causal forecast error is known in advance. For the surrogates no nonlinear structure exists, so a linear model on raw lags is the appropriate causal model and a decomposition can add no information. An error clearly below these levels points to information from future samples. These are controls at the level of the forecast; Şimşek et al. (2026) used synthetic series for a boundary metric of the decomposition, without forecasts.

The future-replacement test of the article extends the boundary test of Şimşek et al. (2026), which compares decompositions computed with and without later data at the train–test boundary, to the complete feature pipeline at any origin, without changing the length of the series. It therefore also covers centred smoothing, normalisation, and gap filling. To describe the mechanism we decompose a white-noise series of 3288 samples and regress each global mode on the input at offsets $-60$ to $+60$ samples. The coefficient of determination shows how well a linear, time-invariant, two-sided filter describes the mode, and the share of the squared filter weights at positive offsets is the share of the mode's weight on future samples. This describes the local part of the dependence on the future. The bands of the filters are themselves fitted to the span that is decomposed, so a change of that span also moves them (Section 3.2.1).

## S15.5 Smallest Detectable Change and Diebold–Mariano Test

For each comparison we take the bootstrap standard error $s$ of the logarithm of the ratio, the largest over the block lengths, and define the smallest detectable change

$$\mathrm{mde}_{80} = \exp(2.80\, s) - 1, \tag{S2}$$

the relative change of the RMSE ratio that a two-sided 5% test would detect with 80% power, treating $s$ as known. It is a restatement of the interval, about 1.43 times its half-width on the logarithmic scale, and we give it only as a summary of width. With fewer than about ten blocks the bootstrap standard error is itself uncertain and tends to be too small, so the values for F10.7 are lower bounds. As supporting evidence we also apply the test of Diebold and Mariano (1995)

to the differential of squared errors, with a Bartlett kernel and fixed-$b$ critical values (Kiefer and Vogelsang, 2005). Its results are in Section S2.

# S16 Further Results of the Decomposition Experiment

This section holds three figures of the decomposition experiment that the article summarises in its Section 3.2, with the details behind them.

Figure S4 shows the complete matrix of pooled ratios (Table S1 gives the numbers). The sign of the effect depends on the regime, and not on the use of the modes or on $\alpha$; the profile with horizon depends on both.

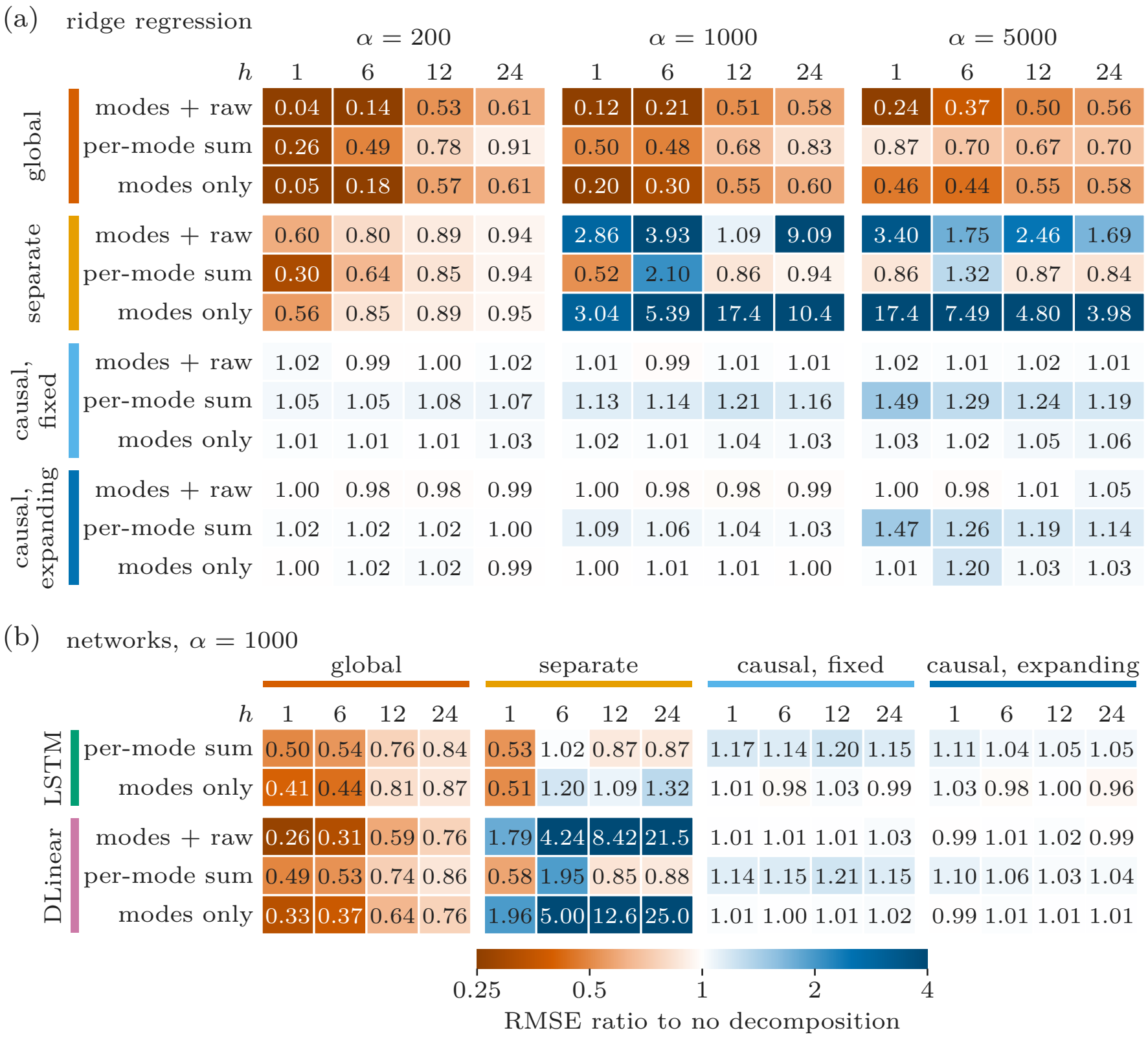


Figure S4: The pattern does not depend on the choices of the experiment: every cell of the global regime is below 1, and the causal regimes stay close to 1 or above it. (a) Ridge regression: RMSE ratio to no decomposition, pooled over the 13 test Cycles, by regime and use of the modes (rows; the main use, modes + raw, first) and by $\alpha$ and horizon $h$ in months (columns). (b) LSTM and DLinear at $\alpha = 1000$, by use of the modes (rows) and by regime and horizon (columns). Colour follows the logarithm of the ratio and saturates at 1/4 and 4.

In the separate-block regime one cycle can dominate the pooled error (Figure S5). With the modes + raw use the pooled one-month ratio is 2.9, while the variant is better than no decomposition in 10 of 13 cycles and the median per-cycle ratio is 0.78; Cycle 12 carries 91% of the squared error. The other horizons and the uses that read the modes behave alike; at $\alpha = 200$ the effect is absent and no cycle dominates. In the fitting block of Cycle 12 the first mode holds the trend together with the 11-year cycle, as in the whole record; in the short test block the cycle moves to the second mode, so a model fitted on one partition is applied to features from another (Figure S5b). The same change occurs in the validation blocks of Cycles 13 and 14, so for those cycles the hyperparameters were chosen on features from a changed partition. Neither an independent re-implementation nor running the decomposition to convergence changes the

forecasts. Keeping the fitted model and extending the test block backwards restores the usual partition and brings the one-month error of Cycle 12 back to the level of the other cycles (Figure S5c; Section S2). For the networks Cycle 12 is again the worst cycle; it carries most of the squared error for DLinear and a smaller share for the LSTM (Section S3).

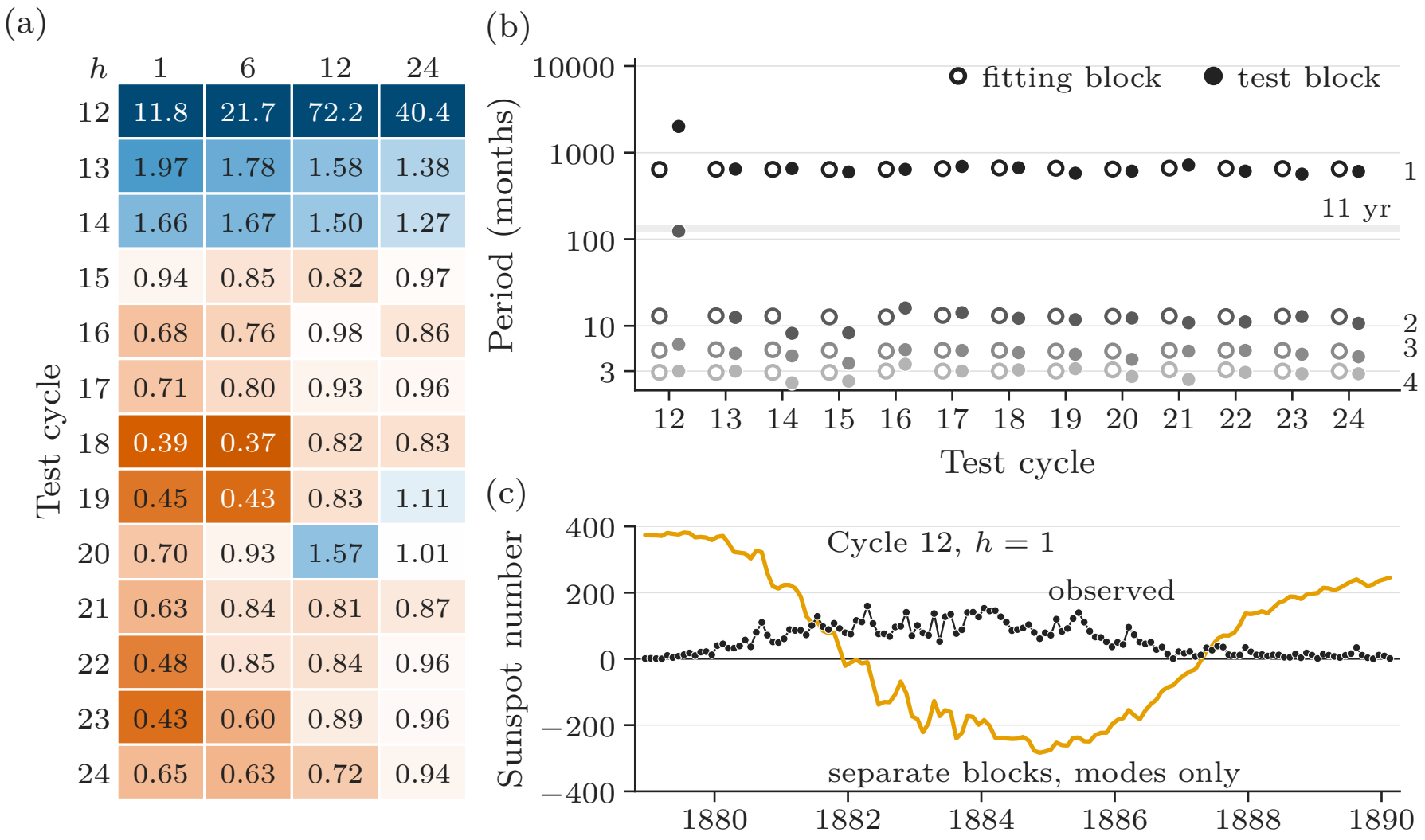


Figure S5: Decomposing the test block on its own is unstable: when its modes settle on other periods than in the fitting block, the forecast diverges. (a) Per-cycle RMSE ratio to no decomposition in the separate-block regime with the modes alone as inputs, by test cycle and horizon $h$ in months; colour as in Figure S4. (b) Centre periods of the four modes in the fitting block (open) and in the test block (filled) of each test cycle, modes 1–4 from dark to light; the band marks 11 years. (c) Cycle 12, $h = 1$: observed monthly sunspot number (black) and the forecast (orange), whose RMSE is 247.1 against 20.8 without decomposition at the same ridge penalty.

Figure S6 compares the decomposition methods (Section S11 gives the tables). The separate-block regime is unstable only with VMD; with the wavelet and with CEEMDAN it follows the global regime, because the evaluation block is decomposed with its own later samples. Two DLinear intervals in the causal regimes exclude 1, in opposite directions, and we read them as those of the ridge model.

# S17 Checks Added Before Submission

This section gives two analyses decided after all test results and the reserve evaluation had been seen: a McNish–Lincoln forecast completed with the observed months of the target window (deviation D26), and a causal check with boundary-corrected wavelet coefficients (deviation D25). Both enter the article as they came out. The section also gives numbers from the method sensitivity runs of deviation D23 that the article quotes and the other sections do not tabulate, and the intervals of the comparisons without leakage that the article summarises.

## S17.1 McNish–Lincoln Completed with the Observed Months

At effective leads up to six months the 13-month window of the target already holds months observed at the information date. The raw-input models read them, and the plain NOAA form of McNish–Lincoln used in the article does not. The completed form follows the rule of Miesch (2024) for the transition period, as the SWPC composite of Section S10 does. It applies Equation (1) of the article to the monthly values observed up to the origin, followed by the McNish–Lincoln forecasts (NOAA form) of the later months made at the same information

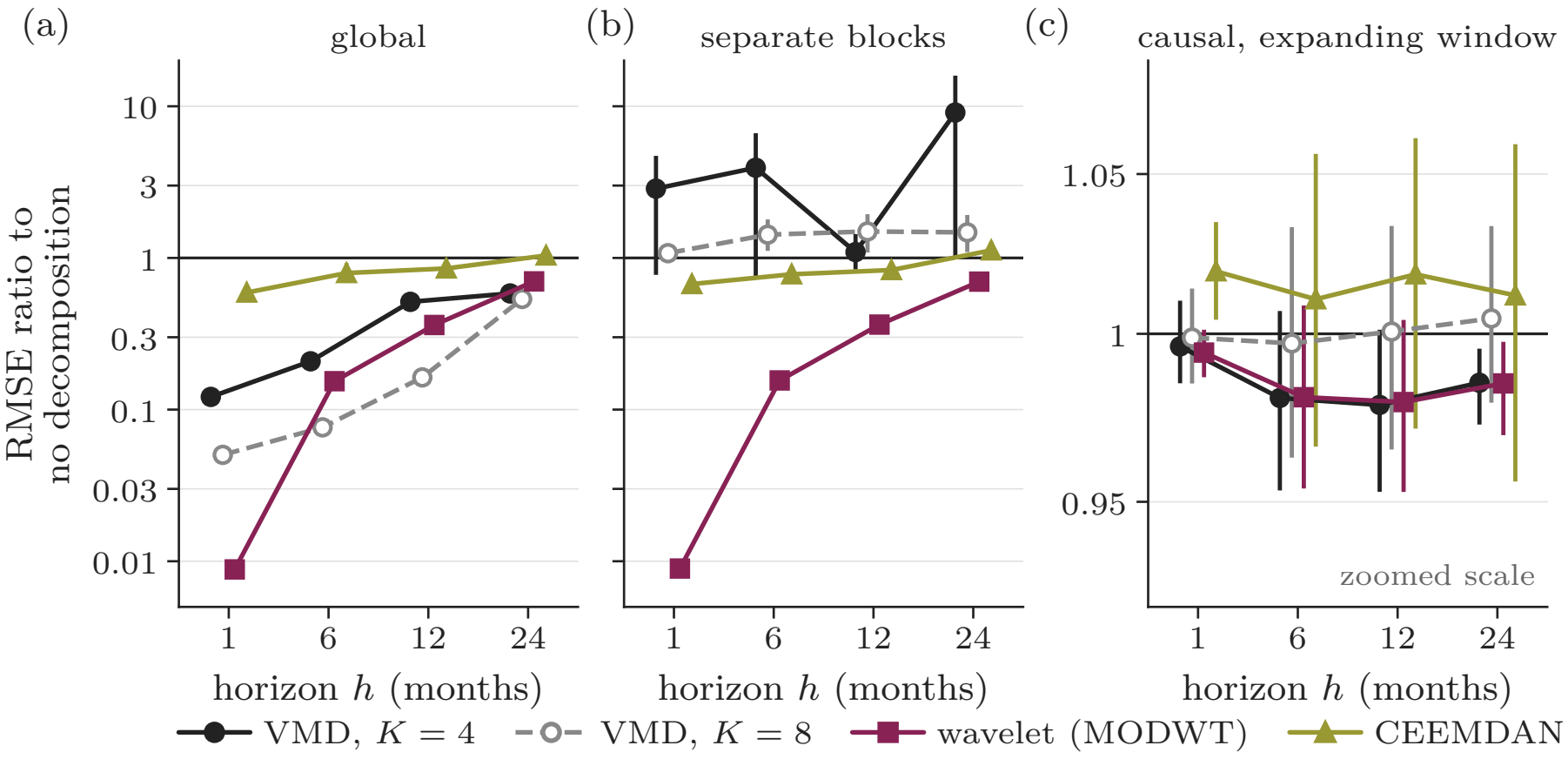


Figure S6: Only the direction of the effect is common to the decomposition methods. RMSE ratio to no decomposition for the monthly sunspot number, ridge regression with modes and raw series as inputs, by regime and horizon $h$ in months, for VMD with four and eight modes ($\alpha = 1000$), a wavelet multiresolution analysis (MODWT) and CEEMDAN; bars: 95% block-bootstrap intervals. A global decomposition lowers the apparent error up to 12 months with every method, by amounts that differ by a factor of about 67 at one month; the causal ratios stay within about 2% of 1; separate blocks are unstable only with VMD. Panel (c) shows the expanding window on its own, zoomed scale; the fixed window behaves alike (Section S11).

date. Beyond six months no month of the window is observed and the two forms are identical. Cycles, target months, and inference are those of Table S15.

Completed, McNish–Lincoln has a pooled RMSE of 10.40 at one month instead of 12.80 (Table S23). No data-driven forecast is better than the completed form at any lead. At one month every model has the higher pooled error, and from six months on every interval includes 1 or lies above it. The one-month advantage of the models over the plain form, a ratio of about 0.87, therefore comes from the observed months of the target window. The autoregression on smoothed inputs reads no raw month and still beats the plain form at one month (Table S15), because several smoothed lags together carry information on the latest raw months. The completed form beats it as well. The reserve was not evaluated with the completed form, because the reserve is evaluated only once (deviation D24).

## S17.2 Causal Wavelet Decompositions

The wavelet multiresolution analysis of Section S11 has a circular boundary. The boundary-corrected coefficients described in Section S15 use only present and past samples. Replacing the future by noise changes none of them. With the modes + raw use the ratio to no decomposition is 0.998 at one month and 1.010 to 1.019 at 6 to 24 months. With the modes only use it is 1.014 to 1.070 (Table S24). The boundary-corrected wavelet gives no gain, as causal VMD does.

With the circular multiresolution analysis, whose components sum exactly to the series, the per-mode sum use is still worse than no decomposition in the causal regimes, by 3% at one month with the expanding window (Table S24, bottom). The residual of VMD therefore explains only part of the loss of that use.

## S17.3 Further Numbers Quoted in the Article

The two-sided filter fit of Section S15, applied to the global components of a white-noise series, describes the four wavelet components exactly ($R^2 = 1.0000$) and the four VMD modes almost exactly ($R^2$ at least 0.9997 at $\alpha = 1000$). It explains the four CEEMDAN components only in

Table S23: 13-month smoothed SSN, test Cycles 12–24: McNish–Lincoln (NOAA form) completed with the observed months of the target window (deviation D26). Top: pooled test RMSE of the plain and the completed form, identical for $L > 6$. Bottom: pooled RMSE ratio of each forecast to the completed form, with the 95% interval from 4000 resamples of the 13 test cycles (first line), and number of cycles in which the forecast is better, median per-cycle ratio, and paired Wilcoxon $p$ (second line). Ratios below 1 favour the forecast. The RMSE of the models is in Table S14.

| Forecast | $L = 1$ | $L = 6$ | $L = 12$ | $L = 24$ |
| --- | --- | --- | --- | --- |
| *Pooled RMSE* | | | | |
| McNish–Lincoln, plain | 12.80 | 19.33 | 25.57 | 36.82 |
| McNish–Lincoln, completed | 10.40 | 18.87 | 25.57 | 36.82 |
| *Ratio to the completed form* | | | | |
| McNish–Lincoln, plain | 1.23 [1.20, 1.27] | 1.02 [1.01, 1.04] | identical | identical |
| | 0/13; 1.22; $p = 0.0002$ | 4/13; 1.02; $p = 0.0105$ | | |
| AR-A | 1.10 [1.03, 1.16] | 1.10 [1.01, 1.20] | 1.09 [0.98, 1.24] | 0.99 [0.89, 1.10] |
| | 2/13; 1.13; $p = 0.0215$ | 3/13; 1.13; $p = 0.0574$ | 3/13; 1.06; $p = 0.1272$ | 5/13; 1.04; $p = 0.4973$ |
| AR-B | 1.08 [1.01, 1.15] | 1.09 [1.00, 1.20] | 1.07 [0.97, 1.22] | 0.99 [0.90, 1.11] |
| | 4/13; 1.07; $p = 0.0681$ | 4/13; 1.16; $p = 0.0479$ | 3/13; 1.03; $p = 0.1677$ | 6/13; 1.06; $p = 0.6355$ |
| LSTM-A | 1.23 [1.13, 1.34] | 1.15 [1.05, 1.24] | 1.13 [0.98, 1.30] | 1.07 [0.92, 1.25] |
| | 1/13; 1.16; $p = 0.0007$ | 2/13; 1.17; $p = 0.0327$ | 3/13; 1.14; $p = 0.1465$ | 6/13; 1.00; $p = 0.8926$ |
| LSTM-B | 1.07 [0.96, 1.17] | 1.01 [0.91, 1.10] | 1.02 [0.91, 1.14] | 1.06 [0.86, 1.29] |
| | 5/13; 1.04; $p = 0.4973$ | 5/13; 1.03; $p = 0.8926$ | 6/13; 1.03; $p = 0.6355$ | 6/13; 1.03; $p = 0.7869$ |
| DLinear-A | 1.19 [1.12, 1.24] | 1.21 [1.10, 1.32] | 1.15 [1.02, 1.32] | 1.02 [0.93, 1.12] |
| | 1/13; 1.19; $p = 0.0017$ | 1/13; 1.19; $p = 0.0061$ | 2/13; 1.19; $p = 0.0215$ | 5/13; 1.06; $p = 0.2734$ |
| DLinear-B | 1.06 [1.00, 1.12] | 1.07 [0.98, 1.17] | 1.09 [0.97, 1.25] | 0.99 [0.91, 1.10] |
| | 3/13; 1.06; $p = 0.0681$ | 4/13; 1.10; $p = 0.0942$ | 4/13; 1.04; $p = 0.1272$ | 5/13; 1.03; $p = 0.6848$ |

Table S24: Monthly SSN, test Cycles 12–24, ridge regression, causal wavelet decompositions: pooled RMSE ratio to no decomposition with the 95% circular block-bootstrap interval (132-month blocks), and number of test cycles (of 13) in which the variant has the lower RMSE. Top: boundary-corrected coefficients (deviation D25), for which the fixed and the expanding window give the same features; the expanding window is shown. Bottom: multiresolution analysis with a circular boundary (deviation D23), per-mode sum use. Below 1 means lower error than without decomposition.

| Wavelet | Use or window | $h = 1$ | $h = 6$ | $h = 12$ | $h = 24$ |
| --- | --- | --- | --- | --- | --- |
| Boundary-corrected | modes + raw | 0.998 [0.990, 1.006] 7 | 1.017 [1.003, 1.031] 0 | 1.019 [1.007, 1.034] 2 | 1.010 [1.002, 1.022] 2 |
| | modes only | 1.041 [1.023, 1.058] 1 | 1.019 [0.991, 1.042] 3 | 1.070 [1.028, 1.132] 0 | 1.014 [0.999, 1.036] 3 |
| Circular, per-mode sum | Expanding | 1.027 [1.011, 1.042] 4 | 1.049 [1.007, 1.083] 2 | 1.084 [1.029, 1.125] 2 | 1.104 [1.024, 1.160] 3 |
| | Fixed | 1.058 [1.036, 1.082] 1 | 1.027 [0.997, 1.060] 3 | 1.034 [1.001, 1.071] 5 | 1.009 [0.974, 1.058] 7 |

part, with $R^2$ from 0.57 to 0.85. Their share of squared weight on later samples, 0.18 to 0.44, is comparable to that of the other two methods.

At one month the global ratio with modes and raw lags, before rounding, is 0.00883 for the wavelet and 0.591 for CEEMDAN, a factor of about 67 between the two methods.

### S17.4 Intervals of the Comparisons Without Leakage

Table S25 gives the comparisons without leakage that Sections 3.1 and 3.4 of the article summarise, with the smallest detectable change of Section S15.

Table S25: Comparisons without leakage: pooled RMSE ratio with 95% interval at 1, 6, 12, and 24 months. First six rows: 13-month smoothed SSN at effective lead $L$, intervals from resampling the test cycles. Last two rows: raw monthly SSN at horizon $h$, causal decomposition with the expanding or the fixed window against no decomposition, ridge regression with the modes + raw use at $\alpha = 1000$, block bootstrap with 132-month blocks. The last column is the range of $\mathrm{mde}_{80}$ over the four columns (Section S15), about 1.43 times the half-width of the interval on the logarithmic scale. ML is McNish–Lincoln in the plain NOAA form, which does not use the observed months of the target window; Table S23 gives the ratios to the form completed with them. The first three rows are given to two decimals, as in their source file.

| Comparison | 1 | 6 | 12 | 24 | $\mathrm{mde}_{80}$ (%) |
| --- | --- | --- | --- | --- | --- |
| AR-B / ML | 0.87 [0.81, 0.95] | 1.07 [0.97, 1.17] | 1.07 [0.96, 1.23] | 0.99 [0.90, 1.11] | 12.4–18.2 |
| LSTM-B / ML | 0.87 [0.78, 0.95] | 0.99 [0.89, 1.07] | 1.02 [0.91, 1.14] | 1.06 [0.87, 1.28] | 13.8–32.5 |
| DLinear-B / ML | 0.86 [0.80, 0.93] | 1.05 [0.95, 1.15] | 1.09 [0.97, 1.25] | 0.99 [0.91, 1.09] | 11.2–20.3 |
| AR-B / AR-A | 0.982 [0.964, 1.002] | 0.995 [0.984, 1.007] | 0.987 [0.956, 1.010] | 1.002 [0.991, 1.017] | 1.6–4.1 |
| LSTM-B / AR-B | 0.998 [0.879, 1.110] | 0.925 [0.819, 1.037] | 0.949 [0.832, 1.056] | 1.074 [0.907, 1.243] | 18.3–25.5 |
| DLinear-B / AR-B | 0.985 [0.966, 1.001] | 0.982 [0.959, 1.003] | 1.015 [0.973, 1.056] | 1.001 [0.975, 1.034] | 2.6–5.9 |
| Expanding / none | 0.996 [0.985, 1.010] | 0.981 [0.953, 1.007] | 0.979 [0.953, 1.001] | 0.985 [0.973, 0.995] | 1.7–3.9 |
| Fixed / none | 1.012 [1.002, 1.021] | 0.986 [0.957, 1.013] | 1.013 [0.969, 1.053] | 1.007 [0.977, 1.038] | 1.7–6.1 |

### S17.5 Ratios of the Two Variants

Table S26 gives the numbers drawn as pooled ratios in Figure 5b of the article, for the planned and the main variant at the four regimes and horizons, with the number of test cycles won and the ratios of the 20 surrogates.

## References


B. Benson, W. Pan, A. Prasad, G. Gary, and Q. Hu. Forecasting solar cycle 25 using deep neural networks. *Solar Physics*, 295(5):65, 2020. doi: 10.1007/s11207-020-01634-y.

Vinícius R. Carvalho, Márcio F. D. Moraes, Antônio P. Braga, and Eduardo M. A. M. Mendes. Evaluating five different adaptive decomposition methods for EEG signal seizure detection and classification. *Biomedical Signal Processing and Control*, 62:102073, 2020. doi: 10.1016/j.bspc.2020.102073.

Laura Coroneo and Fabrizio Iacone. Comparing predictive accuracy in small samples using fixed-smoothing asymptotics. *Journal of Applied Econometrics*, 35(4):391–409, 2020. doi: 10.1002/jae.2756.

Zhesen Cui, Zhe Ding, Jing Xu, Shaotong Zhang, Jinran Wu, and Wei Lian. Probabilistic sunspot predictions with a gated recurrent units-based combined model guided by pinball loss. *Scientific Reports*, 14(1):13601, 2024. doi: 10.1038/s41598-024-63878-z.

Table S26: Monthly SSN, test Cycles 12–24, $\alpha = 1000$: RMSE ratio to the same model without decomposition, by regime and horizon $h$ in months, for ridge regression in the planned variant (one model per mode, forecasts summed) and in the main variant (modes and raw lags), chosen after the results were seen (deviation D21). Pooled ratio with 95% circular block-bootstrap interval (132-month blocks), and number of test cycles in which the variant has the lower RMSE. Surrogates: ratio for the 20 phase-randomised surrogates, median [minimum, maximum]. Below 1 means lower apparent error than without decomposition.

| | | Planned variant (protocol) | | Main variant | | |
|---|---|---|---|---|---|---|
| Regime | $h$ | Ratio [95% interval] | Cycles | Ratio [95% interval] | Cycles | Surrogates |
| Global | 1 | 0.496 [0.479, 0.514] | 13/13 | 0.121 [0.119, 0.124] | 13/13 | 0.12 [0.12, 0.12] |
| | 6 | 0.481 [0.451, 0.522] | 13/13 | 0.208 [0.193, 0.226] | 13/13 | 0.20 [0.18, 0.22] |
| | 12 | 0.676 [0.629, 0.735] | 13/13 | 0.513 [0.471, 0.565] | 13/13 | 0.47 [0.42, 0.50] |
| | 24 | 0.825 [0.764, 0.895] | 13/13 | 0.583 [0.520, 0.661] | 13/13 | 0.50 [0.46, 0.58] |
| Separate blocks | 1 | 0.520 [0.479, 0.585] | 13/13 | 2.863 [0.773, 4.711] | 10/13 | 1.14 [0.54, 7.25] |
| | 6 | 2.105 [0.768, 3.464] | 9/13 | 3.932 [0.744, 6.641] | 10/13 | 2.29 [0.57, 8.83] |
| | 12 | 0.856 [0.729, 1.024] | 11/13 | 1.093 [0.839, 1.435] | 10/13 | 1.28 [0.75, 24.08] |
| | 24 | 0.936 [0.852, 1.047] | 8/13 | 9.094 [1.022, 15.917] | 9/13 | 2.57 [0.83, 111.01] |
| Causal, fixed | 1 | 1.135 [1.084, 1.186] | 1/13 | 1.012 [1.002, 1.021] | 4/13 | 1.01 [1.00, 1.03] |
| | 6 | 1.144 [1.061, 1.232] | 1/13 | 0.986 [0.957, 1.013] | 8/13 | 1.02 [0.99, 1.05] |
| | 12 | 1.213 [1.114, 1.296] | 1/13 | 1.013 [0.969, 1.053] | 6/13 | 1.03 [0.97, 1.12] |
| | 24 | 1.160 [1.075, 1.225] | 1/13 | 1.007 [0.977, 1.038] | 7/13 | 1.04 [1.01, 1.18] |
| Causal, expanding | 1 | 1.094 [1.067, 1.123] | 0/13 | 0.996 [0.985, 1.010] | 8/13 | 1.00 [0.99, 1.02] |
| | 6 | 1.060 [1.014, 1.098] | 3/13 | 0.981 [0.953, 1.007] | 9/13 | 1.00 [0.98, 1.04] |
| | 12 | 1.042 [0.991, 1.084] | 5/13 | 0.979 [0.953, 1.001] | 7/13 | 1.01 [0.99, 1.04] |
| | 24 | 1.026 [0.970, 1.067] | 5/13 | 0.985 [0.973, 0.995] | 8/13 | 1.02 [0.97, 1.08] |

Francis X. Diebold and Roberto S. Mariano. Comparing predictive accuracy. *Journal of Business & Economic Statistics*, 13(3):253–263, 1995. doi: 10.1080/07350015.1995.10524599.

Raffaella Giacomini and Halbert White. Tests of conditional predictive ability. *Econometrica*, 74(6):1545–1578, 2006. doi: 10.1111/j.1468-0262.2006.00718.x.

Yang Guo, Boyang Wang, Xueshu Shi, Jian Sun, and Jiaxing He. Medium-term forecasting of solar F10.7 using VMD-SOBI-DLinear hybrid model. *Solar Physics*, 301(4):64, 2026. doi: 10.1007/s11207-026-02656-8.

Yuhang Hao, Jianyong Lu, Guangshuai Peng, Ming Wang, Jingyuan Li, and Guanchun Wei. F10.7 daily forecast using LSTM combined with VMD method. *Space Weather*, 22(1):e2023SW003552, 2024. doi: 10.1029/2023SW003552.

David Harvey, Stephen Leybourne, and Paul Newbold. Testing the equality of prediction mean squared errors. *International Journal of Forecasting*, 13(2):281–291, 1997. doi: 10.1016/S0169-2070(96)00719-4.

David H. Hathaway, Robert M. Wilson, and Edwin J. Reichmann. The shape of the sunspot cycle. *Solar Physics*, 151(1):177–190, 1994. doi: 10.1007/BF00654090.

Sepp Hochreiter and Jürgen Schmidhuber. Long short-term memory. *Neural Computation*, 9(8):1735–1780, 1997. doi: 10.1162/neco.1997.9.8.1735.

ByungKi Jeon, JaeHyeok Heo, HongJin Joo, Deukwon Kim, and JongKyu Kim. Data leakage from full-series signal decomposition inflates the reported accuracy of short-term energy forecasting hybrids: A leakage-controlled re-evaluation. *International Journal of Energy Research*, 2026(1):4433079, 2026. doi: 10.1155/er/4433079.

Nicholas M. Kiefer and Timothy J. Vogelsang. A new asymptotic theory for heteroskedasticity-autocorrelation robust tests. *Econometric Theory*, 21(6):1130–1164, 2005. doi: 10.1017/S0266466605050565.

Diederik P. Kingma and Jimmy Ba. Adam: A method for stochastic optimization, 2015. 3rd International Conference on Learning Representations (ICLR 2015).

Muskan Kumari, Vipin Kumar, and Ritika Singh. Effective hybrid ensemble deep-learning models for century-long forecasting of sunspot solar cycle from 2020-2110. *Solar Physics*, 301(1):11, 2026. doi: 10.1007/s11207-025-02605-x.

Taesam Lee. EMD and LSTM hybrid deep learning model for predicting sunspot number time series with a cyclic pattern. *Solar Physics*, 295(6):82, 2020. doi: 10.1007/s11207-020-01653-9.

Guohui Li, Xiao Ma, and Hong Yang. A hybrid model for forecasting sunspots time series based on variational mode decomposition and backpropagation neural network improved by firefly algorithm. *Computational Intelligence and Neuroscience*, 2018:3713410, 2018. doi: 10.1155/2018/3713410.

Junqi Luo, Liucun Zhu, Hongbing Zhu, Wei Chien, and Jiahai Liang. A new approach for the 10.7-cm solar radio flux forecasting: Based on empirical mode decomposition and LSTM. *International Journal of Computational Intelligence Systems*, 14(1):1742, 2021. doi: 10.2991/ijcis.d.210602.001.

Xuran Ma, Xuebao Li, Yanfang Zheng, Yongshang Lv, Xiaojia Ji, Jiancheng Xu, et al. F10.7 index prediction: A multiscale decomposition strategy with wavelet transform for performance optimization. *The Astrophysical Journal Supplement Series*, 283(2):71, 2026. doi: 10.3847/1538-4365/ae4a1a.

M. Miesch. Solar cycle progression updated prediction (experimental): Validation document. Technical report, NOAA Space Weather Prediction Center, 2024. URL https://spaceweather.gov/sites/default/files/images/solar_cycle_experimental_prediction_validation.pdf.

NOAA/NASA Solar Cycle 25 Prediction Panel. Solar cycle 25 forecast update. NOAA Space Weather Prediction Center, December 2019. URL https://www.spaceweather.gov/news/solar-cycle-25-forecast-update.

Donald B. Percival and Andrew T. Walden. *Wavelet Methods for Time Series Analysis*. Cambridge University Press, Cambridge, 2000. doi: 10.1017/CBO9780511841040.

John Quilty and Jan Adamowski. Addressing the incorrect usage of wavelet-based hydrological and water resources forecasting models for real-world applications with best practices and a new forecasting framework. *Journal of Hydrology*, 563:336–353, 2018. doi: 10.1016/j.jhydrol.2018.05.003.

Thomas Schreiber and Andreas Schmitz. Surrogate time series. *Physica D: Nonlinear Phenomena*, 142(3-4):346–382, 2000. doi: 10.1016/S0167-2789(00)00043-9.

Merve Şimşek, Uğur Doğan, and Murat Taşkıran. Analysis of information leakage in decomposition-based GNSS coordinate time series prediction. *Advances in Space Research*, 78(9):9058–9074, 2026. doi: 10.1016/j.asr.2026.08.090.

James Theiler, Stephen Eubank, André Longtin, Bryan Galdrikian, and J. Doyne Farmer. Testing for nonlinearity in time series: the method of surrogate data. *Physica D: Nonlinear Phenomena*, 58(1-4):77–94, 1992. doi: 10.1016/0167-2789(92)90102-S.

María E. Torres, Marcelo A. Colominas, Gastón Schlotthauer, and Patrick Flandrin. A complete ensemble empirical mode decomposition with adaptive noise. In *2011 IEEE International Conference on Acoustics, Speech and Signal Processing (ICASSP)*, pages 4144–4147, 2011. doi: 10.1109/ICASSP.2011.5947265.

Xiaolong Wang, Xuande Zhang, Dong Zhao, Long Xu, and Xin Huang. DBF-F10.7: Dual-branch joint forecasting model for medium-term F10.7 solar radio flux. *The Astrophysical Journal Supplement Series*, 286(1):23, 2026. doi: 10.3847/1538-4365/ae9096.

Keyang Wu and Shuai Fu. Multiscale prediction of sunspot number using a wavelet-based hybrid deep learning model. *Scientific Reports*, 16(1):38065, 2026. doi: 10.1038/s41598-026-67123-7.

Shuainan Yan, Yanmei Cui, Bingxian Luo, Liqin Shi, and Yanxia Cai. Research on F10.7 index prediction based on factor decomposition and feature enhancement. *The Astrophysical Journal Supplement Series*, 276(1):28, 2025. doi: 10.3847/1538-4365/ad90a2.

Jianzhong Yang, Nian Fu, and Huirong Chen. The sunspot number forecasting using a hybridization model of EMD, LSTM and attention mechanism. *IEEJ Transactions on Electrical and Electronic Engineering*, 18(11):1791–1798, 2023. doi: 10.1002/tee.23908.

Jianzhong Yang, Song Liu, Shili Xuan, and Huirong Chen. A hybrid model based on CEEMDAN-GRU and error compensation for predicting sunspot numbers. *Electronics*, 13(10):1904, 2024. doi: 10.3390/electronics13101904.

Dalin Ye, Huimin Li, Lixin Guo, Xiaoli Jiang, and Jiawen Li. Applicability of sunspot number prediction across multiple timescales based on different MD-LSTM frameworks. *Publications of the Astronomical Society of the Pacific*, 138(6):064507, 2026. doi: 10.1088/1538-3873/ae75f4.

Ailing Zeng, Muxi Chen, Lei Zhang, and Qiang Xu. Are transformers effective for time series forecasting? In *Proceedings of the AAAI Conference on Artificial Intelligence*, volume 37, pages 11121–11128, 2023. doi: 10.1609/aaai.v37i9.26317.

C. Zhao, K. Liu, S. Yang, J. Xia, J. Chen, J. Ren, et al. Solar cycle prediction using a temporal convolutional network deep-learning model with a one-step pattern. *The Astrophysical Journal Supplement Series*, 277(2):42, 2025. doi: 10.3847/1538-4365/adb61b.


\fi

\end{document}